\documentclass[11pt,a4paper]{article}
\usepackage[margin=1in]{geometry}
\usepackage{amsmath,amssymb,amsthm,mathtools}
\usepackage{booktabs,array,microtype}
\usepackage[T1]{fontenc}
\usepackage{lmodern}
\usepackage{xcolor}
\usepackage{pgfplots}
\pgfplotsset{compat=1.18}
\usepackage[colorlinks=true,linkcolor=blue!50!black,citecolor=blue!50!black,urlcolor=blue!50!black]{hyperref}
\newtheorem{theorem}{Theorem}[section]
\newtheorem{lemma}[theorem]{Lemma}
\newtheorem{proposition}[theorem]{Proposition}
\newtheorem{corollary}[theorem]{Corollary}
\theoremstyle{definition}
\newtheorem*{definition}{Definition}
\newtheorem{example}[theorem]{Example}
\theoremstyle{remark}
\newtheorem{remark}[theorem]{Remark}
\DeclareMathOperator{\Tr}{Tr}
\DeclareMathOperator{\supp}{supp}
\DeclareMathOperator{\Var}{Var}
\newcommand{\E}{\mathbb E}
\newcommand{\1}{\mathbf{1}}
\newcommand{\TV}{\mathrm{TV}}
\numberwithin{equation}{section}
\allowdisplaybreaks[1]
\hypersetup{pdfauthor={Zahra Baghali Khanian, Masahito Hayashi, Debbie Leung, Farzin Salek, Graeme Smith},pdftitle={Joint Source--Channel Coding over Classical--Quantum Channels: Second-Order Asymptotics and Logarithmic Terms}}
\begin{document}
\title{Joint Source--Channel Coding over Classical--Quantum Channels:\\
Second-Order Asymptotics and Logarithmic Terms}
\author{\parbox{0.96\textwidth}{\centering
\normalsize
Zahra Baghali Khanian\textsuperscript{1,2},\quad
Masahito Hayashi\textsuperscript{6,7,8},\quad
Debbie Leung\textsuperscript{1,2,3},\\[.3em]
Farzin Salek\textsuperscript{1,2,3,4},\quad
Graeme Smith\textsuperscript{2,5}\\[.8em]
\footnotesize
\textsuperscript{1}Perimeter Institute for Theoretical Physics, Waterloo, Canada\\
\textsuperscript{2}Institute for Quantum Computing, University of Waterloo, Waterloo, Canada\\
\textsuperscript{3}Department of Combinatorics and Optimization, University of Waterloo, Waterloo, Canada\\
\textsuperscript{4}Dahlem Center for Complex Quantum Systems, Freie Universit\"at Berlin, Berlin, Germany\\
\textsuperscript{5}Department of Applied Mathematics, University of Waterloo, Waterloo, Canada\\
\textsuperscript{6}School of Data Science, The Chinese University of Hong Kong, Shenzhen, China\\
\textsuperscript{7}International Quantum Academy, Shenzhen, China\\
\textsuperscript{8}Graduate School of Mathematics, Nagoya University, Nagoya, Japan}}
\date{}
\maketitle

\begin{abstract}
We study joint source--channel coding for a classical source of
entropy rate $H>0$ over a memoryless classical--quantum channel of
capacity $C>0$. For finite-alphabet sources whose self-information
satisfies a central limit theorem with variance $V_s>0$, we determine
the $\sqrt n$ correction to the first-order term $nC/H$ in the
maximal source blocklength $K(n,\varepsilon)$ at fixed error
probability $\varepsilon$.
As in Yaguchi and Hayashi's classical result, the encoder selects
a capacity-achieving ensemble of minimum dispersion for source
words carrying less than $nC$ nats and one of maximum dispersion
for those carrying more. The limiting error law is Gaussian if
and only if the two dispersions coincide. For arbitrary input
alphabets and finite-dimensional outputs, these extrema are
computed on the closure of the channel image.
For finite input alphabets, a Berry--Esseen bound on the source
self-information allows us to determine $K(n,\varepsilon)$ to
within a constant. The logarithmic term in $K(n,\varepsilon)H$
is $\frac12\log n$ except for exotic channels, for which every
capacity-achieving ensemble has zero dispersion but some channel
output at relative entropy $C$ from the optimal output state has
positive relative entropy variance. For such channels, we obtain
\[
 K(n,\varepsilon)H=nC+z_\varepsilon\sqrt{nw}+c_*n^{1/3}
 +\frac{z_\varepsilon v_*}{2\sqrt w}n^{1/6}+\frac7{12}\log n+O(1),
\]
where $w=CV_s/H$ and $z_\varepsilon$ is the $\varepsilon$-quantile
of the standard normal distribution.
Here $c_*>0$ and $v_*$ are the mean and variance of a random
threshold that depends only on the channel. The $n^{1/3}$ and
$n^{1/6}$ terms both disappear under separate source and channel
coding with uniform random relabeling.
For equiprobable messages over exotic channels, the coefficient
of $n^{1/3}$ in the logarithm of the maximal code size is the
$\varepsilon$-quantile of this threshold. We also determine
the logarithmic term under both average and maximal error criteria.
When all capacity-achieving ensembles have the same positive
dispersion, the logarithmic term vanishes for singular channels
and equals $\frac12\log n$ for finite-input channels admitting
a capacity-achieving ensemble with nonsingular support.
Our achievability proofs for the logarithmic terms use a variant
of Beigi and Tomamichel's integral pretty-good measurement.
\end{abstract}

\section{Introduction}

Shannon's separation theorem settles, to first order, how many symbols
of a source can be sent over a channel. If the self-information per
source symbol converges in probability to $H>0$ and the channel has
capacity $C>0$, then $n$ uses of the channel
carry about $nC/H$ source symbols, and nothing is lost by first
compressing the source and then protecting its description with a
channel code. At fixed error probability, joint coding can already
improve on separation at order $\sqrt n$. For classical
memoryless sources and channels with a single positive dispersion,
Wang, Ingber and Kochman~\cite{WIK11} and Kostina and
Verd\'u~\cite{KV13} showed that a joint code combines the variances of
the source and of the channel. A source word that carries more
information than usual can still be recovered when
the channel performs better than usual.

In their study of Markov sources and discrete memoryless channels,
Yaguchi and Hayashi~\cite{YH19} noticed that the encoder has one more
choice when the channel has capacity-achieving input distributions
with different dispersions. A word that carries less than $nC$ nats is
lost only if the channel falls short, so a small dispersion is best
for it. A word that carries more than $nC$ nats is recovered only if
the channel does better than expected, and for such a word the encoder
benefits from a large dispersion. Since the encoder knows the
probability of the word it is sending, it can choose the input
distribution accordingly. Averaging the two tails over the source then
produces what Yaguchi and Hayashi called a \emph{switched Gaussian
convolution}.

We show that the same choice is optimal for a memoryless
classical--quantum (c-q) channel. The receiver does not know which
of the two ensembles the encoder chose. Since both have the same
average output state $\sigma_*$, a single square-root measurement
works for the whole codebook, even when the output states do not
commute. Theorem~\ref{thm:cq-main} gives the second-order
law whenever the self-information of the source satisfies a central
limit theorem with positive variance. The source fluctuations smooth
out any jump in the channel error law at $nC$. For a uniform
memoryless source there are no such fluctuations, and
Corollary~\ref{cor:cq-zero-source} recovers the channel coding formula
of Tomamichel and Tan~\cite{TT15}.

When \emph{every} capacity-achieving ensemble has zero dispersion, the
term of order $\sqrt n$ comes entirely from the source. In some
channels the encoder can nevertheless help the words just above $nC$
by using an input distribution that falls slightly short of capacity.
Following Polyanskiy, Poor and Verd\'u~\cite{PPV10}, we call such
channels \emph{exotic}. They have an input $x$ with
$D(W_x\Vert\sigma_*)=C$ and $V(W_x\Vert\sigma_*)>0$.
No capacity-achieving distribution uses it. Giving this input a small weight
$t$ introduces a variance of order $t$ at a cost of only order $t^2$
in mutual information, and over $n$ uses the standard deviation
$\sqrt{nt}$ is comparable to the loss $nt^2$ when $t$ is of order
$n^{-1/3}$. This explains the exponent $1/3$. To find the coefficient
we must also decide how to redistribute the weights of the other
inputs.

For equiprobable messages, Polyanskiy~\cite[Theorem~51]{Polyanskiy10Thesis}
proved a gain of order $n^{1/3}$ over $nC$ for one classical exotic
channel at every fixed maximal error above $1/2$. The converse for constant-composition codes under maximal
error~\cite[Theorem~48]{PPV10} gives the upper bound $nC+O(n^{1/3})$
for classical exotic channels. For a general code, retaining only its
largest type class costs at most $O(\log n)$ nats and cannot increase
the maximal error. Fang and Song~\cite[Theorems~1.2 and~9.1]{FS26}
determined the coefficient for entanglement-assisted communication
and, for classical exotic channels under average error, also the
logarithmic term.\footnote{An anonymous online manuscript~\cite{Sticky26}
also states the classical result for both error criteria, including the
transition near $1/2$. We do not use its results.}

For every finite-input exotic c-q channel we determine both terms
without assistance, under either average or maximal error.
By Theorem~\ref{thm:cq-exotic-uniform}, the largest number
$M^*(n,\varepsilon)$ of equiprobable messages at error probability
at most $\varepsilon$ satisfies
\[
 \log M^*(n,\varepsilon)
 =nC+\left(\frac{(z_\varepsilon)_+}{\lambda}\right)^{4/3}n^{1/3}
       +\gamma_\varepsilon\log n+O(1),
 \qquad \lambda=\frac4{3^{3/4}\kappa^{1/4}} .
\]
Here $z_\varepsilon=\Phi^{-1}(\varepsilon)$, $\kappa>0$ depends only
on the channel, and $\gamma_\varepsilon$ is $0$, $1/4$ or $1/3$
according as $\varepsilon$ is below, equal to or above $1/2$.
At $\log M=nC+un^{1/3}+O(1)$, for each $u>0$, the optimal average
error tends to $\Phi(\lambda u^{3/4})$.

In joint coding, different source words see different parts of this
transition. Let $G$ be a standard normal variable independent of the
source and put $T_\kappa=(G_+/\lambda)^{4/3}$. For $u>0$ the limiting
error above is precisely $\Pr\{T_\kappa\le u\}$. Under a Berry--Esseen
bound on the source, we can estimate the joint error by comparing
the self-information of the source word with $nC+n^{1/3}T_\kappa$
plus a logarithmic shift. Theorem~\ref{thm:cq-exotic-coefficient}
shows that the maximal source blocklength $K(n,\varepsilon)$
at fixed error probability $\varepsilon\in(0,1)$ satisfies
\[
 K(n,\varepsilon)H
 =nC+c_*n^{1/3}+z_\varepsilon\sqrt{nw+v_*n^{2/3}}+\tfrac{7}{12}\log n+O(1).
\]
Here $c_*$ and $v_*$ are
the mean and variance of $T_\kappa$, and $w=CV_s/H$, where $V_s>0$
is the variance in the source central limit theorem. For equiprobable
messages the coefficient of $n^{1/3}$ is the $\varepsilon$-quantile
of $T_\kappa$. This quantile vanishes for $\varepsilon\le1/2$.
For joint coding the coefficient is the
\emph{mean}, strictly positive and the same for every source and
every fixed error probability. The variance of $T_\kappa$ contributes
a term of order $n^{1/6}$ that changes sign at $\varepsilon=1/2$.
The constant $\kappa$ is the reciprocal of the minimum in a convex
quadratic program (Proposition~\ref{prop:cq-kappa-program}).

Why $7/12$? With probability $1/2$ the threshold variable is zero.
On this part the logarithmic term is $\frac12\log n$, just as
in fixed-length source coding. On the positive part it is
$\frac23\log n$. The difference comes from the range of input
distributions that the encoder uses for words just above $nC$.
Averaging gives $\frac{7}{12}\log n$. For every other finite-input
channel the term is $\frac12\log n$, even when the two dispersions
differ (Theorem~\ref{thm:cq-log-remainder}).

We compare these gains with separate source and channel coding in the
model of Yaguchi and Hayashi~\cite{YH19}, in which a uniformly random
permutation assigns the source descriptions to the channel labels. In
that model one number of descriptions has to serve all source words,
and Propositions~\ref{prop:cq-separation}
and~\ref{prop:cq-strict-separation} show what this restriction costs.
For a channel with positive maximum dispersion the loss appears at
order $\sqrt n$. On a finite-input exotic channel it first appears at
order $n^{1/3}$. At $10\%$ error, for example, the largest code for
equiprobable messages on such a channel carries $nC+O(1)$ nats.
If we send independent tosses of a coin that lands heads with
probability $1/5$ over the same channel, joint coding gains
$c_*n^{1/3}$ nats to leading order over this separation scheme.

The distinction between joint coding and channel coding persists
at positive dispersion. Suppose all capacity-achieving distributions
have the same dispersion $V>0$. For equiprobable messages,
Theorem~\ref{thm:singular} gives an expansion in two cases.
Under either average or maximal error it takes the form
\[
 \log M^*(n,\varepsilon)
 =nC+\sqrt{nV}\,z_\varepsilon+\gamma\log n+O(1).
\]
Here $\gamma=0$ for a \emph{singular} channel, whose outputs are
restrictions of a single positive operator to invariant subspaces.
This includes every pure-state channel and allows arbitrary input
sets. For classical channels, Altu\u{g} and Wagner~\cite{AW14}
proved the corresponding converse under symmetry. Our converse
removes the constant-composition restriction in the asymmetric case,
a question left open in~\cite[Section~IV-B]{AW19}. If the input
alphabet is finite and some capacity-achieving distribution has
nonsingular support, we obtain $\gamma=1/2$.

To prove the positive logarithmic terms we need a sharper analysis
of the decoder. In the classical proof one can condition on the
channel output and count the competing codewords. For noncommuting
outputs there is no such observation before the receiver chooses a
measurement. In Appendix~\ref{sec:sharp-decoder} we construct a
variant of the integral pretty-good measurement of Beigi and
Tomamichel~\cite{BT24}. We weight each output by the probability
of the corresponding source word. Averaging over the competing
codewords controls their interference. To bound the loss from moving
a spectral cutoff we use the spectral shift of Grootveld and
Wilde~\cite{GW26}.

Our second-order converse for finite alphabets uses a reference state
for each input type. With infinitely many inputs there is no polynomial
bound on the number of types. In Theorem~\ref{thm:cq-compact} we
therefore approximate the average outputs by a finite net.
This gives the second-order law for
arbitrary input sets. Under the source Berry--Esseen bound,
Theorem~\ref{thm:compact-rate} tells us exactly when the remainder
after the $\sqrt n$ term is $O(\log n)$, in terms of how much
the standard deviation can change near capacity. For channels with memory we treat a case in
which every input has the same information spectrum, namely the
covariant channels of Theorem~\ref{thm:cq-covariant-memory}, which
include an example with noncommuting outputs driven by a classical
Markov chain.

Our analysis at fixed error builds on the classical work of
Strassen~\cite{Strassen62}, Hayashi~\cite{Hayashi09} and Polyanskiy,
Poor and Verd\'u~\cite{PPV10}. For quantum outputs, the
information-spectrum approach to hypothesis testing~\cite{NH07}
led to second-order testing bounds~\cite{Li14,TH13} and to the
second-order channel coding theorem of Tomamichel and Tan~\cite{TT15}.
Datta and Leditzky~\cite[Proposition~5.25]{DL15} give another
derivation for finite inputs with positive minimum dispersion.
We use the Nussbaum--Szko\l a distributions~\cite{NS09} and Li's
dimension-free quantum test~\cite{Li14,PW23}. A further ingredient
is a quadratic estimate of the loss of mutual information near
capacity, related to estimates of Cao and Tomamichel~\cite{CT23}
and Nakibo\u{g}lu and Cheng~\cite{NC25}. Chubb, Tan and
Tomamichel~\cite{CTT17} treat moderate deviations, where the error
tends to zero. A related second-order problem, channel interconversion
under non-signaling assistance, is studied by Oufkir and Berta~\cite{OB26}.

Section~\ref{sec:cq} states the main results. After developing the
testing bounds in Section~\ref{sec:cq-testing-section}, we prove the
second-order law in Section~\ref{sec:cq-main-proof} and the higher-order
expansions for finite input alphabets in Section~\ref{sec:cq-exotic-coefficient}.
Section~\ref{sec:cq-extensions} treats arbitrary input sets.
We prove the channel coding theorems in Section~\ref{sec:channel-proofs}
and consider covariant channels with memory in
Section~\ref{sec:cq-covariant-memory}. Section~\ref{sec:cq-examples}
gives examples and compares joint coding with separation.
We close with open questions in Section~\ref{sec:cq-discussion}.
Appendix~\ref{sec:cq-refinements} treats source models and boundary
cases. Appendix~\ref{sec:sharp-decoder} gives the decoder and the
error estimates used in the direct proofs.

\subsection{Notation}

All logarithms are natural. The source alphabet is finite, and the output
Hilbert space for one use of a memoryless channel is finite-dimensional.
Section~\ref{sec:cq-extensions} allows arbitrary channel input sets.
For the channels with memory in Section~\ref{sec:cq-covariant-memory}
we place no restriction on how the output dimension grows with $n$.
For operators we use $\|A\|_1=\Tr\sqrt{A^\dagger A}$,
$\|A\|_2=(\Tr A^\dagger A)^{1/2}$ and $\|A\|_\infty$ for the trace,
Hilbert--Schmidt and operator norms. For Hermitian $A$, $\{A\le a\}$
is the spectral projection onto the eigenspaces with eigenvalues
at most $a$. Similarly we write $\{A<a\}$ and $\{A\in I\}$ for an
interval $I$, and $\{A\le B\}=\{A-B\le0\}$. Logarithms and inverses
of positive semidefinite operators are taken on their supports and
extended by zero on their kernels.

We write $x_+=\max\{x,0\}$ and use $\1$ for an indicator. The normal
law with mean $\mu$ and variance $v$ is $\mathcal N(\mu,v)$.
We use $G$ for a standard normal variable, $\Phi$ and $\varphi$ for
its distribution function and density, and
$z_\varepsilon=\Phi^{-1}(\varepsilon)$. A standard logistic variable
$L$ has distribution function $(1+e^{-x})^{-1}$.
We write $\xrightarrow{\,d\,}$ for convergence in distribution and
$\Gamma$ for Euler's gamma function.

The constants in $O(\cdot)$ may depend on the source and channel.
We specify uniformity in other parameters where needed.
We use $c$ and $K$, also with subscripts, for positive constants that
may change from line to line. The notation $K(n,\varepsilon)$ is
reserved for the maximal source blocklength.

\section{Coding model and main results}
\label{sec:cq}

A memoryless classical--quantum channel assigns a density operator $W_x$
to each letter $x$ in its input alphabet $\mathcal X$. A sequence
$x^n$ produces the product state
$W_{x^n}=W_{x_1}\otimes\cdots\otimes W_{x_n}$, on which the receiver
performs a measurement. When the $W_x$ commute, their diagonal entries
in a common eigenbasis are the transition probabilities of an ordinary
discrete memoryless channel.

For now $\mathcal X$ is finite. We restrict the finite-dimensional
output space to the span of the supports of the $W_x$ and write $d$
for its dimension. For states with $\supp\rho\subseteq\supp\sigma$,
the relative entropy and relative entropy variance are
\begin{align*}
D(\rho\Vert\sigma)&=\Tr\rho(\log\rho-\log\sigma),\\
V(\rho\Vert\sigma)&=\Tr\rho(\log\rho-\log\sigma)^2-D(\rho\Vert\sigma)^2.
\end{align*}
We set $D(\rho\Vert\sigma)=+\infty$ when the support inclusion fails.
For commuting states these are the mean and variance of the log-likelihood
ratio $\log(r_I/s_I)$, where $r_i,s_i$ are the eigenvalues in a common
basis and $I$ has law $r$. For an input distribution $P$, write
\begin{equation*}
W_P=\sum_xP(x)W_x,\qquad
I(P;W)=\sum_xP(x)D(W_x\Vert W_P),\qquad
C=\max_P I(P;W),
\end{equation*}
where terms with $P(x)=0$ are omitted. Equivalently, with $S(\rho)=-\Tr\rho\log\rho$,
\[
 I(P;W)=S(W_P)-\sum_xP(x)S(W_x).
\]
This is the Holevo quantity, and the Holevo--Schumacher--Westmoreland theorem identifies $C$ as
the classical capacity of this channel~\cite{Holevo98,SW97}. We assume $C>0$ and put
\begin{equation*}
\Pi=\{P:I(P;W)=C\},\qquad
V(P,W)=\sum_xP(x)V(W_x\Vert W_P).
\end{equation*}
For a capacity-achieving distribution $P$, we call $V(P,W)$ its
\emph{dispersion}. Every $P\in\Pi$ has the same average output
$\sigma_*$, which is positive definite on the chosen output space
(Lemma~\ref{lem:cq-geometry}). Thus $V(P,W)=\sum_xP(x)V(W_x\Vert\sigma_*)$
is affine on the polytope $\Pi$ (Lemma~\ref{lem:cq-deficit-geometry}).
The extrema
\begin{equation*}
V_-:=\min_{P\in\Pi}V(P,W),\qquad
V_+:=\max_{P\in\Pi}V(P,W)
\end{equation*}
are attained. We fix distributions $P^-$ and $P^+$ attaining $V_-$
and $V_+$, respectively.

Our source is a process $M_1,M_2,\ldots$ on a finite alphabet
$\mathcal M$. We write $p_k$ for the law of $M^k=(M_1,\ldots,M_k)$,
so $p_k$ is the marginal of $p_{k+1}$. The self-information of a
word $m$ of positive probability, in nats, is
\begin{equation*}
\ell_k(m)=-\log p_k(m).
\end{equation*}
We abbreviate $\ell_k(M^k)$ to $\ell_k$ and, for fixed $k$, write
$p_m=p_k(m)$. For a memoryless source, $\ell_k$ is a sum of $k$
independent copies of $-\log p_1(M_1)$. Their common mean is $H$
and their variance $V_s=\Var[-\log p_1(M_1)]$ is the source information variance. For example, a Bernoulli$(1/5)$
source has $H=h_2(1/5)\approx0.500$ and
$V_s=(4/25)(\log4)^2\approx0.307$, where
$h_2(p)=-p\log p-(1-p)\log(1-p)$ is the binary entropy.
For a general source we assume
\begin{equation}\label{eq:cq-source-clt}
\frac{\ell_k(M^k)-kH}{\sqrt{k}}\ \xrightarrow{\,d\,}\ \mathcal N(0,V_s),
\qquad H>0,\quad V_s>0.
\end{equation}
Here $V_s$ denotes the variance of the limiting Gaussian.\footnote{The
identity $V_s=\lim_k\Var(\ell_k)/k$ requires convergence of moments.
It holds for the memoryless and finite-state Markov sources considered
here.} This hypothesis covers, for example, stationary irreducible
aperiodic finite-state Markov sources with positive asymptotic variance.

At finer scales we need a rate of convergence. We then assume the
Berry--Esseen bound
\begin{equation}\label{eq:source-information-be}
 \sup_{t\in\mathbb R}
 \left|\Pr\left\{\frac{\ell_k(M^k)-kH}{\sqrt{kV_s}}\le t\right\}
                 -\Phi(t)\right|
 \le \frac{B_s}{\sqrt k}\qquad(k\ge1),
 \quad H,V_s>0,
\end{equation}
for some $B_s<\infty$. Proposition~\ref{prop:quantitative-source-extension}
verifies this bound for finite-alphabet memoryless sources and for the
Markov sources just described, in each case with positive variance.

A $(k,n)$ code consists of an encoder $f:\mathcal M^k\to\mathcal X^n$
and decoding operators $D_m\ge0$ with $\sum_m D_m\le I$.
On receiving $W_{x^n}$ the decoder declares $m$ with probability
$\Tr W_{x^n}D_m$. An unassigned outcome counts as an error.
We write
\[
 e^*(k,n)=\inf_{f,D}\sum_m p_k(m)\Tr W_{f(m)}(I-D_m),\qquad
 K(n,\varepsilon)=\max\{k:e^*(k,n)\le\varepsilon\},
\]
allowing $k=0$ with zero error. For finite $\mathcal X$ the infimum
is attained, so $K(n,\varepsilon)$ is the largest number of source
symbols a code can transmit with error at most $\varepsilon$.
For a nonclosed channel image, equality $e^*(k,n)=\varepsilon$
need not imply that such a code exists
(Section~\ref{sec:cq-extensions}). Randomizing the encoder averages
the errors of deterministic encoders and cannot lower the infimum.
We allow no feedback. Shared randomness appears only in the separation
model of Section~\ref{sec:cq-separation}.

\subsection{The second-order law}

Write $\Phi_v(t)=\Phi(t/\sqrt v)$ for $v>0$ and $\Phi_0(t)=\1\{t\ge0\}$. Define
\begin{equation*}
g(t)=\min\{\Phi_{V_-}(t),\Phi_{V_+}(t)\}.
\end{equation*}
For $t<0$ the minimum is attained by $V_-$, whereas for $t>0$ it is attained by $V_+$. Thus $g$
is nondecreasing and can jump only at zero.

Write $R$ for the \emph{second-order offset}
in $kH=nC+\sqrt n R+o(\sqrt n)$. Since $k/n\to C/H$, the
limiting source variance on this scale is $w=CV_s/H$.

\begin{theorem}[Second-order joint coding law]\label{thm:cq-main}
Let $W$ be a memoryless c-q channel with finite input alphabet and
capacity $C>0$, and let the source satisfy~\eqref{eq:cq-source-clt}.
Put $w=CV_s/H$ and
\begin{equation*}
\mathcal E(R)=\E \,g(R+Y),\qquad Y\sim \mathcal N(0,w).
\end{equation*}
For every real $R$ and every integer sequence $k_n$ such that
\begin{equation}\label{eq:cq-length-sequence}
k_nH=nC+\sqrt n\,R+o(\sqrt n),
\end{equation}
the optimal error satisfies
\begin{equation}\label{eq:cq-error-limit}
\lim_{n\to\infty}e^*(k_n,n)=\mathcal E(R).
\end{equation}
Moreover, $\mathcal E$ is continuous and strictly increasing from zero to one. Consequently, for every $0<\varepsilon<1$,
\begin{equation}\label{eq:cq-k-expansion}
K(n,\varepsilon)H=nC+\sqrt n\,\mathcal E^{-1}(\varepsilon)+o(\sqrt n).
\end{equation}
\end{theorem}

The same statement holds for arbitrary input alphabets when the channel
dispersions are computed on the closure of the image
(Theorem~\ref{thm:cq-compact}). As an illustration, consider the
qutrit channel and Bernoulli$(1/5)$ source in Section~\ref{sec:qutrit}.
At $n=1000$, the first-order estimate is $810$ source symbols.
At error $0.1$ the second-order estimates are about $779$ for joint
coding and $770$ for the separation scheme of
Section~\ref{sec:cq-separation}.

The channel enters the formula through a random threshold.
With $G$ independent of $Y$, let
\[
 U=\sqrt{V_-}\min\{G,0\}+\sqrt{V_+}\,G_+ .
\]
Then $U$ has distribution function $g$ and
$\mathcal E(R)=\Pr\{U-Y\le R\}$. Equivalently, on the $\sqrt n$ scale the error event is
$R+Y\ge U$. The corresponding threshold for the self-information
is $nC+\sqrt n\,U$. By symmetry of $Y$,
\begin{equation*}
\mathcal E(R)=\int_{\mathbb R}\frac{e^{-y^2/(2w)}}{\sqrt{2\pi w}}
\min\{\Phi_{V_-}(R-y),\Phi_{V_+}(R-y)\}\,dy.
\end{equation*}
This is the switched Gaussian convolution of Yaguchi and
Hayashi~\cite{YH19}. If $U-Y$ is Gaussian, division by the characteristic
function of $-Y$ shows that $U$ is Gaussian as well, with variance
$\Var(U-Y)-w=\Var(U)$, possibly zero. Now zero is a median of $U$,
whereas its mean is $(\sqrt{V_+}-\sqrt{V_-})/\sqrt{2\pi}$. Since a
Gaussian has its mean as its unique median, $V_-=V_+$ is necessary.
Conversely, when the two dispersions equal $V$, we have
$\mathcal E=\Phi_{w+V}$.

In the direct part we choose the input distribution for each word
according to its self-information and then construct one decoding
measurement, which is possible because the two distributions have the
same average output $\sigma_*$. For a codeword of type $P$, the
converse uses the $n$-fold tensor power of the average output under
$P$ as a reference state. A finite input alphabet has only
polynomially many types, so averaging these states gives one reference
for the whole code at a cost of $O(\log n)$ in the threshold. Neither
argument needs the limit law of the source to be Gaussian. The
following proposition covers a general limit, including one with an
atom at zero, where the two bounds may differ.

\begin{proposition}[General source spectra]\label{prop:cq-spectrum}
Consider a memoryless c-q channel with finite-dimensional output
and $C>0$. For arbitrary input sets, take $C,V_-,V_+$ as in
Theorem~\ref{thm:cq-compact}. Let $p_n$ be a distribution on a
finite message set and let $e_n^*$ be the optimal error for
transmitting $\widetilde M_n\sim p_n$ over $n$ channel uses.
Suppose the normalized self-information converges in distribution,
\begin{equation*}
 Z_n=\frac{-\log p_n(\widetilde M_n)-nC}{\sqrt n}\xrightarrow{\,d\,} Z,
\end{equation*}
where $Z$ is a real random variable. Then
\begin{equation}\label{eq:cq-spectrum-bounds}
 \E  g(Z-)\le\liminf_n e_n^*
 \le\limsup_n e_n^*\le\E  g(Z),
\end{equation}
where $g(t-)=\lim_{u\uparrow t}g(u)$. In particular,
\begin{equation}\label{eq:cq-spectrum-limit}
 e_n^*\longrightarrow\E  g(Z)
 \quad\text{if }V_->0\text{ or }\Pr\{Z=0\}=0.
\end{equation}
\end{proposition}

The two bounds differ by $\Pr\{Z=0\}[g(0)-g(0-)]$, where the jump of $g$ at
zero is $1/2$ when $V_-=0<V_+$ and $1$ when $V_+=0$. There is no jump when $V_->0$.
Example~\ref{ex:cq-markov-boundary} shows that at this boundary the error can
depend on finer information about the source.

\begin{corollary}[Vanishing source fluctuations]\label{cor:cq-zero-source}
Suppose in place of~\eqref{eq:cq-source-clt} that
\begin{equation}\label{eq:cq-source-zero}
\frac{\ell_k(M^k)-kH}{\sqrt k}\longrightarrow0
\quad\text{in probability},\qquad H>0.
\end{equation}
Then~\eqref{eq:cq-k-expansion} holds with $\mathcal E^{-1}(\varepsilon)$
replaced by the $\varepsilon$-quantile of $g$, namely
\begin{equation}\label{eq:cq-zero-coefficient}
g^{-1}(\varepsilon):=\inf\{t:g(t)\ge\varepsilon\}=
\begin{cases}
\sqrt{V_-}\,\Phi^{-1}(\varepsilon),&0<\varepsilon<1/2,\\
0,&\varepsilon=1/2,\\
\sqrt{V_+}\,\Phi^{-1}(\varepsilon),&1/2<\varepsilon<1.
\end{cases}
\end{equation}
\end{corollary}

\begin{remark}
For a uniform memoryless source this corollary recovers the usual
second-order c-q channel coding formula~\cite{TT15}. To see how
different the source can be, write $\phi=(1+\sqrt5)/2$. The stationary
Markov chain with transition matrix
\[
 (q_{ij})=\begin{pmatrix}\phi^{-1}&\phi^{-2}\\1&0\end{pmatrix}
\]
has nonuniform block laws, yet the transition log probabilities
telescope and $\ell_k=k\log\phi+O(1)$ on every allowed path.
When $V_-=0$, condition~\eqref{eq:cq-source-zero} alone leaves the
error at $R=0$ undetermined. A uniform source and a noiseless
channel, for instance, give zero error at $kH=nC$. The bounds at
nonzero offsets suffice for~\eqref{eq:cq-zero-coefficient}.
\end{remark}

\subsection{Joint coding over exotic channels}
\label{sec:cq-exotic-main}

Consider the classical channel with three inputs
\[
 W_1=(\tfrac12,\tfrac12,0),\qquad
 W_2=(0,0,1),\qquad W_3=(a,0,1-a),
\]
where $a\approx0.7729$ is the nonzero solution of $h_2(a)=a\log2$.
Its capacity $C=\log2$ is achieved uniquely by
$P_0=(1/2,1/2,0)$, with output $\sigma_*=(1/4,1/4,1/2)$.
The information densities for inputs $1,2$ are constant, so the
channel has $V_-=V_+=0$. The third input also satisfies
$D(W_3\Vert\sigma_*)=C$, but has positive relative entropy variance $B$.
If we transfer total probability $t$ from the first two inputs to the
third in fixed proportions, the variance grows as
$Bt+O(t^2)$ while the loss in mutual information is $At^2+O(t^3)$
for some $A>0$. The loss over a block of $n$ uses is then comparable
to the standard deviation when $t$ has order $n^{-1/3}$.
Example~\ref{ex:cq-zero-remainder} works out which weights to remove
from the first two inputs. Under the source Berry--Esseen
bound~\eqref{eq:source-information-be}, the resulting gain comes on top
of the Gaussian term
$\sqrt{nCV_s/H}\,\Phi^{-1}(\varepsilon)$.

\begin{definition}[Peripheral inputs and exotic channels]
For a finite-input c-q channel with optimal output state $\sigma_*$,
write
\[
 \Delta_x=C-D(W_x\Vert\sigma_*),\quad r_x=V(W_x\Vert\sigma_*),\quad
 \mathcal X_{\rm per}=\{x:\Delta_x=0\},\quad
 \mathcal X_{\rm ca}=\bigcup_{P\in\Pi}\supp P .
\]
The inputs in $\mathcal X_{\rm per}$ are \emph{peripheral}~\cite{TT15}.
The channel is \emph{exotic} if $V_+=0$ and $r_x>0$ for some peripheral
input $x$~\cite{PPV10,Polyanskiy10Thesis,TT13Third,TT15}.
We call such an $x$ an \emph{exotic input}.
\end{definition}

By Lemma~\ref{lem:cq-geometry}, $\mathcal X_{\rm ca}\subseteq
\mathcal X_{\rm per}$. No exotic input belongs to $\mathcal X_{\rm ca}$,
since it would contribute positive variance to an optimal ensemble.
For any input distribution $P$ we write
\[
 \Delta(P)=C-I(P;W),\qquad r(P)=\sum_x P(x)r_x .
\]
We call $\Delta(P)$ the \emph{deficit}. The reference state in $r(P)$ is always $\sigma_*$.
For the rest of this subsection assume that the channel is exotic.
By averaging capacity-achieving distributions we can choose
$P_0\in\Pi$ positive on all of $\mathcal X_{\rm ca}$. To perturb
$P_0$ without a first-order loss of mutual information, we redistribute
weight among peripheral inputs. The possible directions form the cone
\begin{equation*}
 \mathcal H=\left\{h\in\mathbb R^{\mathcal X}:
 \sum_xh_x=0,\quad h_x=0\ (x\notin\mathcal X_{\rm per}),\quad
 h_x\ge0\ (x\in\mathcal X_{\rm per}\setminus\mathcal X_{\rm ca})
 \right\}.
\end{equation*}
To measure the cost of moving the average output we use the quadratic
form
\[
 \mathcal A(X)=\tfrac12\Tr X\,\mathrm D\log[\sigma_*](X),\qquad
 \mathrm D\log[\sigma_*](X)
 =\int_0^\infty(\sigma_*+sI)^{-1}X(\sigma_*+sI)^{-1}\,ds
\]
on traceless Hermitian matrices $X$. The integrand in the trace is
the squared Hilbert--Schmidt norm of
$(\sigma_*+sI)^{-1/2}X(\sigma_*+sI)^{-1/2}$, so $\mathcal A$ is
positive definite. Differentiating $D(\sigma_*+tX\Vert\sigma_*)$
at $t=0$ gives zero to first order and the Bogoliubov--Kubo--Mori
metric $2\mathcal A(X)$ as the second derivative. Thus
\[
 D(\sigma_*+tX\Vert\sigma_*)=t^2\mathcal A(X)+O(t^3).
\]
When $X$ commutes with $\sigma_*$,
$\mathcal A(X)=\tfrac12\sum_y X(y)^2/\sigma_*(y)$ in a common
eigenbasis. For $h\in\mathcal H$, put
$W_h=\sum_xh_xW_x$, $A_h=\mathcal A(W_h)$ and $B_h=\sum_xh_xr_x$.
The largest squared gain in variance per unit cost is
\begin{equation}\label{eq:cq-exotic-kappa}
 \kappa=\sup_{\substack{h\in\mathcal H\\ A_h>0}}
                  \frac{B_h^2}{A_h}.
\end{equation}

Lemma~\ref{lem:cq-sharp-variance-deficit} shows that
$0<\kappa<\infty$. A short calculation already shows how $\kappa$ enters the error
probability. Suppose $\log M=nC+u n^{1/3}$, with $u>0$, and the input
distribution loses $\alpha n^{1/3}$ nats over the block, with $\alpha>0$. To leading
order its variance per use is at most
$(\kappa\alpha)^{1/2}n^{-1/3}$. The threshold $\log M$ therefore
lies at least $(u+\alpha)/(\kappa\alpha)^{1/4}$ standard deviations
above the mean. The minimum occurs at $\alpha=u/3$ and equals
\[
 \min_{\alpha>0}\frac{u+\alpha}{(\kappa\alpha)^{1/4}}
 =\lambda u^{3/4},\qquad \lambda=\frac4{3^{3/4}\kappa^{1/4}} .
\]
This suggests a limiting error of $\Phi(\lambda u^{3/4})$.
We make this calculation precise in Section~\ref{sec:exotic-tilt}.
For a standard normal $G$, let
\begin{equation}\label{eq:cq-exotic-transition}
 T_\kappa=\left(\frac{G_+}{\lambda}\right)^{4/3},
 \qquad F(u)=\Pr\{T_\kappa\le u\}.
\end{equation}
The atom of $T_\kappa$ at zero has mass $1/2$. Thus $F(u)=0$ for
$u<0$ and $F(u)=\Phi(\lambda u^{3/4})$ for $u\ge0$, including
$F(0)=1/2$. The error of a channel code at $\log M=nC$ can behave
differently. In the example above the first two rows have disjoint
supports and carry $2^n=e^{nC}$ messages with zero error. This is why
Theorem~\ref{thm:cq-exotic-uniform} excludes the single point $u=0$.

Let $c_*=\E T_\kappa$ and $v_*=\Var(T_\kappa)$. For $p>0$ a standard
normal $G$ satisfies
$\E[G_+^p]=2^{p/2-1}\Gamma((p+1)/2)/\sqrt\pi$.
Taking $p=4/3$ and $8/3$ in~\eqref{eq:cq-exotic-transition}, we obtain
\[
 c_*=\frac{3\Gamma(7/6)}{8\sqrt\pi}\kappa^{1/3},\qquad
 v_*=\frac{9\Gamma(11/6)}{32\sqrt\pi}\kappa^{2/3}-c_*^2.
\]

\begin{theorem}[Joint coding over exotic channels]\label{thm:cq-exotic-coefficient}
Let $W$ be an exotic memoryless c-q channel with finite input alphabet
and let the source satisfy~\eqref{eq:source-information-be}.
Let $X_k\sim\mathcal N(kH,kV_s)$ be independent of $T_\kappa$.
Uniformly for $(kH-nC)/\sqrt n$ in a fixed compact interval,
\begin{equation}\label{eq:cq-exotic-gaussian-comparison}
\begin{aligned}
 e^*(k,n)
 &=\Pr\bigl\{X_k\ge nC+n^{1/3}T_\kappa
   +\bigl(\tfrac12+\tfrac16\,\1\{T_\kappa>0\}\bigr)\log n\bigr\}
   +O(n^{-1/2})\\
 &=\Phi\!\left(
   \frac{kH-nC-c_*n^{1/3}-\tfrac{7}{12}\log n}{\sqrt{kV_s+v_*n^{2/3}}}
   \right)+O(n^{-1/2}).
\end{aligned}
\end{equation}
Consequently, for fixed $0<\varepsilon<1$ and $w=CV_s/H$,
\[
 K(n,\varepsilon)H
 =nC+c_*n^{1/3}+z_\varepsilon\sqrt{nw+v_*n^{2/3}}+\tfrac{7}{12}\log n+O(1).
\]
\end{theorem}

Expanding the square root gives
\begin{equation}\label{eq:cq-exotic-exact}
 K(n,\varepsilon)H=nC+\sqrt{nw}\,z_\varepsilon
       +c_*n^{1/3}
       +\frac{z_\varepsilon v_*}{2\sqrt w}\,n^{1/6}
       +\tfrac{7}{12}\log n+O(1).
\end{equation}
The logarithmic coefficient is the mean of the corresponding
coefficient in the threshold, since
$\frac12+\frac16\Pr\{T_\kappa>0\}=\frac7{12}$.
In the three-input example, $\kappa\approx0.6978$
and $c_*\approx0.1741$.

\begin{remark}[Classical channels]\label{rem:cq-exotic-classical}
For commuting outputs only the diagonals of the decoding operators
in a common eigenbasis affect the error. These give a classical
randomized decoder, and conversely every such decoder gives a diagonal
measurement. Thus Theorem~\ref{thm:cq-exotic-coefficient} applies
directly to a classical exotic channel $W(y|x)$. With $q_*$ its
capacity-achieving output distribution and $W_h(y)=\sum_xh_xW(y|x)$,
the commuting form of $\mathcal A$ gives
\[
 \kappa=\sup_{\substack{h\in\mathcal H\\ W_h\ne0}}
 \frac{\bigl(\sum_xh_x V(W_x\Vert q_*)\bigr)^2}
 {\frac12\sum_{y:q_*(y)>0}W_h(y)^2/q_*(y)}.
\]
\end{remark}

\subsection{Computing the channel constant}

\begin{proposition}[Computing $\kappa$]\label{prop:cq-kappa-program}
The reciprocal of $\kappa$ is the value of the finite convex quadratic program
\begin{equation*}
 \frac1\kappa
 =\min\left\{\mathcal A\left(\sum_xh_xW_x\right):
                 h\in\mathcal H,\quad\sum_xh_xr_x=1\right\}.
\end{equation*}
The minimum is attained.
\end{proposition}

The constraint fixes the gain in variance. What remains free is the
choice of the weights on the peripheral letters, which can reduce the
change in the average output, as Example~\ref{ex:cq-zero-remainder}
illustrates.

\begin{proposition}[Additivity of $\kappa$]
\label{prop:cq-kappa-product}
Let $W_1,W_2$ be finite-input c-q channels with positive capacities
and $V_+(W_1)=V_+(W_2)=0$. For a nonexotic channel with $V_+=0$
set $\kappa=0$. For an exotic channel use~\eqref{eq:cq-exotic-kappa}.
Then $V_+(W_1\otimes W_2)=0$ and
\[
 \kappa(W_1\otimes W_2)=\kappa(W_1)+\kappa(W_2).
\]
In particular, $\kappa(W^{\otimes m})=m\kappa(W)$ for every
positive integer $m$.
\end{proposition}

\subsection{Joint coding over nonexotic channels}

The exotic case is the only exception to the following formula.
In particular, neither a zero minimum dispersion nor a jump of
$g$ at zero changes the logarithmic coefficient by itself.

\begin{theorem}[Logarithmic term in joint coding]\label{thm:cq-log-remainder}
Let $W$ be a nonexotic memoryless c-q channel with finite input alphabet
and let the source satisfy~\eqref{eq:source-information-be}.
Uniformly for $(kH-nC)/\sqrt n$ in a fixed compact interval,
\begin{equation}\label{eq:cq-quantitative-error}
 e^*(k,n)=\mathcal E\!\left(
       \frac{kH-nC-\tfrac12\log n}{\sqrt n}\right)+O(n^{-1/2}).
\end{equation}
Consequently, for each fixed $0<\varepsilon<1$,
\begin{equation}\label{eq:cq-log-remainder}
 K(n,\varepsilon)H=nC+\sqrt n\,\mathcal E^{-1}(\varepsilon)
                    +\tfrac12\log n+O(1).
\end{equation}
\end{theorem}

For example, if the channel transmits one of $d$ letters without
error, the problem is simply to compress the source into $d^n$
descriptions. The $\frac12\log n$ term is already present in
this case. It persists for every finite-input channel with
$V_+>0$, even when the limiting error law is not Gaussian.
Already for a nonuniform binary memoryless source and a binary symmetric
channel, the achievability and converse bounds of Kostina and
Verd\'u~\cite[Theorem~15]{KV13} at zero distortion differ by
$\log n+O(1)$. Theorem~\ref{thm:cq-log-remainder} closes this gap
by attaining their converse bound to within a constant.

The bounded remainders in~\eqref{eq:cq-exotic-exact}
and~\eqref{eq:cq-log-remainder} cannot converge to constants.
Otherwise $K(n+1,\varepsilon)-K(n,\varepsilon)$ would tend to $C/H$.
Being integers, these differences would eventually be constant,
whereas $K(n,\varepsilon)H-nC$ is unbounded.

Compactness of the channel image alone does not guarantee a logarithmic
remainder. Proposition~\ref{prop:cq-slow-remainder} gives a compact
classical example with $V_-=V_+>0$ whose remainder has order
$\sqrt{n/\log n}$ for every fixed $0<\varepsilon<1$ under
\eqref{eq:source-information-be}.

\subsection{Channel coding for equiprobable messages}\label{sec:messages}

Let $c_n(M)$ be the infimum of the average error over all codes for
$M$ equiprobable messages and $n$ channel uses. For a finite input
alphabet this is a minimum. Let $M^*(n,\varepsilon)$ be the
largest $M$ for which a code with average error at most
$\varepsilon\in(0,1)$ exists. This number is finite since the success
probability of any such code is at most $d^n/M$. Under maximal
error we use the same notation and require error at most
$\varepsilon$ for every message.

\begin{theorem}[Channel coding over exotic channels]
\label{thm:cq-exotic-uniform}
Let $W$ be a finite-input exotic c-q channel. For every fixed
$u\ne0$ and every integer sequence satisfying
$\log M_n=nC+un^{1/3}+O(1)$,
\[
 \lim_{n\to\infty}c_n(M_n)
 =F(u),
\]
where $F$ is defined in~\eqref{eq:cq-exotic-transition}.
For each fixed $\varepsilon\in(0,1)$,
\[
 \log M^*(n,\varepsilon)
 =nC+\left(\frac{(z_\varepsilon)_+}{\lambda}\right)^{4/3}
       n^{1/3}+\gamma_\varepsilon\log n+O(1),
\]
where $\gamma_\varepsilon$ is zero for $\varepsilon<1/2$,
$1/4$ for $\varepsilon=1/2$, and $1/3$ for $\varepsilon>1/2$.
The coefficient of $n^{1/3}$ is the $\varepsilon$-quantile of
$T_\kappa$. The same expansion holds under maximal error.
For either error criterion the remainder is uniform on compact
subintervals of $(0,1)$ if we replace $\gamma_\varepsilon\log n$
by $\log s_n(z)$, where $z=\Phi^{-1}(\varepsilon)$ and
\begin{equation}\label{eq:uniform-scale}
 s_n(z)=
 \begin{cases}
  (n^{-1/4}+|z|)^{-1},& z<0,\\
  \max\{n^{1/4},(\kappa nz/4)^{1/3}\},& z\ge0 .
 \end{cases}
\end{equation}
\end{theorem}

In particular, the gain is $\frac14\log n+O(1)$ throughout the
window $|\varepsilon-1/2|=O(n^{-1/4})$. The three fixed-error
coefficients describe different parts of the same transition.

We turn next to channels with a single positive dispersion.
The relevant distinction concerns the spectra of their output states.
For arbitrary input sets, $C$ and $V_\pm$ are computed on the closure
of the channel image as in Theorem~\ref{thm:cq-compact}.

\begin{definition}[Singular channels]
A c-q channel $W$ is \emph{singular} if there is an operator $A>0$
on the output space such that
\begin{equation}\label{eq:common-spectrum}
 W_x=AE_x,\qquad E_x^2=E_x=E_x^\dagger,\qquad [A,E_x]=0
 \quad (x\in\mathcal X).
\end{equation}
A set of inputs is singular if the restriction of $W$ to that set
is singular.
\end{definition}

Every pure-state channel is singular, with $A=I$. A classical
channel is singular precisely when all nonzero entries in each
output column are equal, as in the definition of Altu\u{g} and
Wagner~\cite{AW14}. Singularity of the channel concerns all
inputs, including those unused at capacity. It is preserved under
closure of the channel image, since $E_x=A^{-1}W_x$.

\begin{theorem}[Logarithmic term in channel coding]\label{thm:singular}
Let $W$ be a memoryless c-q channel with finite-dimensional output,
$C>0$ and $V_-=V_+=V>0$. For fixed $0<\varepsilon<1$ and
equiprobable messages, under either average or maximal error,
\begin{equation}\label{eq:singular-uniform}
 \log M^*(n,\varepsilon)
 =nC+\sqrt{nV}\,\Phi^{-1}(\varepsilon)+\gamma\log n+O(1)
\end{equation}
holds in the following cases.
\begin{enumerate}
\item[\textup{(a)}] If $W$ is singular, then $\gamma=0$. The input
set may be arbitrary.
\item[\textup{(b)}] If the input alphabet is finite and some
capacity-achieving distribution has nonsingular support, then
$\gamma=\frac12$.
\end{enumerate}
\end{theorem}

The theorem leaves open the case of a channel that is nonsingular
only because of letters that no capacity-achieving distribution uses.
We prove both theorems of this subsection in
Section~\ref{sec:channel-proofs}. Section~\ref{sec:log-separation}
compares cases~(a) and~(b) under separation.

\section{Testing bounds and capacity-achieving distributions}\label{sec:cq-testing-section}

\subsection{Probabilistic tools}\label{sec:cq-probability}

For independent centered variables $T_i$ with $s^2=\sum_i\E T_i^2>0$
we use the nonuniform Berry--Esseen inequality
\[
 \left|\Pr\left\{\frac1s\sum_i T_i\le z\right\}-\Phi(z)\right|
 \le \frac{c_0}{1+|z|^3}\,\frac{\sum_i\E|T_i|^3}{s^3},
\]
with a universal $c_0$. This form follows from
Chen and Shao~\cite[Theorem~2.2]{ChenShao01} by bounding
$u^2\le |u|^3/(1+|z|)$ on $|u|>1+|z|$ for $u=T_i/s$.
Dropping the decay in $z$ gives the usual uniform bound.
When $|T_i|\le m_0$ the right-hand side is at most
$c_0m_0/[s(1+|z|^3)]$.

To replace the self-information by a Gaussian variable we use a
second estimate. If the distribution functions of $A$ and $B$ differ
by at most $\delta$ everywhere, then for any function $f$ of bounded
variation on $\mathbb R$,
\[
 |\E f(A)-\E f(B)|\le\delta\,\TV(f),
\]
where $\TV(f)$ denotes the total variation of $f$. By the Jordan
decomposition and rescaling, it suffices to take $f$ nondecreasing
with values in $[0,1]$. The nontrivial sets $\{f>u\}$ are half-lines.
Their probabilities differ by at most $\delta$ even at a jump, since
the bound holds for left limits as well. Integrating over $0<u<1$
gives the estimate.

We use Pinsker's inequality in the form
$\|\rho-\sigma\|_1\le\sqrt{2D(\rho\Vert\sigma)}$.

\subsection{Quantum tests and classical information spectra}

The Nussbaum--Szko\l a distributions relate quantum hypothesis testing to
classical probability. We use Li's direct construction~\cite[Section~3.2]{Li14}
and a complementary converse bound. Neither estimate depends on the
Hilbert-space dimension, which will be useful for channels with memory.
Pautrat and Wang~\cite{PW23} extend the direct construction to general
von Neumann algebras.

Let $\rho=\sum_i r_i|v_i\rangle\langle v_i|$ and
$\sigma=\sum_j s_j|u_j\rangle\langle u_j|$ be spectral decompositions
with $\supp\rho\subseteq\supp\sigma$. The Nussbaum--Szko\l a
distributions~\cite{NS09} are
\[
 p(i,j)=r_i|\langle v_i,u_j\rangle|^2,\qquad
 q(i,j)=s_j|\langle v_i,u_j\rangle|^2.
\]
For $(I,J)\sim p$ we call $Z=\log(p(I,J)/q(I,J))=\log(r_I/s_J)$
the \emph{NS variable} of $(\rho,\sigma)$. Its law is independent
of the eigenbases, since a pair of eigenvalues $(r,s)$ has weight
$r\Tr\mathsf P_r\mathsf Q_s$ for the respective spectral projections $\mathsf P_r,\mathsf Q_s$.
In particular,
\[
 \E Z=D(\rho\Vert\sigma),\qquad \Var Z=V(\rho\Vert\sigma).
\]
For product states $Z$ is a sum of independent one-letter NS variables.
For commuting states it is the usual log-likelihood ratio. In general
$p$ and $q$ need not arise from a common measurement.

\begin{lemma}[Dimension-free NS testing bounds]
\label{lem:cq-testing}
Let $\rho,\sigma$ be finite-dimensional states with
$\supp\rho\subseteq\supp\sigma$, and let $Z$ be their NS variable.
For every real $t$, there is a projection $T$ such that
\begin{equation*}
 \Tr\sigma T\le e^{-t},\qquad
 \Tr\rho(I-T)\le\Pr\{Z<t\}.
\end{equation*}
Conversely, every test $0\le T\le I$, with
$\alpha=\Tr\rho(I-T)$ and $\beta=\Tr\sigma T$, satisfies
\begin{equation}\label{eq:cq-test-converse}
 \sqrt{\Pr\{Z\le t\}}\le\sqrt\alpha+\sqrt{e^t\beta},
 \qquad
 \alpha\ge\Pr\{Z\le t\}-2\sqrt{e^t\beta}.
\end{equation}
\end{lemma}

\begin{proof}
We order the positive eigenvalues $r_i$ nondecreasingly and let
$T$ project onto the span of $Q_i v_i$, where $Q_i=\{\sigma\le e^{-t}r_i\}$.
By the best-approximation property of an orthogonal projection,
\[
 \|(I-T)v_i\|\le\|(I-Q_i)v_i\|.
\]
After squaring and averaging over $i$, we obtain
\[
 \Tr\rho(I-T)
 \le\sum_ir_i\langle v_i,(I-Q_i)v_i\rangle
 =\Pr\{Z<t\}.
\]
To bound $\Tr\sigma T$, we orthonormalize the vectors $Q_i v_i$ in the
same order, skipping zero residuals. The ranges of the $Q_i$ increase
with $i$, so the unit vector retained at step $i$ still lies in the range
of $Q_i$. Its expectation of $\sigma$ is at most $e^{-t}r_i$, and
the sum over the retained indices is at most $e^{-t}\sum_ir_i=e^{-t}$.

For the converse we split the overlap as
\[
 \langle v_i,u_j\rangle
 =\langle v_i,(I-T)u_j\rangle+\langle v_i,Tu_j\rangle.
\]
The squared norm of the left side, summed over
$r_i\le e^ts_j$ with weights $r_i$, is $\Pr\{Z\le t\}$.
For the first term on the right the squared norm is at most
\[
 \sum_{i,j}r_i|\langle v_i,(I-T)u_j\rangle|^2
 =\Tr\rho(I-T)^2\le\alpha.
\]
For the second summand, $r_i\le e^ts_j$ on the summation
set, and therefore its squared norm is at most
\[
 e^t\sum_{i,j}s_j|\langle v_i,Tu_j\rangle|^2
 \le e^t\Tr\sigma T^2\le e^t\beta.
\]
The last estimate uses $\sum_i|v_i\rangle\langle v_i|\le I$.
The triangle inequality proves the first assertion of~\eqref{eq:cq-test-converse}.
Writing $p=\Pr\{Z\le t\}$ and $b=e^t\beta$, we then have
$\alpha\ge(\sqrt p-\sqrt b)_+^2\ge p-2\sqrt b$ since $p\le1$.
The square-root inequality also follows from
Lizarribar-Carrillo, Vazquez-Vilar and Koch~\cite[Theorem~1]{LVK26}
by applying the classical likelihood-ratio bound and optimizing over
their parameter $s$.
\end{proof}

We apply these tests to a finite message set with probabilities
$p_m>0$, omitting words of zero probability. We write
$P_e=\sum_m p_m\Tr W_{f(m)}(I-D_m)$ for the average error of a code
$(f,D)$. The channel in the next two results can stand for a single
use or an entire block. Our direct bound uses the Hayashi--Nagaoka
operator inequality~\cite{HN03}, valid for $0\le S\le I$, $T\ge0$
and $c>0$,
\begin{equation}\label{eq:cq-hn-operator}
 I-(S+T)^{-1/2}S(S+T)^{-1/2}
 \le(1+c)(I-S)+(2+c+c^{-1})T,
\end{equation}
where the inverse is taken on the support of $S+T$. For the square-root
decoder, $S$ is the true message's test and $T$ is the sum of the
competing tests.

\begin{proposition}[One-shot coding bounds]\label{prop:cq-one-shot}
Let $\gamma>0$.
\begin{enumerate}
\item[\textup{(a)}] Suppose each message $m$ is assigned an input
distribution $Q_m$ with common average output
\begin{equation}\label{eq:cq-common-output}
 \sum_x Q_m(x)W_x=\sigma .
\end{equation}
Let $Z_m$ be obtained by drawing $X\sim Q_m$ and then the NS variable
of $(W_X,\sigma)$. For every $c>0$ there is a code with
\begin{equation}\label{eq:cq-one-shot-direct}
 P_e\le(1+c)\sum_m p_m\Pr\{Z_m<-\log p_m+\gamma\}
          +(2+c+c^{-1})e^{-\gamma}.
\end{equation}
\item[\textup{(b)}] For any code $(f,D)$, let $\sigma,\sigma_m$ be
states with $\supp W_{f(m)}\subseteq\supp\sigma_m$ and
$\sigma_m\le\Lambda\sigma$. If $Z_m$ is the NS variable of
$(W_{f(m)},\sigma_m)$, then
\begin{equation}\label{eq:cq-weighted-converse}
 P_e\ge\sum_m p_m\Pr\{Z_m\le-\log p_m-\gamma\}
             -2\sqrt\Lambda\,e^{-\gamma/2}.
\end{equation}
\end{enumerate}
\end{proposition}

\begin{proof}
For each message $m$ we apply Lemma~\ref{lem:cq-testing} at
threshold $-\log p_m+\gamma$ to each $x$ in the support of $Q_m$.
The resulting tests satisfy
\[
 \Tr\sigma T_{m,x}\le p_me^{-\gamma},\qquad
 \sum_x Q_m(x)\Tr W_x(I-T_{m,x})\le\Pr\{Z_m<-\log p_m+\gamma\}.
\]
We draw $X_m$ independently with law $Q_m$ and use the square-root
measurement associated with the tests $T_{m,X_m}$. Thus if
$A=\sum_jT_{j,X_j}$, the element for message $m$ is
$D_m=A^{-1/2}T_{m,X_m}A^{-1/2}$, with the inverse on the support.
By~\eqref{eq:cq-hn-operator}, the conditional error for word $m$ satisfies
\begin{align*}
\Tr W_{X_m}(I-D_m)\le{}&(1+c)\Tr W_{X_m}(I-T_{m,X_m})\\
&+(2+c+c^{-1})\sum_{j\ne m}\Tr W_{X_m}T_{j,X_j}.
\end{align*}
The interference terms are where we use the common average output.
For $j\ne m$ we may average over $X_m$ first, obtaining
\begin{equation*}
\E \Tr W_{X_m}T_{j,X_j}
=\sum_xQ_j(x)\Tr\sigma T_{j,x}\le p_je^{-\gamma}.
\end{equation*}
Summing over $j\ne m$ bounds the expected interference by
$e^{-\gamma}$. Averaging the conditional error bound with weights
$p_m$ now bounds the expected error by the right side
of~\eqref{eq:cq-one-shot-direct}. Some codebook does at least as well.

For the converse put
$q_m=\Tr\sigma D_m$, so $\sum_mq_m\le1$. Testing $W_{f(m)}$ against
$\sigma_m$ at threshold $-\log p_m-\gamma$, we have
$\Tr\sigma_mD_m\le\Lambda q_m$ and hence, by~\eqref{eq:cq-test-converse},
\[
 \Tr W_{f(m)}(I-D_m)
 \ge\Pr\{Z_m\le-\log p_m-\gamma\}
       -2\sqrt{\Lambda e^{-\gamma}q_m/p_m}.
\]
It remains to average with weights $p_m$. The resulting error term is at
most $2\sqrt\Lambda\,e^{-\gamma/2}$, since Cauchy--Schwarz implies
$\sum_m\sqrt{p_mq_m}\le(\sum_mp_m)^{1/2}(\sum_mq_m)^{1/2}\le1$.
\end{proof}

In the higher-order converse, the square root in
\eqref{eq:cq-weighted-converse} costs too much in the choice of slack
$\gamma$. The harmonic-mean bound~\cite[Proposition~3.2]{JOPS12}
(see also~\cite[Lemma~2]{DPR16} and~\cite[Theorem~4.2]{CL26})
gives a linear penalty at the price of adding independent logistic noise.

\begin{lemma}[Testing with a linear penalty]\label{lem:logistic-test}
Let $\rho,\sigma,Z,\alpha,\beta$ be as in Lemma~\ref{lem:cq-testing}
and let $L$ be an independent standard logistic variable. For $a\in\mathbb R$,
\begin{equation}\label{eq:harmonic-test}
 \alpha+e^a\beta\ge \E\frac{1}{1+e^{Z-a}}=\Pr\{Z+L\le a\}.
\end{equation}
For a code $(f,D)$, let $\sigma_m$ be reference states as in
Proposition~\ref{prop:cq-one-shot}\textup{(b)}, now with
$\sigma_m\le b_m\sigma$ for possibly different $b_m$.
If $p_m e^{a_m} b_m\le\delta$ on a subset $\mathcal M_0$ of messages,
then
\begin{equation}\label{eq:cq-logistic-test}
 P_e\ge\sum_{m\in\mathcal M_0}p_m\Pr\{Z_m+L\le a_m\}-\delta .
\end{equation}
\end{lemma}
\begin{proof}
Let $x_{ij}=\langle v_i,(I-T)u_j\rangle$ and
$y_{ij}=\langle v_i,Tu_j\rangle$. For $r_i,s_j>0$, Cauchy--Schwarz gives
\[
 \frac{r_i e^as_j}{r_i+e^as_j}|\langle v_i,u_j\rangle|^2
 =\frac{|x_{ij}+y_{ij}|^2}{1/r_i+1/(e^as_j)}
 \le r_i|x_{ij}|^2+e^as_j|y_{ij}|^2 .
\]
The left side sums to $\E(1+e^{Z-a})^{-1}$ and the right side to
at most $\Tr\rho(I-T)^2+e^a\Tr\sigma T^2\le\alpha+e^a\beta$.
Conditioning on $Z$ gives the probability in~\eqref{eq:harmonic-test}.
The same spectral sum bound holds for arbitrary positive semidefinite
operators, even without support inclusion, with the sum restricted to
positive eigenvalue pairs.

Applying~\eqref{eq:harmonic-test} with $T=D_m$ and reference $\sigma_m$,
we find that the total penalty on $\mathcal M_0$ is at most
$\sum_{m\in\mathcal M_0}p_m e^{a_m}b_m\Tr\sigma D_m\le\delta$.
Omitting the remaining nonnegative error contributions gives
\eqref{eq:cq-logistic-test}.
\end{proof}

\subsection{Capacity-achieving states and moment bounds}

\begin{lemma}[Optimal output state]\label{lem:cq-geometry}
All $P\in\Pi$ have the same average output state $\sigma_*$, which is positive definite on the
joint channel support. Each letter state $W_x$ satisfies
\begin{equation}\label{eq:cq-radius}
D(W_x\Vert\sigma_*)\le C,
\end{equation}
with equality on the support of every $P\in\Pi$.
\end{lemma}

\begin{proof}
We use the identity
\begin{equation}\label{eq:cq-relative-identity}
\sum_xP(x)D(W_x\Vert\sigma)=I(P;W)+D(W_P\Vert\sigma),
\end{equation}
whenever $\supp W_P\subseteq\supp\sigma$.
If $P_1,P_2\in\Pi$, their midpoint $\bar P$ lies in $\Pi$ by concavity.
Averaging~\eqref{eq:cq-relative-identity} for $P_1$ and $P_2$ with
reference $W_{\bar P}$ gives
\[
 C=C+\tfrac12D(W_{P_1}\Vert W_{\bar P})
       +\tfrac12D(W_{P_2}\Vert W_{\bar P}).
\]
Thus the two outputs coincide. We denote the common output by $\sigma_*$.

For $P_*\in\Pi$ and a letter $x$, put $P_t=(1-t)P_*+t\delta_x$,
$0<t<1$. Using~\eqref{eq:cq-relative-identity} for $P_*$ with
reference $W_{P_t}$ gives
\[
 C\ge I(P_t;W)
  =(1-t)\bigl[C+D(\sigma_*\Vert W_{P_t})\bigr]+tD(W_x\Vert W_{P_t}).
\]
It follows that $D(W_x\Vert W_{P_t})\le C$. As $t\downarrow0$, lower
semicontinuity gives $D(W_x\Vert\sigma_*)\le C$. Finiteness implies
$\supp W_x\subseteq\supp\sigma_*$ for every $x$, so $\sigma_*$ has
full support on the chosen output space. Finally the $P_*$-average
in~\eqref{eq:cq-radius} is $C$, proving equality on $\supp P_*$.
\end{proof}

We next bound the change in dispersion in terms of the deficit
$\Delta(P)$ of Section~\ref{sec:cq-exotic-main}. Related local
estimates appear in~\cite{CT23,NC25}.

\begin{lemma}[Dispersion near capacity]\label{lem:cq-deficit-geometry}
For a finite-input c-q channel and any input distribution $P$,
\begin{equation}\label{eq:cq-deficit-identity}
 \Delta(P)=\sum_xP(x)\Delta_x+D(W_P\Vert\sigma_*).
\end{equation}
There are Hermitian matrices $B_\pm$ and real numbers $\lambda_\pm$
satisfying, for every $x$,
\begin{equation}\label{eq:cq-variance-dual-certificates}
 \Tr B_-W_x+\lambda_-\Delta_x\le r_x
 \le\Tr B_+W_x+\lambda_+\Delta_x,
 \qquad \Tr B_\pm\sigma_*=V_\pm.
\end{equation}
Moreover, there are constants $c_1,\delta_0>0$ such that,
for all $P$ with $\Delta(P)\le\delta_0$,
\begin{equation}\label{eq:cq-quantitative-variance}
 V_--c_1\sqrt{\Delta(P)}\le V(P,W)
 \le V_++c_1\sqrt{\Delta(P)}.
\end{equation}
\end{lemma}

\begin{proof}
Taking $\sigma=\sigma_*$ in~\eqref{eq:cq-relative-identity} yields the
deficit identity. In particular, $P$ achieves capacity precisely when
$P\ge0$, $W_P=\sigma_*$ and $\sum_xP(x)\Delta_x=0$, with normalization
already enforced by the trace. On this polytope the variance is the
linear functional $\sum_xP(x)r_x$. Its minimum and maximum are $V_-$
and $V_+$, respectively, so linear programming duality yields
\eqref{eq:cq-variance-dual-certificates}.
Averaging these inequalities under an arbitrary $P$ shows that the
distance of $r(P)$ from $[V_-,V_+]$ is at most
a constant times
\[
 \|W_P-\sigma_*\|_1+\sum_xP(x)\Delta_x.
\]
Pinsker's inequality and~\eqref{eq:cq-deficit-identity} bound these terms
by $\sqrt{2\Delta(P)}$ and $\Delta(P)$, respectively.
For small $\Delta(P)$ the states $W_P$ lie in a neighborhood of
$\sigma_*$ bounded away from singular matrices. The derivatives of
$\sigma\mapsto V(W_x\Vert\sigma)$ are bounded there, uniformly in the
finitely many $x$. Consequently,
$|V(P,W)-r(P)|\le c'\|W_P-\sigma_*\|_1$.
For $\Delta(P)\le\delta_0\le1$, combining these estimates yields
\eqref{eq:cq-quantitative-variance}.
\end{proof}

\begin{lemma}[Moment bounds]\label{lem:cq-moments}
Let $Z_{x,P}$ have the NS distribution of $(W_x,W_P)$ for $P(x)>0$. For every real $q\ge1$,
\begin{equation}\label{eq:cq-global-raw-moment}
\sum_xP(x)\E |Z_{x,P}|^q\le 2^q d\left(\frac qe\right)^q.
\end{equation}
In particular, there are constants $m_2,m_3$ depending only on $d$
such that for all $P$,
\begin{equation}\label{eq:cq-global-third}
 \sum_xP(x)\E Z_{x,P}^2\le m_2,\qquad
 \sum_xP(x)\E\bigl|Z_{x,P}-\E Z_{x,P}\bigr|^3\le m_3.
\end{equation}
If $P_j\to P\in\Pi$, then
\begin{equation}\label{eq:cq-local-variance}
V(P_j,W)\longrightarrow V(P,W).
\end{equation}
\end{lemma}

\begin{proof}
Write $Z_{x,P}=\log r_I-\log s_J$, where $r_i$ and $s_j$ are the eigenvalues of $W_x$ and $W_P$,
respectively. The inequality $|a-b|^q\le2^{q-1}(|a|^q+|b|^q)$ and the NS marginals imply
\begin{align*}
\sum_xP(x)\E |Z_{x,P}|^q
\le 2^{q-1}\left[
\sum_xP(x)\Tr W_x|\log W_x|^q
+\Tr W_P|\log W_P|^q\right].
\end{align*}
Here averaging over $x$ has replaced $W_x$ by $W_P$ in the second trace.
For either trace we use the elementary bound
\begin{equation*}
\Tr\tau|\log\tau|^q\le d(q/e)^q,
\end{equation*}
valid for every density operator on a $d$-dimensional space since
$t|\log t|^q\le(q/e)^q$ on $[0,1]$. This proves~\eqref{eq:cq-global-raw-moment}.
Taking $q=2,3$ and using $\E|Z-\E Z|^3\le8\E|Z|^3$ yields~\eqref{eq:cq-global-third}.

For the convergence of the variance, observe that $W_{P_j}\to W_P=\sigma_*$
and that $\sigma_*$ is positive definite. Thus $\log W_{P_j}\to\log\sigma_*$,
so the variance for each fixed $W_x$ converges. There are only finitely many
letters to average in~\eqref{eq:cq-local-variance}.
\end{proof}

\paragraph{Input types and testing tails.}
The type of a word is its empirical distribution. For a finite input
alphabet the set $\mathcal T_n$ of types of length $n$ has cardinality
$\Lambda_n\le(n+1)^{|\mathcal X|}$~\cite[Chapter~11]{CoverThomas06}.
For $P\in\mathcal T_n$, let $Z_{n,P}$ be the NS variable of
$(W_{x^n},W_P^{\otimes n})$ for any word $x^n$ of type $P$.
This law depends only on $P$. For each $x$ with $P(x)>0$
there are $nP(x)$ independent summands with the NS law of
$(W_x,W_P)$. Adding their means and variances gives
\[
 \E Z_{n,P}=nI(P;W)\le nC,\qquad
 \Var Z_{n,P}=nV(P,W)\le nm_2.
\]
The first inequality is the definition of capacity applied to $P$.
The second follows from the moment bound~\eqref{eq:cq-global-third}.
We use the nondecreasing function
\begin{equation}\label{eq:cq-gn}
 g_n(u)=\min_{P\in\mathcal T_n}
             \Pr\{Z_{n,P}\le nC+\sqrt n\,u\}.
\end{equation}
These definitions also apply to the finite-input results in
Appendix~\ref{sec:cq-refinements}.

\section{Proof of the second-order theorem}\label{sec:cq-main-proof}

We prove the finite-input theorem for a general limit of the
self-information before specializing to Gaussian and deterministic limits.
The change needed for an arbitrary input set is in Section~\ref{sec:cq-extensions}.

\subsection{General limits for the self-information}\label{sec:cq-spectrum}

\begin{proof}[Proof of Proposition~\ref{prop:cq-spectrum} for finite inputs]
\emph{Direct bound.}
Let $F_n^\pm$ be the distribution function of $(Z^\pm-nC)/\sqrt n$,
where we draw a codeword from $(P^\pm)^{\otimes n}$ and then its NS
variable $Z^\pm$ relative to $\sigma_*^{\otimes n}$. The summands
are i.i.d.\ and every letter used by $P^\pm$ has conditional mean
$C$ by Lemma~\ref{lem:cq-geometry}. Their variance is therefore
$V_\pm$. For $V_\pm>0$, the central limit theorem implies uniform
convergence of $F_n^\pm$ to $\Phi_{V_\pm}$. For $V_\pm=0$ we have
$F_n^\pm=\Phi_0$ for every $n$.

For each message we choose the ensemble with the smaller distribution
function at that message's testing threshold. Both ensembles have average
output $\sigma_*^{\otimes n}$, so we can decode the entire codebook with
one measurement. Taking $c>0$ fixed and $\gamma_n=n^{1/4}$ in
Proposition~\ref{prop:cq-one-shot}(a), we obtain
\begin{equation}\label{eq:cq-ach-bound}
 e_n^*\le(1+c)\E \min\{F_n^-(Z_n+n^{-1/4}),F_n^+(Z_n+n^{-1/4})\}
          +(2+c+c^{-1})e^{-n^{1/4}}.
\end{equation}
Here we used the distribution function to bound the strict lower tail.
Under the quantile coupling $Z_n\to Z$ almost surely. At $Z\ne0$
the minimum in~\eqref{eq:cq-ach-bound} tends to $g(Z)$. At $Z=0$ it
suffices to keep the $+$ branch when $V_+>0$, whose limit is
$1/2=g(0)$, and otherwise to use the trivial bound $1=g(0)$.
The integrand is at most one. Taking the upper limit under the expectation
by reverse Fatou and then letting $c\downarrow0$, we find
\begin{equation}\label{eq:cq-ach-conclusion}
 \limsup_n e_n^*\le\E g(Z).
\end{equation}

\emph{Converse.}
If $\widehat P_m$ is the type of
$f(m)$, we can test that codeword against its own product reference
by including all types in the mixture
\begin{equation*}
 \sigma_n=\frac1{\Lambda_n}
               \sum_{P\in\mathcal T_n}W_P^{\otimes n},\qquad
 \sigma_m=W_{\widehat P_m}^{\otimes n}.
\end{equation*}
Since $\supp W_{f(m)}\subseteq\supp\sigma_m$ and
$\sigma_m\le\Lambda_n\sigma_n$, Proposition~\ref{prop:cq-one-shot}(b)
applies to every code with slack $\gamma_n=\log\Lambda_n+n^{1/4}$.
Hence
\begin{equation}\label{eq:cq-conv-bound}
 e_n^*\ge\E g_n(Z_n-a_n)-2e^{-n^{1/4}/2},\qquad
 a_n=\frac{\log\Lambda_n+n^{1/4}}{\sqrt n}\longrightarrow0.
\end{equation}

For every $u\ne0$, we claim that
\begin{equation}\label{eq:cq-lower-envelope}
 \liminf_n g_n(u)\ge g(u).
\end{equation}
To see this, choose minimizing types along a subsequence realizing the
lower limit. Passing to a further subsequence, we may assume $P_n\to P$.
If $I(P;W)<C$, continuity leaves a fixed gap $\delta>0$ between capacity
and $I(P_n;W)$ for large $n$. By Chebyshev's inequality,
\[
 \Pr\{Z_{n,P_n}\le nC+\sqrt n\,u\}
 \ge1-\frac{m_2}{(\sqrt n\,\delta+u)^2}\longrightarrow1.
\]
Suppose instead that $P\in\Pi$. By Lemma~\ref{lem:cq-moments},
$v_n=V(P_n,W)$ tends to $v=V(P,W)\in[V_-,V_+]$, and the sum of
the centered absolute third moments is $O(n)$. If $v>0$, the variances
$v_n$ are bounded away from zero along the tail of the subsequence.
Since $\E Z_{n,P_n}\le nC$, the Berry--Esseen inequality implies
\begin{align*}
 \Pr\{Z_{n,P_n}\le nC+\sqrt n\,u\}
 &\ge\Pr\{Z_{n,P_n}-\E Z_{n,P_n}\le\sqrt n\,u\}\\
 &\ge\Phi_{v_n}(u)-O(n^{-1/2})\longrightarrow\Phi_v(u)\ge g(u).
\end{align*}
If $v=0$ and $u>0$, Chebyshev's inequality puts the same probability
above $1-v_n/u^2\to1$. For $v=0$ and $u<0$, the assertion is simply
nonnegativity, since then $V_-=0$. This establishes~\eqref{eq:cq-lower-envelope}.

To use this pointwise bound under the source law, choose $b>0$ with
$\Pr\{Z=b\}=0$. Under our coupling, almost surely
$Z_n-a_n\ge Z-b$ for all sufficiently large $n$. Since $Z-b\ne0$
almost surely, monotonicity and~\eqref{eq:cq-lower-envelope} give
$\liminf_n g_n(Z_n-a_n)\ge g(Z-b)$ almost surely. Fatou's lemma gives
\[
 \liminf_n\E g_n(Z_n-a_n)\ge\E g(Z-b).
\]
Let $b\downarrow0$ through values avoiding the at most countably many
atoms of $Z$. Bounded convergence yields
\begin{equation*}
 \liminf_n\E g_n(Z_n-a_n)\ge\E g(Z-).
\end{equation*}
Combining this with~\eqref{eq:cq-conv-bound} and the direct bound
\eqref{eq:cq-ach-conclusion} proves~\eqref{eq:cq-spectrum-bounds}.
The two bounds agree under the conditions of~\eqref{eq:cq-spectrum-limit},
since $g$ can jump only at zero.
\end{proof}

\subsection{Gaussian source fluctuations and maximal blocklength}

\begin{proof}[Proof of Theorem~\ref{thm:cq-main}]
Fix $k=k_n$ satisfying~\eqref{eq:cq-length-sequence} and put
\begin{equation*}
 S_n=\frac{\ell_k(M^k)-nC}{\sqrt n}.
\end{equation*}
By~\eqref{eq:cq-source-clt} and $k/n\to C/H$, Slutsky's theorem implies
\begin{equation*}
 S_n\xrightarrow{\,d\,} R+Y,\qquad Y\sim\mathcal N(0,w),\quad w=CV_s/H.
\end{equation*}
The two bounds of Proposition~\ref{prop:cq-spectrum} agree because
$R+Y$ has no atom at zero. This is the error limit~\eqref{eq:cq-error-limit}.

To invert this limit, we use the fact that $e^*(k,n)$ is nondecreasing
in $k$. Given a code for $k+1$ symbols, merge the decoding operators
of all one-letter extensions of each prefix $m$. As the codeword for
$m$ we use that of its extension with the smallest conditional error
among those of positive probability. The new decoder accepts $m$
whenever the old one accepted the chosen extension, so its error is
at most the old conditional average over extensions. Averaging over $m$
and taking the infimum over the original codes yields
$e^*(k,n)\le e^*(k+1,n)$.

For fixed $n$, every code also satisfies
\begin{align*}
 1-P_e
 &\le\Pr\{\ell_k(M^k)<kH/2\}
       +e^{-kH/2}\sum_m\Tr D_m\\
 &\le\Pr\{\ell_k(M^k)<kH/2\}+e^{-kH/2}d^n .
\end{align*}
Under either~\eqref{eq:cq-source-clt} or~\eqref{eq:cq-source-zero},
$(\ell_k-kH)/\sqrt k$ is tight, so the right side tends to zero as
$k\to\infty$ for fixed $n$. Thus $K(n,\varepsilon)$ is finite.

The law with distribution function $g$, convolved with $\mathcal N(0,w)$,
has distribution function $\mathcal E$. Its density
$R\mapsto\int\varphi((R-t)/\sqrt w)\,dg(t)/\sqrt w$ is continuous
and strictly positive, so $R_*=\mathcal E^{-1}(\varepsilon)$ exists
and is unique. Choose $R_-<R_*<R_+$ and consider the two lengths
\[
 k_n(R_\pm)=\left\lfloor\frac{nC+\sqrt n\,R_\pm}{H}\right\rfloor.
\]
By the error limit, $e^*(k_n(R_-),n)<\varepsilon<e^*(k_n(R_+),n)$
for large $n$. Monotonicity traps $K(n,\varepsilon)$ between
$k_n(R_-)$ and $k_n(R_+)-1$. Since we can take both offsets
arbitrarily close to $R_*$, \eqref{eq:cq-k-expansion} follows.
\end{proof}

\subsection{Degenerate source fluctuations}

\begin{proof}[Proof of Corollary~\ref{cor:cq-zero-source}]
Here~\eqref{eq:cq-source-zero} and~\eqref{eq:cq-length-sequence}
imply that $S_n\to R$ in probability. At each $R\ne0$ we can
therefore apply Proposition~\ref{prop:cq-spectrum} to conclude that
\begin{equation*}
 e^*(k_n,n)\longrightarrow g(R).
\end{equation*}
For every $0<\varepsilon<1$, the coefficient $g^{-1}(\varepsilon)$ in
\eqref{eq:cq-zero-coefficient} can be bracketed arbitrarily closely
by nonzero $R_-<g^{-1}(\varepsilon)<R_+$ with
\[
 g(R_-)<\varepsilon<g(R_+).
\]
When $V_-=0$ we have $g(R)=0$ to the left of zero, and if
$V_+=0$ we have $g(R)=1$ to its right. We may therefore use the same
integer bracketing argument as for Theorem~\ref{thm:cq-main}.
\end{proof}

\section{The higher-order terms for finite input alphabets}
\label{sec:cq-exotic-coefficient}

\subsection{Variance and loss of mutual information}\label{sec:sharp-variance}

In Section~\ref{sec:cq-exotic-main} we perturbed a capacity-achieving
distribution along a fixed direction. In the converse, however, we
must bound the variance for every type, including those that put mass
on nonperipheral letters. The same constant $\kappa$ controls all of
them near capacity. Example~\ref{ex:cq-zero-remainder}
shows that the power $3/2$ in the remainder cannot be improved.

\begin{lemma}[Deficit and variance on an exotic channel]\label{lem:cq-sharp-variance-deficit}
For a finite-input exotic channel, the constant
$\kappa$ in~\eqref{eq:cq-exotic-kappa} satisfies $0<\kappa<\infty$.
There are constants
$c,\delta_0>0$ such that, for every $P$ with
$\Delta(P)\le\delta_0$,
\begin{equation}\label{eq:cq-sharp-variance-deficit}
 V(P,W)^2\le\kappa\Delta(P)+c\Delta(P)^{3/2}.
\end{equation}
For each fixed $h\in\mathcal H$, put $P_t=P_0+th$. As $t\downarrow0$,
\begin{equation}\label{eq:cq-exotic-expansions}
 I(P_t;W)=C-A_ht^2+O(t^3),\qquad
 V(P_t,W)=B_ht+O(t^2).
\end{equation}
If $Z_t$ is obtained by first drawing $x\sim P_t$ and then the NS
variable of $(W_x,W_{P_t})$, it also satisfies
\[
 \Var(Z_t)=B_ht+O(t^2),\qquad
 \E|Z_t-\E Z_t|^3=O(t).
\]
\end{lemma}
\begin{proof}
To bound $\kappa$, we compare the gain $B_h$ to the displacement $W_h$
of the average output. For $h\in\mathcal H$, $P_0+th$ is feasible for
all sufficiently small $t>0$. The gain $B_h$ is nonnegative because
$r_x=0$ on $\mathcal X_{\rm ca}$ and $h_x\ge0$ elsewhere.
Averaging~\eqref{eq:cq-variance-dual-certificates} under $P_0+th$
and using peripheral support and $\Tr B_+\sigma_*=0$, we obtain
$B_h\le\Tr B_+W_h\le\|B_+\|_\infty\|W_h\|_1$.
To compare this last norm with $\mathcal A$, let
\[
 \alpha_0=\min_{\substack{X=X^\dagger,\ \Tr X=0\\\|X\|_2=1}}
                 \mathcal A(X)>0.
\]
The minimum is positive by compactness and positive definiteness.
Together with $\|X\|_1\le\sqrt d\,\|X\|_2$, this implies
\[
 B_h^2\le\|B_+\|_\infty^2\|W_h\|_1^2
 \le\frac{d\|B_+\|_\infty^2}{\alpha_0}\mathcal A(W_h).
\]
In particular $W_h=0$ forces $B_h=0$, and the ratios defining $\kappa$
are bounded. For an exotic input $x_0$ the direction $h=\delta_{x_0}-P_0$
has $B_h=r_{x_0}>0$ and hence $W_h\ne0$, proving that $\kappa>0$.

Now let $P$ have small deficit $\Delta=\Delta(P)$, and put
$X=W_P-\sigma_*$. By~\eqref{eq:cq-deficit-identity}
and Pinsker's inequality, $\|X\|_1=O(\sqrt\Delta)$. The same identity
bounds the total mass outside the peripheral set by $O(\Delta)$,
since the finitely many nonzero $\Delta_x$ are bounded away from zero.
We redistribute this mass according to $P_0$, obtaining a peripheral
distribution $P^E$. Then $h=P^E-P_0\in\mathcal H$ and
\[
 W_h=X+O(\Delta),\qquad B_h=r(P)+O(\Delta),\qquad
 r(P)=O(\sqrt\Delta).
\]
The last estimate follows from $B_h\le\|B_+\|_\infty\|W_h\|_1$.
Only the output displacement enters the Taylor expansion, so small
$\|X\|_1$ suffices for the uniform estimate
\[
 D(\sigma_*+X\Vert\sigma_*)=\mathcal A(X)+O(\|X\|_1^3).
\]
Since $\mathcal A(W_h)=\mathcal A(X)+O(\Delta^{3/2})$ and
$B_h^2\le\kappa\mathcal A(W_h)$, it follows that
\begin{equation}\label{eq:cq-sharp-raw-variance}
 r(P)^2\le\kappa\mathcal A(X)+O(\Delta^{3/2})
 \le\kappa\Delta+O(\Delta^{3/2}).
\end{equation}
It remains to replace $r(P)$ by $V(P,W)$. For a state $\rho$
and a positive definite reference $\sigma$, we have
\begin{equation}\label{eq:rep-sd}
 \sqrt{V(\rho\Vert\sigma)}
 =\bigl\|\bigl(\log\rho-\log\sigma-D(\rho\Vert\sigma)\bigr)
   \sqrt\rho\,\bigr\|_2 .
\end{equation}
If $\sigma'$ is a second positive definite reference and $E=\log\sigma-\log\sigma'$, then
$\log\rho-\log\sigma'=\log\rho-\log\sigma+E$ and
$D(\rho\Vert\sigma')=D(\rho\Vert\sigma)+\Tr\rho E$, and the triangle
inequality in~\eqref{eq:rep-sd} gives
\begin{equation}\label{eq:rep-sd-change}
 \bigl|\sqrt{V(\rho\Vert\sigma')}-\sqrt{V(\rho\Vert\sigma)}\bigr|
 \le\bigl\|(E-\Tr\rho E)\sqrt\rho\,\bigr\|_2\le\|E\|_\infty .
\end{equation}
Since $\sigma_*$ is positive definite and $\|W_P-\sigma_*\|_1=O(\sqrt\Delta)$,
we have $\delta:=\|\log W_P-\log\sigma_*\|_\infty=O(\sqrt\Delta)$.
For $\rho=W_x$, $\sigma=\sigma_*$ and $\sigma'=W_P$,
\eqref{eq:rep-sd-change} gives
$|V(W_x\Vert W_P)-r_x|\le2\delta\sqrt{r_x}+\delta^2$. Averaging over $P$ gives
\[
 |V(P,W)-r(P)|\le2\delta\sum_xP(x)\sqrt{r_x}+\delta^2
 \le\frac{2\delta\,r(P)}{\sqrt{r_{\min}}}+\delta^2=O(\Delta),
\]
where $r_{\min}$ is the smallest positive $r_x$ and we used
$r(P)=O(\sqrt\Delta)$. Squaring introduces an error
$O(\Delta^{3/2})$ in~\eqref{eq:cq-sharp-raw-variance}, as required.

Finally, $P_t=P_0+th$ is supported on peripheral letters and
$W_{P_t}=\sigma_*+tW_h$. Thus
\[
 \Delta(P_t)=D(W_{P_t}\Vert\sigma_*)=A_ht^2+O(t^3),
 \qquad r(P_t)=tB_h.
\]
The estimate $V(P,W)=r(P)+O(\Delta(P))$ just proved now yields
$V(P_t,W)=tB_h+O(t^2)$. The unconditional NS variance includes one
more term, the variance of $D(W_x\Vert W_{P_t})$ over $x\sim P_t$.
All these conditional means equal $C+O(t)$, since
$\|\log W_{P_t}-\log\sigma_*\|_\infty=O(t)$. The additional variance
is therefore $O(t^2)$, and $\Var Z_t=tB_h+O(t^2)$.
The finitely many positive eigenvalues of the letter states
are bounded away from zero and $W_{P_t}$ stays uniformly positive.
Thus $|Z_t-\E Z_t|\le m_0$ for a constant $m_0$, and
$\E|Z_t-\E Z_t|^3\le m_0\Var Z_t=O(t)$.
\end{proof}

\begin{proof}[Proof of Proposition~\ref{prop:cq-kappa-program}]
We may normalize any direction with $B_h>0$ by $B_h=1$. Its cost after
normalization is $\mathcal A(W_h)/B_h^2$, so the infimum of the stated
program is $1/\kappa$. To see that a minimizer exists, take the linear
image of the polyhedral cone $\mathcal H$ under $h\mapsto(W_h,B_h)$.
This image is a closed polyhedral cone. Its slice at $B_h=1$ is
nonempty by Lemma~\ref{lem:cq-sharp-variance-deficit}, and the positive
definite form $\mathcal A$ has compact sublevel sets on the matrix
coordinate. The minimum on the slice is therefore attained.
\end{proof}

\subsubsection{Products of channels}\label{sec:products}

\begin{proof}[Proof of Proposition~\ref{prop:cq-kappa-product}]
We compare each joint perturbation with its two marginals. The gain
will add exactly, while the cost can only increase if the perturbation
correlates the two outputs.

Write $C_i,\sigma_i,\mathcal H_i$ for the capacities, common
capacity-achieving outputs and cones of the factors. Let $P_i$ have
support $\mathcal X_{{\rm ca},i}$ and satisfy $I(P_i;W_i)=C_i$.
For any joint input distribution $p$ with marginals $p_1,p_2$, entropy subadditivity implies
\[
 I(p;W_1\otimes W_2)
 \le I(p_1;W_1)+I(p_2;W_2)\le C_1+C_2.
\]
Equality holds for $P_1\otimes P_2$. Conversely, each marginal of
a capacity-achieving joint law must attain its own capacity. Hence the
union of supports for the product channel is
$\mathcal X_{{\rm ca},1}\times\mathcal X_{{\rm ca},2}$, and the common
output state is $\sigma_1\otimes\sigma_2$. By additivity of relative
entropy and~\eqref{eq:cq-radius}, the peripheral letters likewise form
$\mathcal X_{{\rm per},1}\times\mathcal X_{{\rm per},2}$. The information
variance of $(x,y)$ relative to the product output is $r_{1,x}+r_{2,y}$.
It vanishes on the support of every capacity-achieving joint law, so
the product has $V_+=0$.

For a direction $h=(h_{xy})$ in the product cone, let
$h_1(x)=\sum_yh_{xy}$ and $h_2(y)=\sum_xh_{xy}$. The support and
zero-sum conditions pass to marginals, and if
$x\notin\mathcal X_{{\rm ca},1}$ then every $h_{xy}$ is nonnegative.
The same holds for $y$, so $h_i\in\mathcal H_i$ for $i=1,2$. Write
\[
 X=\sum_{x,y}h_{xy}W_{1,x}\otimes W_{2,y},\qquad
 X_i=\sum_xh_i(x)W_{i,x},\qquad b_i=B_{h_i}.
\]
Here $X_i$ are the partial traces of $X$, and the product gain
is $B_h=b_1+b_2$.

To compare costs, denote the quadratic forms at $\sigma_i$ and
$\sigma_1\otimes\sigma_2$ by $\mathcal A_i$ and $\mathcal A_{12}$.
For small $t$ put $\rho_t=\sigma_1\otimes\sigma_2+tX$. Dropping
the mutual information of its two outputs from the identity
\[
 D(\rho_t\Vert\sigma_1\otimes\sigma_2)
 =D((\rho_t)_1\Vert\sigma_1)
  +D((\rho_t)_2\Vert\sigma_2)
  +D(\rho_t\Vert(\rho_t)_1\otimes(\rho_t)_2)
\]
and comparing the quadratic terms at $t=0$ yields
\begin{equation}\label{eq:cq-product-hessian}
 \mathcal A_{12}(X)
 \ge\mathcal A_1(X_1)+\mathcal A_2(X_2).
\end{equation}
Equality holds for tangent vectors of product form,
$X=X_1\otimes\sigma_2+\sigma_1\otimes X_2$. Along the curve
$(\sigma_1+tX_1)\otimes(\sigma_2+tX_2)$ the mutual information vanishes
identically. The curve has tangent $X$ and the first derivative of the
relative entropy at its reference is zero, so it has the same quadratic
coefficient as the line $\rho_t$.

With $\kappa_i=\kappa(W_i)$ and $a_i=\mathcal A_i(X_i)$, we have
$0\le b_i\le\sqrt{\kappa_i a_i}$. There are two boundary cases.
If $a_i=0$, then $X_i=0$, and $P_i+th_i$ remains peripheral with
output $\sigma_i$ for small positive $t$. This input distribution achieves capacity,
so its variance $tb_i$ must vanish. For a nonexotic factor every
peripheral letter has zero variance, whence $b_i=0=\kappa_i$.
Now Cauchy--Schwarz and~\eqref{eq:cq-product-hessian} imply
\[
 B_h^2\le
 (\sqrt{\kappa_1a_1}+\sqrt{\kappa_2a_2})^2
 \le(\kappa_1+\kappa_2)(a_1+a_2)
 \le(\kappa_1+\kappa_2)\mathcal A_{12}(X).
\]
Taking the supremum over $h$ proves the upper bound.

For the reverse inequality we can attain equality in each of these
comparisons. In each exotic factor a minimizer in
Proposition~\ref{prop:cq-kappa-program} has gain $1$ and cost
$1/\kappa_i$. Scaling it by $\kappa_i$ produces a direction
$\widetilde h_i$ with both gain and cost equal to $\kappa_i$. For a
nonexotic factor put $\widetilde h_i=0$. We take the joint direction
\[
 h_{xy}=\widetilde h_1(x)P_2(y)
             +P_1(x)\widetilde h_2(y).
\]
Outside $\mathcal X_{{\rm ca},1}\times\mathcal X_{{\rm ca},2}$, each
nonzero term is nonnegative, so $h$ belongs to the product cone. Its
gain is $\kappa_1+\kappa_2$ and its output displacement is of product
form, hence has the same cost by equality in~\eqref{eq:cq-product-hessian}.
If $\kappa_1+\kappa_2>0$, the ratio $B_h^2/\mathcal A_{12}(X)$ is
therefore exactly $\kappa_1+\kappa_2$. If both constants vanish,
the upper bound already settles the claim.
\end{proof}

\subsection{Comparison with the self-information}\label{sec:sharp-main}

To determine $K(n,\varepsilon)H$ to within a constant, we first
estimate the error to within $O(n^{-1/2})$. We do this by comparing
the self-information of the source word with a random threshold
that depends only on the channel and $n$. At this stage we need
only a bound on the probability of a unit interval,
\begin{equation}\label{eq:unit-mass}
 \sup_a\Pr\{a\le\ell_k\le a+1\}=O(n^{-1/2}).
\end{equation}
It follows from~\eqref{eq:source-information-be} when
$k=nC/H+O(\sqrt n)$. If the pair of thresholds
$(\vartheta,\vartheta')$ is independent of the source, conditioning
on the pair gives
\[
 \bigl|\Pr\{\ell_k\ge\vartheta'\}-\Pr\{\ell_k\ge\vartheta\}\bigr|
 \le\frac{K\bigl[1+\E|\vartheta'-\vartheta|\bigr]}{\sqrt n},
\]
since at most $1+|\vartheta'-\vartheta|$ unit intervals suffice to
cover the interval between them.

\begin{proposition}[Comparison with the self-information]\label{prop:cq-self-information}
Suppose the channel has a finite input alphabet and the source
satisfies~\eqref{eq:unit-mass}. Let $U$ have distribution function $g$
and take $U$ and $T_\kappa$ independent of the source, the latter
variable being needed only for exotic channels.
For nonexotic channels,
\[
 e^*(k,n)=\Pr\bigl\{\ell_k\ge nC+\sqrt n\,U+\tfrac12\log n\bigr\}
          +O(n^{-1/2}).
\]
For exotic channels,
\[
 e^*(k,n)=\Pr\Bigl\{\ell_k\ge nC+n^{1/3}T_\kappa
   +\bigl(\tfrac12+\tfrac16\,\1\{T_\kappa>0\}\bigr)\log n\Bigr\}
   +O(n^{-1/2}).
\]
\end{proposition}

Sections~\ref{sec:general-converse} and~\ref{sec:exotic-tilt} give
the two converses. In Section~\ref{sec:sharp-encoding} we choose an
input distribution for each word and apply the decoding bounds of
Appendix~\ref{sec:sharp-decoder}. Only in Section~\ref{sec:sharp-inversion}
do we replace the self-information by a Gaussian variable and invert
the two error formulas to prove Theorems~\ref{thm:cq-exotic-coefficient}
and~\ref{thm:cq-log-remainder}.

The type mixture used in Section~\ref{sec:cq-main-proof} already
costs us a multiple of $\log n$. To see the logarithmic term we have
to be more economical in the choice of reference. For nonexotic channels it suffices to
approximate the average outputs on the scale $n^{-1/2}$ and give
more weight to the points near $\sigma_*$. For an exotic channel,
the useful input distributions vary on
the scale $n^{-1/3}$, whereas the output states can be distinguished
on the scale $n^{-1/2}$. Their ratio $n^{1/6}$ accounts for the
additional $\frac16\log n$ on the positive part of the threshold.

The one-letter reference states below stay uniformly positive.
With a finite input alphabet, the centered NS summands are
therefore uniformly bounded. Including the independent logistic
variable $L$ of Lemma~\ref{lem:logistic-test} as one
more summand, the sum of third absolute centered moments is at most
a constant times the total variance $s^2$, since $L$ has positive
variance and finite third moment. Thus at standardized threshold
$y$ the normal approximation costs at most
$K/[s(1+|y|^3)]$, by Section~\ref{sec:cq-probability}.

\subsection{Converse for nonexotic channels}\label{sec:general-converse}

To prove the first lower bound of Proposition~\ref{prop:cq-self-information},
we compare the standard deviation at a given input distribution $P$
with the range available at capacity. Write
\[
 \eta(P)=\operatorname{dist}\bigl(\sqrt{r(P)},[\sqrt{V_-},\sqrt{V_+}]\bigr).
\]
For a finite nonexotic channel,
\begin{equation}\label{eq:finite-distance}
 \eta(P)\le K\sqrt{\Delta(P)} .
\end{equation}
Averaging~\eqref{eq:cq-variance-dual-certificates} as in
Lemma~\ref{lem:cq-deficit-geometry} shows that the
distance of $r(P)$ from $[V_-,V_+]$ is $O(\sqrt{\Delta(P)})$.
We can take square roots at either positive endpoint, and no
estimate from below is needed at zero. If $V_+=0$, every
peripheral letter has $r_x=0$, so $r_x\le K\Delta_x$ by finiteness
and $r(P)\le K\Delta(P)$.

We now isolate the part of the converse that applies also to
the compact channel images of Section~\ref{sec:cq-extensions}.
We work on the joint support of the channel outputs and identify
an input with its output state.
For the empirical distribution $P$ of the letter states in a
codeword we then have
\[
 W_P=\int\rho\,dP(\rho),\qquad r(P)=\int V(\rho\Vert\sigma_*)\,dP(\rho),
 \qquad\Delta(P)=C-S(W_P)+\int S(\rho)\,dP(\rho).
\]
The identities~\eqref{eq:cq-relative-identity}
and~\eqref{eq:cq-deficit-identity} apply since $P$ has finite support.

\paragraph{Choosing the reference state.}
If the codeword for $m$ has type $P$, we use a product
reference $\xi^{\otimes n}$ with $\xi=\xi(P)$. Suppose a
common mixture $\bar\sigma_n$ assigns weight $w_\xi$ to this
reference. Since $\xi^{\otimes n}\le w_\xi^{-1}\bar\sigma_n$,
the penalty in Lemma~\ref{lem:logistic-test} is at most $n^{-1/2}$
if we choose the thresholds so that
\[
 p_m e^{a_m}/w_\xi\le n^{-1/2},
 \qquad\text{or equivalently}\qquad
 a_m\le\ell_k(m)-\tfrac12\log n+\log w_\xi .
\]
Let $Z$ be the NS variable of the codeword relative to $\xi^{\otimes n}$
and put $\mu=\E(Z+L)$. The largest permitted value of $a_m-\mu$ is
$\ell_k(m)-\frac12\log n-(\mu-\log w_\xi)$. We therefore want
$\mu-\log w_\xi$ to stay below $nC$ by a fixed fraction of
$n\Delta(P)$, up to a bounded error.

With $\xi=W_P$ the mean would be $nC-n\Delta(P)$, but we would
have to assign a weight to every distinct average output. Instead
we approximate the midpoint $\tau_P=(W_P+\sigma_*)/2$.
The midpoint is uniformly positive and, by convexity,
$D(W_P\Vert\tau_P)\le\Delta(P)/2$. This leaves room for both
the approximation error and the cost $-\log w_\xi$.

Write $\Delta=\Delta(P)$. Starting with $\sigma_*$, form a maximal
$n^{-1/2}$-separated set $\mathcal R_n$ by adding midpoints $\tau_P$
for types of length $n$. We use the Hilbert--Schmidt distance.
For each $P$ take a nearest point $\xi=\xi(P)$ to $\tau_P$ in
$\mathcal R_n$. By maximality,
$\|\xi-\tau_P\|_2\le n^{-1/2}$. We give more weight to points
near $\sigma_*$. For $0<b\le1/8$, put
\[
 \bar\sigma_n=\sum_{\xi\in\mathcal R_n}w_\xi\,\xi^{\otimes n},\qquad
 w_\xi=\frac{\exp(-bn\|\xi-\sigma_*\|_2^2)}
            {\sum_{\xi'\in\mathcal R_n}\exp(-bn\|\xi'-\sigma_*\|_2^2)} .
\]
The normalizing sum is at least $1$, because $\sigma_*\in\mathcal R_n$, and
it is bounded independently of $n$. By volume comparison the ball of radius
$j/\sqrt n$ about $\sigma_*$ contains at most $(1+2j)^{d^2-1}$ points of
$\mathcal R_n$. By Pinsker's inequality and the deficit
identity~\eqref{eq:cq-deficit-identity},
$\|\tau_P-\sigma_*\|_2\le\frac12\|W_P-\sigma_*\|_1\le\sqrt{\Delta/2}$, so
$n\|\xi-\sigma_*\|_2^2\le2+n\Delta$ and
\begin{equation}\label{eq:rep-weight}
 -\log w_\xi\le\tfrac18n\Delta+O(1).
\end{equation}

Let $s$ be the standard deviation of $Z+L$. We claim that
\begin{equation}\label{eq:midpoint-moments}
 \mu-\log w_\xi\le nC-\tfrac18n\Delta+O(1),\qquad
 |s-\sqrt{nr(P)}|\le K\bigl[1+\sqrt{n\Delta}\bigr].
\end{equation}
For the mean, \eqref{eq:cq-relative-identity} gives
$\mu=n[C-\Delta+D(W_P\Vert\xi)]$, and
\begin{align*}
 D(W_P\Vert\xi)
 &=D(W_P\Vert\tau_P)+D(\tau_P\Vert\xi)
       +\Tr(W_P-\tau_P)(\log\tau_P-\log\xi)\\
 &\le\tfrac12 D(W_P\Vert\sigma_*)+O\bigl(n^{-1}+\sqrt{\Delta/n}\bigr)
 \le\tfrac34\Delta+O(n^{-1}).
\end{align*}
Convexity in the second argument gives the bound on the first term.
For the other two we used $\|W_P-\tau_P\|_1\le\sqrt{\Delta/2}$ and
the uniform estimates $D(\tau_P\Vert\xi)=O(\|\tau_P-\xi\|_2^2)$ and
$\|\log\tau_P-\log\xi\|_\infty=O(\|\tau_P-\xi\|_2)$ on the set of
midpoints.
Hence $\mu\le nC-\frac14n\Delta+O(1)$, and the first bound follows
from~\eqref{eq:rep-weight}. For the standard deviation,
\eqref{eq:rep-sd-change} shows that replacing the reference $\sigma_*$ by
$\xi$ changes the standard deviation of each one-letter NS variable by at
most $\|\log\xi-\log\sigma_*\|_\infty=O(n^{-1/2}+\sqrt\Delta)$. By the
triangle inequality in $\ell^2$ over the $n$ positions,
$|\sqrt{\Var Z}-\sqrt{nr(P)}|=O(1+\sqrt{n\Delta})$, and adding the
independent variable $L$ changes the standard deviation by at most
$\sqrt{\Var L}$.

\begin{lemma}[A converse in terms of the standard deviation]\label{lem:distance-converse}
Let the channel image be compact, with $C>0$, and suppose the source
satisfies~\eqref{eq:unit-mass}. Assume that $\eta(P)\to0$ uniformly
as $\Delta(P)\to0$. For some $q_n\ge1$ with $q_n=o(\sqrt n)$,
suppose that every type $P$ of length $n$ satisfies
\begin{equation}\label{eq:distance-control}
 \sqrt n\,\eta(P)\le K\bigl[q_n+\sqrt{nq_n\Delta(P)}\bigr].
\end{equation}
If $V_-=0<V_+$, we also require the moment bound
\begin{equation}\label{eq:fixed-third}
 \sum_{i=1}^n\E|Z_i-\E Z_i|^3+\E|L|^3\le K q_n s^2
\end{equation}
uniformly over codewords of sufficiently small deficit. Here
$Z=\sum_i Z_i$ is the sum of the independent one-letter NS variables
for the reference $\xi(P)$ chosen above, $L$ is an independent
standard logistic variable and $s^2=\Var(Z+L)$.

Then every code satisfies
\begin{equation}\label{eq:ordinary-converse}
 P_e\ge\Pr\bigl\{\ell_k\ge nC+\sqrt n\,U+\tfrac12\log n\bigr\}
        -O(q_n/\sqrt n),
\end{equation}
where $U$ has distribution function $g$ and is independent of the source.
The constant in the error term is independent of the code.
\end{lemma}

\begin{proof}
\emph{The testing bound.}
Let $z_n=\sqrt{2\log(\sqrt n/q_n)}$, and put $V(z)=V_+$ for $z\ge0$ and
$V(z)=V_-$ for $z<0$. We call $z$ \emph{admissible} if $|z|\le z_n$ and,
in case $V_-=0$, also $z\ge0$. With a constant $K$ to be chosen, let
\[
 a=a(z,P)=nC+\sqrt{nV(z)}\,z+Kq_n(1+z^2)+\log w_\xi .
\]
We shall show that, for $K$ large enough, every type $P$ and every
admissible $z$ satisfy
\begin{equation}\label{eq:rep-claim}
 \Pr\{Z+L\le a\}\ge\Phi(z)-O(q_n/\sqrt n).
\end{equation}
The moment bounds give, for any prescribed $K_0>0$ and $K$
sufficiently large,
\begin{equation}\label{eq:rep-gap}
 a-\mu\ge sz+K_0q_n,\qquad
 a-\mu\ge\sqrt{nV(z)}\,z+cn\Delta+K_0q_n(1+z^2).
\end{equation}
The second inequality is the bound on $\mu-\log w_\xi$. For the first, the
definition of $\eta(P)$, the bound on $s$
and~\eqref{eq:distance-control} give, for either sign of $z$,
\[
 sz\le\sqrt{nV(z)}\,z+c'|z|\bigl(q_n+\sqrt{nq_n\Delta}\bigr).
\]
The last term is absorbed by $cn\Delta$ and the shift $Kq_n(1+z^2)$,
since $|z|\sqrt{nq_n\Delta}\le\epsilon n\Delta+q_nz^2/(4\epsilon)$
for every $\epsilon>0$.

Put $y=(a-\mu)/s$, so $y\ge z+K_0q_n/s$. To prove~\eqref{eq:rep-claim},
we use the fact that $\xi\ge\sigma_*/2$. Thus each $Z_i$ is bounded
above, and its third absolute moment is uniformly bounded since
$u|\log u|^3$ is bounded on $[0,1]$. In particular $s^2=O(n)$.

\emph{Deficit bounded away from zero.} If $\Delta\ge\delta_0$ for a fixed
$\delta_0>0$, the second inequality in~\eqref{eq:rep-gap} gives
$a-\mu\ge c''n$. Chebyshev's inequality yields $\Pr\{Z+L>a\}=O(1/n)$.

\emph{Near capacity, $V_->0$.} For small enough $\delta_0$ we have
$\eta(P)\le\sqrt{V_-}/2$ whenever $\Delta\le\delta_0$.
Decreasing $\delta_0$ if necessary, we get $s\ge c''\sqrt n$
from~\eqref{eq:midpoint-moments}. The sum of the third absolute
centered moments is $O(n)$, so Berry--Esseen gives
$\Pr\{Z+L\le a\}\ge\Phi(y)-O(n^{-1/2})\ge\Phi(z)-O(n^{-1/2})$.

\emph{Near capacity, $V_-=0<V_+$.} Here $z\ge0$, but $s$ may be
small. By~\eqref{eq:fixed-third} and the nonuniform Berry--Esseen
bound of Section~\ref{sec:cq-probability},
\[
 \bigl|\Pr\{Z+L\le a\}-\Phi(y)\bigr|\le\frac{K'q_n}{s(1+|y|^3)} .
\]
If $z>1$, then
$s(1+y^3)\ge sy=a-\mu\ge\sqrt{nV_+}$, so the Berry--Esseen error is
$O(q_n/\sqrt n)$. If $0\le z\le1$ and $s\le K_0q_n/3$, then $a-\mu\ge3s$, and
Cantelli's inequality gives $\Pr\{Z+L\le a\}\ge\frac9{10}>\Phi(1)$. If
$0\le z\le1$ and $s>K_0q_n/3$, then $K_0q_n/s<3$, hence
$\Phi(y)\ge\Phi(z)+\varphi(4)K_0q_n/s$ and
\begin{equation}\label{eq:small-score}
 \Pr\{Z+L\le a\}\ge\Phi(z)+\bigl(K_0\varphi(4)-K'\bigr)\frac{q_n}{s}
 \ge\Phi(z)
\end{equation}
as soon as $K_0\ge K'/\varphi(4)$.

\emph{$V_+=0$.} Again $z\ge0$, and~\eqref{eq:distance-control} with the
bound on $s$ gives $s^2\le K''(q_n^2+nq_n\Delta)$. The centered NS summands
are bounded above, so the one-sided Bernstein inequality for their sum and the exponential
tail of $L$, each used at $(a-\mu)/2$, give
\begin{align*}
 \Pr\{Z+L>a\}
 &\le2\exp\bigl[-c'\min\{(a-\mu)^2/s^2,\,a-\mu\}\bigr]\\
 &\le2\exp\bigl[-c''K_0(1+z^2)\bigr]\le1-\Phi(z)
\end{align*}
for $K_0$ large enough. For the second inequality,
\eqref{eq:rep-gap} gives $a-\mu\ge K_0 q_n(1+z^2)$ and
$s^2\le c_2 q_n(a-\mu)$ when $K_0\ge1$.

We fix $K_0$ so large that the last two cases hold, and then $K$ so
that~\eqref{eq:rep-gap} holds.

\emph{The random threshold.} For real $z$ let
\[
 b_n(z)=nC+\sqrt{nV(z)}\,z+\tfrac12\log n+Kq_n(1+z^2),
\]
a function that is increasing on the admissible range because
$q_nz_n=o(\sqrt n)$.
For a source word $m$ let $z(m)$ be the largest admissible $z$ with
$b_n(z)\le\ell_k(m)$, and let $\mathcal M_0$ be the set of words for which
such a $z$ exists. For $m\in\mathcal M_0$ put
$a_m=b_n(z(m))-\frac12\log n+\log w_\xi$, using the net point
for the type of $f(m)$. This meets the threshold constraint since
$b_n(z(m))\le\ell_k(m)$. Thus~\eqref{eq:cq-logistic-test}
and~\eqref{eq:rep-claim} give
\[
 P_e\ge\sum_{m\in\mathcal M_0}p_m\,\Phi\bigl(z(m)\bigr)-O(q_n/\sqrt n).
\]
Now let $G$ be a standard normal variable independent of the source, and
put $\widehat G=G$ if $V_->0$ and $\widehat G=G_+$ otherwise. On the
event $\{|G|\le z_n,\ b_n(\widehat G)\le\ell_k(m)\}$ the number
$\widehat G$ is admissible, hence $m\in\mathcal M_0$ and
$G\le\widehat G\le z(m)$. Since
$\Pr\{|G|>z_n\}\le2e^{-z_n^2/2}=2q_n/\sqrt n$, averaging over the source
gives
\[
 P_e\ge\Pr\{\ell_k\ge b_n(\widehat G)\}-O(q_n/\sqrt n).
\]
Finally $\sqrt{nV(\widehat G)}\,\widehat G=\sqrt n\,U$, where $U$ has
distribution function $g$, and by~\eqref{eq:unit-mass} removing the
shift $Kq_n(1+\widehat G^2)$ from the threshold changes the probability by
$O(q_n/\sqrt n)$. This proves~\eqref{eq:ordinary-converse}.
\end{proof}

For a finite nonexotic channel, \eqref{eq:finite-distance} gives
\eqref{eq:distance-control} with $q_n=1$. The bounded summands
in Section~\ref{sec:sharp-main} give~\eqref{eq:fixed-third} with
the same choice. Lemma~\ref{lem:distance-converse} therefore proves
the first converse in Proposition~\ref{prop:cq-self-information}.

\subsection{Converse for exotic channels}\label{sec:exotic-tilt}

Fix a minimizer $h$ in Proposition~\ref{prop:cq-kappa-program},
so $B_h=1$ and $A_h=1/\kappa$. In the direct proof we will use
the input distribution $P_0+th$, whose average output is
$\sigma_*+tW_h$. For the converse we need a bound for every
codeword, whatever its type. We choose a family of reference
states with the same derivative $W_h$ at zero, but with logarithm
affine in $t$ up to a scalar. The first-order optimality condition
for $h$ will then relate the change in relative entropy of each
letter state to its variance $r_x$.

\begin{lemma}[Tilted reference states]\label{lem:cq-tilt}
Let $\Xi_h=\mathrm D\log[\sigma_*](W_h)$. Then
$\Tr\Xi_h\sigma_*=0$ and $\Tr\Xi_h W_h=2/\kappa$. There is a
constant $c>0$ such that
\begin{equation}\label{eq:tilt-certificate}
 \Tr\Xi_h W_x\ge 2r_x/\kappa-c\Delta_x\qquad(x\in\mathcal X).
\end{equation}
The states
\[
 \sigma_t=\exp(\log\sigma_*+t\Xi_h-\psi(t)I),\qquad
 \psi(t)=\log\Tr\exp(\log\sigma_*+t\Xi_h)
\]
satisfy $\sigma'_0=W_h$ and $\psi(t)=t^2/\kappa+O(t^3)$.
\end{lemma}
\begin{proof}
The integral formula for $\mathrm D\log[\sigma_*]$ gives
$\Tr\Xi_h\sigma_*=\Tr W_h=0$, since
$\int_0^\infty(\sigma_*+sI)^{-1}\sigma_*(\sigma_*+sI)^{-1}\,ds=I$.
Also $\Tr\Xi_h W_h=2\mathcal A(W_h)=2/\kappa$.

For peripheral $x$, $\delta_x-P_0\in\mathcal H$. Since $r(P_0)=0$,
the direction
\[
 h_\epsilon=\frac{h+\epsilon(\delta_x-P_0)}{1+\epsilon r_x}
\]
belongs to $\mathcal H$ and satisfies $B_{h_\epsilon}=1$ for every
$\epsilon\ge0$. Minimality of $h$ gives
\[
 0\le\left.\frac{d}{d\epsilon}
 \frac{\mathcal A\bigl(W_h+\epsilon(W_x-\sigma_*)\bigr)}
      {(1+\epsilon r_x)^2}\right|_{\epsilon=0}
 =\Tr\Xi_h W_x-\frac{2r_x}{\kappa}.
\]
For the finitely many nonperipheral letters $\Delta_x>0$, so
\eqref{eq:tilt-certificate} holds once
$c\Delta_x\ge 2r_x/\kappa+\|\Xi_h\|_\infty$ for each of them.

Differentiation under the trace gives $\psi'(t)=\Tr\Xi_h\sigma_t$,
so $\psi'(0)=0$. The derivative of the exponential at $\log\sigma_*$
inverts $\mathrm D\log[\sigma_*]$. Thus $\sigma'_0=W_h$ and
$\psi''(0)=\Tr\Xi_h W_h=2/\kappa$, as claimed.
\end{proof}

This is the quantum counterpart of the tilt used by Fang and
Song~\cite[Section~9.2]{FS26}. For each input $x$ and all small
$t\ge0$ the relative entropy satisfies
\begin{align*}
 D(W_x\Vert\sigma_t)
 &=C-\Delta_x-t\Tr\Xi_h W_x+\psi(t)\\
 &\le C-(1-ct)\Delta_x-\frac{2tr_x}{\kappa}+\frac{t^2}{\kappa}+O(t^3).
\end{align*}
The inequality follows from~\eqref{eq:tilt-certificate}.
For a word of type $P$, let $Z$ be the NS sum relative to
$\sigma_t^{\otimes n}$. The mean $\mu$ and variance $s^2$ of $Z+L$
satisfy
\begin{align}
 \mu&\le nC-2nt\,r(P)/\kappa+nt^2/\kappa+O(nt^3),\notag\\
 s^2&\le n(1+ct)r(P)+cnt^2+\Var L .\label{eq:tilted-moments}
\end{align}
The mean bound follows by summing over positions and dropping the
nonpositive term in $\Delta_x$. For the variance, the change of
reference bound~\eqref{eq:rep-sd-change} gives
$\sqrt{V(W_x\Vert\sigma_t)}\le\sqrt{r_x}+O(t)$. After squaring and
averaging, the cross term is $O(t\,r(P))$ since
$\sum_xP(x)\sqrt{r_x}\le r(P)/\sqrt{r_{\min}}$, where $r_{\min}$
is the smallest positive $r_x$.

\paragraph{Optimizing the tilt.}
For small $t>0$ the second bound in~\eqref{eq:tilted-moments} gives
\[
 -\frac{2nt\,r(P)}{\kappa}
 \le-\frac{2ts^2}{\kappa(1+ct)}+O(nt^3+t).
\]
Completing the square in $s$ therefore gives, for every $z\ge0$,
\begin{equation}\label{eq:tilted-optimization}
 \mu+sz\le nC+\frac{nt^2}{\kappa}+\frac{\kappa z^2}{8t}
                    +O(nt^3+t+z^2).
\end{equation}
For $z>0$ the minimum of $nt^2/\kappa+\kappa z^2/(8t)$ occurs at
$16nt_*^3=\kappa^2z^2$. To make this minimum $n^{1/3}u$, with
$0<u\le\log n$, take
\[
 z=\lambda u^{3/4},\qquad t_*=n^{-1/3}\sqrt{\kappa u/3}.
\]
We round $t_*$ up to $t=\lceil\sqrt n\,t_*\rceil/\sqrt n$ so that
we can use the same reference for a range of $u$. The increase is
exactly $(n/\kappa)(t-t_*)^2(1+2t_*/t)\le3/\kappa$. Hence
$\mu+sz\le nC+n^{1/3}u+O(1+u^{3/2})$. At $u=0$ the same bound
follows from~\eqref{eq:tilted-moments} with $z=t=0$. Also,
$nt^2/\kappa\le n^{1/3}u/2+O(1)$. Therefore the threshold
\[
 a(u)=nC+n^{1/3}u+K\bigl[1+u^{3/2}\bigr]
\]
satisfies, for any prescribed $K_0$ and sufficiently large $K$,
\[
 a(u)-\mu\ge sz+K_0,\qquad a(u)-\mu\ge n^{1/3}u/2+K_0 .
\]
For $0\le z\le1$ we use Cantelli's inequality if $s\le K_0/3$
and the argument of~\eqref{eq:small-score} with $q_n=1$ otherwise.
The moment bound in Section~\ref{sec:sharp-main} applies since
the tilted states stay uniformly positive. Thus
$\Pr\{Z+L\le a(u)\}\ge\Phi(z)=F(u)$, including at $u=0$.
For $z>1$, writing $y=(a(u)-\mu)/s$, we obtain
\[
 F(u)-\Pr\{Z+L\le a(u)\}
 \le\frac{c}{s(1+y^3)}
 \le\frac{c}{(a(u)-\mu)z^2}=O(n^{-1/3}u^{-5/2}).
\]
At $u=\log n$ we have $\min\{y^2,a(u)-\mu\}\ge c(\log n)^{3/2}$.
Bernstein's inequality for $Z-\mu$ and the exponential tail bound
for $L$, each used at $(a(u)-\mu)/2$, then give
$\Pr\{Z+L\le a(u)\}\ge1-O(n^{-1})$.

\paragraph{The reference mixture.}
The positive values of $t$ used above are $t=j/\sqrt n$, where $j$ ranges over the
set $\mathcal J_n$ of integers
$1\le j\le\lceil n^{1/6}\sqrt{\kappa\log n/3}\,\rceil$. Let
\[
 \bar\sigma_n=\tfrac12\,\sigma_*^{\otimes n}
  +\tfrac12\sum_{j\in\mathcal J_n}w_j\,\sigma_{j/\sqrt n}^{\otimes n},
 \qquad
 w_j=\frac{(1+j^2/n^{1/3})^{-1}}
            {\sum_{i\in\mathcal J_n}(1+i^2/n^{1/3})^{-1}} .
\]
The normalizing sum is bounded by
$\int_0^\infty(1+x^2/n^{1/3})^{-1}\,dx=\frac{\pi}{2}n^{1/6}$. For $0<u\le\log n$
the index $j=\lceil\sqrt n\,t_*\rceil$ satisfies
$j^2/n^{1/3}\le2\kappa u/3+2$, and therefore
\[
 \sigma_*^{\otimes n}\le2\,\bar\sigma_n,\qquad
 \sigma_t^{\otimes n}\le c\,n^{1/6}(1+u)\,\bar\sigma_n\quad(u>0).
\]
Under~\eqref{eq:cq-logistic-test} the threshold available to a word
of self-information $\ell$ is $\ell-\tfrac12\log n-\log b_m$.
At $u=0$ we may take $b_m=2$. For $u>0$ the second bound gives
$\log b_m=\tfrac16\log n+\log(1+u)+O(1)$. The extra
$\tfrac16\log n$ comes from sharing the weight of the mixture among
the positive tilts.

For $0\le u\le\log n$, let
\[
 b_n(u)=nC+n^{1/3}u+
 \bigl(\tfrac12+\tfrac16\,\1\{u>0\}\bigr)\log n
        +K'\bigl[1+u^{3/2}\bigr].
\]
For each word $m$ let $u(m)$ be the largest such $u$ with
$b_n(u)\le\ell_k(m)$, omitting the word if there is none. In
particular, $u(m)=0$ throughout the gap between $b_n(0)$ and
$b_n(0+)$. By the bounds on $b_m$, the choice $a_m=a(u(m))$
meets the condition of~\eqref{eq:cq-logistic-test} for sufficiently
large $K'$.

Within $0<u(m)<\log n$, any unit interval of values of $u(m)$
corresponds to an interval of length $O(n^{1/3})$ in $\ell_k$.
Its source probability is $O(n^{-1/6})$ by~\eqref{eq:unit-mass}.
The shortfall from $F(u)$ for $z>1$ thus contributes at most
$O(n^{-1/2})$ in total, since $u>\lambda^{-4/3}$ there and
$\sum_{j\ge1}j^{-5/2}<\infty$. At $u=\log n$ the shortfall is
$O(n^{-1})$ regardless of the source mass.

For each $m$ for which $u(m)$ is defined,
\[
 F(u(m))=\Pr\{T_\kappa\le u(m)\}
 \ge\Pr\{b_n(T_\kappa)\le\ell_k(m)\}-\Pr\{T_\kappa>\log n\},
\]
where we extend $b_n$ by the same formula to all positive $u$.
The right-hand side is nonpositive for omitted words, and
$\Pr\{T_\kappa>\log n\}=o(n^{-1/2})$. Averaging
in~\eqref{eq:cq-logistic-test} now gives
\[
 P_e\ge\Pr\{\ell_k\ge b_n(T_\kappa)\}-O(n^{-1/2}).
\]
Since $\E T_\kappa^{3/2}<\infty$, dropping the final shift
$K'[1+T_\kappa^{3/2}]$ costs only $O(n^{-1/2})$
by~\eqref{eq:unit-mass}. This proves the exotic converse.

\subsection{Choosing the input distribution for each word}\label{sec:sharp-encoding}

For each source word we choose an input distribution and draw
its codeword independently. The receiver need not be told which
distribution was used. The measurement in~\eqref{eq:integrated-povm}
weights each codeword output by the probability of the corresponding
source word and integrates over all scales.

First we allow any assignment of the source words to the two
capacity-achieving ensembles $P^-,P^+$. Write $Z_m$ for the NS
sum obtained by drawing the codeword of $m$ from its assigned
i.i.d.\ law and using the reference $\sigma_*^{\otimes n}$.
Proposition~\ref{prop:fixed-code} gives a code with
\begin{equation}\label{eq:sharp-fixed-code}
 P_e\le\sum_m p_m\Pr\{Z_m< -\log p_m-\tfrac12\log n+1\}
                       +O(n^{-1/2}).
\end{equation}
We assign $P^-$ to words with $-\log p_m\le nC+\frac12\log n$ and
$P^+$ to the remaining words. On each branch of positive variance,
the Berry--Esseen error and the effect of shifting the threshold by
one nat are both $O(n^{-1/2})$. At zero variance $Z_m=nC$ almost
surely, so the shift matters only in one unit interval of
self-information. Thus~\eqref{eq:unit-mass} gives
\[
 P_e\le\E g\big((\ell_k-nC-\tfrac12\log n)/\sqrt n\big)
                         +O(n^{-1/2}).
\]
Since $g$ is the distribution function of $U$, this proves the
nonexotic upper bound in Proposition~\ref{prop:cq-self-information}.

\paragraph{Exotic channels.}
Here we can improve the bound for words of high self-information.
Write $\ell=-\log p_m$ and put
\[
 a_0=nC+\tfrac12\log n,\qquad b_0=nC+\tfrac23\log n,\qquad
 u=(\ell-b_0)_+/n^{1/3}.
\]
Consider first a word with $\ell>b_0$. Let $h$ be the minimizer fixed in
Section~\ref{sec:exotic-tilt} and $A=A_h=1/\kappa$. For small
$t\ge0$ put $P_t=P_0+th$ and let $Q(t)=\sigma_*+tW_h$ be its
average output. Draw a codeword from $P_t^{\otimes n}$ and then
sample its NS variable $Z^{(n)}_t$ relative to $Q(t)^{\otimes n}$.
Under this joint law the summands are i.i.d., and
Lemma~\ref{lem:cq-sharp-variance-deficit} gives
\[
 \E Z^{(n)}_t=nC-nAt^2+O(nt^3),\qquad
 \Var Z^{(n)}_t=nt+O(nt^2).
\]
The threshold in~\eqref{eq:sharp-variable-code} below is
$\ell-\frac23\log n$ up to a shift that is bounded for bounded $u$.
To choose $t$, we first ignore this shift and keep the leading
terms in the mean and variance. With $x=\sqrt{3An}\,t$ and
$s(x)=\sqrt{nt}=(n/(3A))^{1/4}\sqrt x$, the standardized threshold becomes
\[
 \frac{\ell-b_0+nAt^2}{\sqrt{nt}}
 =f_u(x):=\frac{n^{1/3}u+x^2/3}{s(x)},\qquad x>0 .
\]
Let $x_*=\sqrt{\ell-b_0}=\sqrt{n^{1/3}u}$. Since
$3s(x)\lambda u^{3/4}=4\sqrt{x}\,x_*^{3/2}$, we have
\begin{equation}\label{eq:class-rounding}
 3s(x)\bigl(f_u(x)-\lambda u^{3/4}\bigr)
 =(x-x_*)^2+2x_*\bigl(\sqrt x-\sqrt{x_*}\bigr)^2 .
\end{equation}
Thus the minimum is $\lambda u^{3/4}$ at $x=x_*$. This gives
the same $t_*=n^{-1/3}\sqrt{\kappa u/3}$ as in the converse.
The loss $nAt_*^2$ is one third of the excess $\ell-b_0$.

Rounding $x_*$ up to $r$ gives the class boundaries $b_0+r^2$.
We put words with $\ell\le a_0$ in class~$0$. Class~$1$ covers
$(a_0,b_0+1]$, including the gap between the two cutoffs.
Class~$r\ge2$ covers $(b_0+(r-1)^2,b_0+r^2]$.
We keep the classes up to $r_{\max}=\lfloor n^{1/6}\sqrt{\log n}\rfloor$
and count the remaining words as errors. Since the width of
class~$r\ge2$ is $2r-1$, the class probabilities $\pi_r$
satisfy, by~\eqref{eq:unit-mass},
\[
 \pi_1=O\bigl((\log n)/\sqrt n\bigr),\qquad
 \pi_r=O(r/\sqrt n)\quad(r\ge2).
\]
For class~$r$ we use $P_{t_r}=P_0+t_rh$, where
\[
 t_r=\frac{r}{\sqrt{3An}},\qquad u_r=\frac{r^2}{n^{1/3}},
 \qquad s_r=\sqrt{nt_r}=\left(\frac{n}{3A}\right)^{1/4}\sqrt r .
\]
The largest $t_r$ is $O(n^{-1/3}\sqrt{\log n})$, so all these
distributions are feasible for large $n$. Write $Q_r=Q(t_r)$ for
the average output in class~$r$ and $Z_r$ for a variable with
the law of $Z^{(n)}_{t_r}$.

\paragraph{The logarithmic shifts.}
Why do the two cutoffs $a_0$ and $b_0$ differ by $\frac16\log n$?
In the analysis of the decoder we assign weight
$\omega_r=\theta_r e^{-u_r^{3/2}}$ to $Q_r^{\otimes n}$.
Appendix~\ref{sec:operator-posterior}
bounds the interference by a constant times the sum of these weights. Since
\[
 \sum_{r\ge1}e^{-u_r^{3/2}}=\sum_{r\ge1} e^{-r^3/\sqrt n}
 =O(n^{1/6}),
\]
taking $\theta_0=n^{-1/2}$ and $\theta_r=n^{-2/3}$ for $r>0$
keeps the sum $O(n^{-1/2})$. In Appendix~\ref{sec:product-return}
we pass from the mixture to the individual reference
$\theta_r Q_r^{\otimes n}$. This gives the shift $\log\theta_r$
in the NS threshold. More precisely, Proposition~\ref{prop:variable-code}
gives a code with
\begin{align}
 P_e&\le \Pr\{\ell_k>b_0+r_{\max}^2\}
  +\sum_{m\text{ retained}}p_m\Pr\{Z_r<\ell+\log\theta_r+5d_r+2\}
  +O(n^{-1/2}),\label{eq:sharp-variable-code}\\
 \theta_0&=n^{-1/2},\quad d_0=0,\qquad
 \theta_r=n^{-2/3},\quad d_r=64(1+u_r^{3/2})\quad(r>0).\notag
\end{align}
Here $r$ in the sum denotes the class of $m$. The additional shift
$5d_r+2$ is bounded for bounded $u_r$ and grows only polynomially
beyond that range.

In class~$0$ the NS sum equals $nC$. Only the last two nats of the
class can contribute, at a cost of $O(n^{-1/2})$. For $r>0$,
Lemma~\ref{lem:cq-sharp-variance-deficit} gives
\[
 \E Z_r=nC-r^2/3+O(nt_r^3),\qquad
 \Var Z_r=s_r^2(1+O(t_r)).
\]
The sum of third absolute centered moments is $O(nt_r)=O(s_r^2)$.
In class~$1$ we have $\ell-b_0\le1$. The Berry--Esseen bound
therefore gives a probability at most $1/2+O(1/s_1)$
in~\eqref{eq:sharp-variable-code}. Any excess over $1/2$ contributes
$O(\pi_1/s_1)=o(n^{-1/2})$ to the average error.

For $r\ge2$ we have $u_{r-1}<u\le u_r$, so $r-1<x_*\le r$.
Since $\sqrt r-\sqrt{x_*}\le (r-x_*)/(2\sqrt{x_*})$,
\eqref{eq:class-rounding} bounds the cost of rounding by
\[
 0\le f_u(r)-\lambda u^{3/4}\le\frac{(r-x_*)^2}{2s_r}
 \le\frac1{2s_r}.
\]
Moreover,
$nt_r^3=O(u_r^{3/2})$ and $r^2t_r=O(u_r^{3/2})$. The other shifts
and the variance approximation thus change the standardized
threshold by $O((1+u_r^{3/2})/s_r)$.

Both the exact standardized threshold and $\lambda u^{3/4}$ are at
least $c u_r^{3/4}$ for large $n$, since $\E Z_r\le nC$ and
$n^{1/3}u>(r-1)^2\ge r^2/4$. The change in normal probability
therefore has the additional factor $O(e^{-c'u_r^{3/2}})$. Together
with the nonuniform Berry--Esseen bound this gives
\[
 \Pr\{Z_r<\ell+\log\theta_r+5d_r+2\}
 \le F(u)+\frac{K}{s_r(1+u_r)^{9/4}}.
\]
The errors sum to $O(n^{-1/2})$ because $\pi_r=O(r/\sqrt n)$ for
$r\ge2$ and
\[
 \sum_{r\ge1}\frac{r}{s_r(1+u_r)^{9/4}}
 =(3A)^{1/4}n^{-1/6}\sum_{r\ge1}
 \frac{\sqrt{r/n^{1/6}}}{(1+(r/n^{1/6})^2)^{9/4}}=O(1)
\]
by comparison with the integral. The discarded words cost at most
$1-F(u_{r_{\max}})=o(n^{-1/2})$ beyond this comparison.

Up to $O(n^{-1/2})$, we have bounded the error by the source
average of a function of $\ell$ that is zero below $a_0$, equals
$1/2$ on $[a_0,b_0)$, and equals $F((\ell-b_0)/n^{1/3})$ on
$[b_0,\infty)$. The value at $a_0$ affects the average by at most
$O(n^{-1/2})$ by~\eqref{eq:unit-mass}. Since the atom of $T_\kappa$
at zero has mass $1/2$, this is exactly the distribution function
of the random threshold in the exotic case. Hence
\[
 e^*(k,n)\le\Pr\Bigl\{\ell_k\ge nC+n^{1/3}T_\kappa
   +\bigl(\tfrac12+\tfrac16\,\1\{T_\kappa>0\}\bigr)\log n\Bigr\}
   +O(n^{-1/2}),
\]
which completes the proof of Proposition~\ref{prop:cq-self-information}.

\subsection{Inverting the two error formulas}\label{sec:sharp-inversion}

\begin{proof}[Proof of Theorems~\ref{thm:cq-exotic-coefficient} and~\ref{thm:cq-log-remainder}]
Suppose~\eqref{eq:source-information-be} holds and $(kH-nC)/\sqrt n$
ranges over a fixed compact interval. All estimates below are
uniform in this range. Let $X_k\sim\mathcal N(kH,kV_s)$ be independent
of the random thresholds. By taking left limits
in~\eqref{eq:source-information-be}, we get
\[
 \sup_\theta\bigl|\Pr\{\ell_k\ge\theta\}
                   -\Pr\{X_k\ge\theta\}\bigr|\le B_s/\sqrt k.
\]
Conditioning on the threshold in
Proposition~\ref{prop:cq-self-information}, we can therefore replace
$\ell_k$ by $X_k$ at a cost of $O(n^{-1/2})$. For exotic channels
this proves the first equality in~\eqref{eq:cq-exotic-gaussian-comparison}.
For nonexotic channels it gives
\begin{equation}\label{eq:ordinary-comparison}
 e^*(k,n)=\Pr\{X_k\ge nC+\sqrt n\,U+\tfrac12\log n\}
          +O(n^{-1/2}).
\end{equation}

Since $kV_s/n=w+O(n^{-1/2})$ uniformly on
the chosen interval and $\sup_x |x|\varphi(x)<\infty$,
replacing $kV_s/n$ by $w$ changes the Gaussian distribution function
by $O(n^{-1/2})$. Averaging over $U$ in~\eqref{eq:ordinary-comparison}
now gives~\eqref{eq:cq-quantitative-error}. The derivative
$\mathcal E'$ is continuous and positive. Consequently, moving
$kH$ by a sufficiently large constant on either side of
$nC+\sqrt n\,\mathcal E^{-1}(\varepsilon)+\frac12\log n$
brackets $\varepsilon$ strictly, even after integer rounding.
Monotonicity gives~\eqref{eq:cq-log-remainder}.

For exotic channels write $T=T_\kappa$. The two values of the
logarithmic coefficient occur with equal probability, since
$\Pr\{T=0\}=1/2$. Their mean is
\[
 \E\bigl[\tfrac12+\tfrac16\,\1\{T>0\}\bigr]
 =\tfrac12\left(\tfrac12+\tfrac23\right)=\tfrac7{12}.
\]
To replace the coefficient by its mean
in~\eqref{eq:cq-exotic-gaussian-comparison}, let $f_k$ be the density
of $X_k$ and put $a_T=nC+n^{1/3}T$. We have
$\sup_x|f_k'(x)|=O(n^{-1})$. Conditional on $T$, the change in tail
probability is
\begin{align*}
 \int_{a_T+\frac7{12}\log n}^{a_T+
       (\frac12+\frac16\1\{T>0\})\log n} f_k(x)\,dx
 &=\left(\tfrac16\,\1\{T>0\}-\tfrac1{12}\right)f_k(nC)\log n\\
 &\quad+O\bigl(n^{-1}\log n\,[n^{1/3}T+\log n]\bigr).
\end{align*}
The first term has expectation zero, and the expectation of the
second is $O(n^{-2/3}\log n)=o(n^{-1/2})$.

Only the first two moments of $T$ enter the inversion at this
accuracy. Let $T'$ be Gaussian with the same mean $c_*$ and variance
$v_*$, independent of $X_k$. Conditional on $T=t$, the probability
after the preceding replacement is $\Phi(\alpha_n-\beta_n t)$ with
\[
 \alpha_n=\frac{kH-nC-\frac7{12}\log n}{\sqrt{kV_s}},
 \qquad \beta_n=\frac{n^{1/3}}{\sqrt{kV_s}}=O(n^{-1/6}).
\]
In the Taylor expansion about $c_*$ the expectations of the constant,
linear and quadratic terms agree for $T$ and $T'$. The remainder
costs $O(\beta_n^3)=O(n^{-1/2})$ uniformly in $\alpha_n$, since
the third derivative of $\Phi$ is bounded and both third absolute
moments are finite. With $T'$ in place of $T$, subtraction of two
independent Gaussians gives
\[
 e^*(k,n)=\Phi\!\left(
   \frac{kH-nC-c_*n^{1/3}-\tfrac{7}{12}\log n}{\sqrt{kV_s+v_*n^{2/3}}}
   \right)+O(n^{-1/2}).
\]
On the chosen interval $kV_s=nw+O(\sqrt n)$. Since
$\sup_z|z|\varphi(z)<\infty$, replacing $kV_s$ by $nw$ changes the
distribution function by $O(n^{-1/2})$. Around $z_\varepsilon$ the
normal density is bounded away from zero, so moving $kH$ by a sufficiently
large constant in either direction brackets $\varepsilon$
strictly. After integer rounding as in Section~\ref{sec:cq-main-proof},
we obtain
\[
 K(n,\varepsilon)H
 =nC+c_*n^{1/3}+z_\varepsilon\sqrt{nw+v_*n^{2/3}}+\tfrac{7}{12}\log n+O(1).
\]
Expanding the square root yields the stated $n^{1/6}$ term.
\end{proof}

\section{Channels with arbitrary input sets}\label{sec:cq-extensions}

For achievability we need only two capacity-achieving ensembles. The
converse in Section~\ref{sec:cq-spectrum} assigns a reference state to
each input type. To dispense with types we follow~\cite{TT15} and work
directly with the channel image and approximate the average output
state of each codeword.

Let $\mathcal K$ be a compact set of density operators on a $d$-dimensional space, restricted as
before to their joint support. An input is any $\rho\in\mathcal K$, and an $n$-letter input
produces $\rho_1\otimes\cdots\otimes\rho_n$. For a Borel probability measure $\mu$ on
$\mathcal K$, put
\begin{equation*}
\sigma_\mu=\int\rho\,d\mu(\rho),\qquad
\chi(\mu)=S(\sigma_\mu)-\int S(\rho)\,d\mu(\rho).
\end{equation*}
Assume $C=\max_\mu\chi(\mu)>0$ and let $\Pi=\{\mu:\chi(\mu)=C\}$. All measures in $\Pi$ have the same average state $\sigma_*$. Define
\begin{equation*}
V_-=\min_{\mu\in\Pi}\int V(\rho\Vert\sigma_*)\,d\mu(\rho),\qquad
V_+=\max_{\mu\in\Pi}\int V(\rho\Vert\sigma_*)\,d\mu(\rho).
\end{equation*}

\begin{theorem}[Second-order coding for arbitrary input sets]\label{thm:cq-compact}
Proposition~\ref{prop:cq-spectrum}, Theorem~\ref{thm:cq-main}, and
Corollary~\ref{cor:cq-zero-source} remain valid for the channel with input set $\mathcal K$,
with the capacity and dispersions defined above.
\end{theorem}

\begin{proof}
We first find finite ensembles attaining the two extreme dispersions. The probability measures
on $\mathcal K$ form a compact set in the weak topology. The map $\mu\mapsto\sigma_\mu$ is continuous,
and finite-dimensional entropy is bounded and continuous, so $\chi$ is weakly continuous and
attains its maximum. For every reference state $\sigma$ satisfying
$\supp\sigma_\mu\subseteq\supp\sigma$, the relative-entropy identity
becomes
\[
 \int D(\rho\Vert\sigma)\,d\mu(\rho)
 =\chi(\mu)+D(\sigma_\mu\Vert\sigma).
\]
Strict concavity of the entropy identifies a common average
$\sigma_*$ for all maximizers. Perturbing a maximizer by a point mass and using lower
semicontinuity as in Lemma~\ref{lem:cq-geometry}, we find that
$\sigma_*$ is positive definite on the joint support and that
\begin{equation*}
D(\rho\Vert\sigma_*)\le C\quad(\rho\in\mathcal K).
\end{equation*}
Every maximizing measure is supported on
\[
 E=\{\rho\in\mathcal K:D(\rho\Vert\sigma_*)=C\}.
\]
The set $E$ is compact because $\sigma_*>0$ makes $D(\rho\Vert\sigma_*)$ continuous in $\rho$.
Expanding the variance in terms of $\rho\log\rho$ and $\rho(\log\rho)^2$ shows
that it too is continuous, even at a singular $\rho$. Thus both extrema are attained. Carath\'eodory's theorem~\cite[Section~17]{Rockafellar70}, applied to $(\rho,V(\rho\Vert\sigma_*))$ on $E$,
represents each extremum by at most $d^2+1$ states with average $\sigma_*$. These two finite
ensembles give achievability by the proof in Section~\ref{sec:cq-spectrum}.

For the converse we need one reference that dominates all i.i.d.\ references at a polynomial
cost. For $n\ge2$ let $\epsilon_n=1/(2dn)$ and let
$\{\tau_j\}_{j=1}^{\Lambda_n}$ be a maximal
trace-norm $\epsilon_n$-separated family among all states on the $d$-dimensional space. Maximality makes this an
$\epsilon_n$-net of the state space. Its disjoint balls of radius $\epsilon_n/2$ lie inside a ball of radius
$2+\epsilon_n/2$ in the $(d^2-1)$-dimensional affine space of trace-one Hermitian matrices, so their
volumes satisfy
\[
 \Lambda_n\le(1+4/\epsilon_n)^{d^2-1}=(1+8dn)^{d^2-1}.
\]
We regularize the states before taking tensor powers, setting
\begin{equation*}
\widetilde\tau_j=(1-1/n)\tau_j+I/(dn),\qquad
\Omega_n=\Lambda_n^{-1}\sum_{j=1}^{\Lambda_n}\widetilde\tau_j^{\otimes n}.
\end{equation*}
For every state $\sigma$, some $\tau_j$ satisfies $\|\sigma-\tau_j\|_\infty\le1/(2dn)$, and
hence $\widetilde\tau_j\ge(1-1/n)\sigma$. Taking tensor powers, we obtain
\begin{equation}\label{eq:cq-universal-reference}
\sigma^{\otimes n}\le(1-1/n)^{-n}\widetilde\tau_j^{\otimes n}
\le4\Lambda_n\Omega_n.
\end{equation}
For a codeword $\rho_1\otimes\cdots\otimes\rho_n$ we use its empirical measure
$\mu_n=n^{-1}\sum_i\delta_{\rho_i}$ and reference $\sigma_{\mu_n}^{\otimes n}$.
By~\eqref{eq:cq-universal-reference} we may take $\Lambda=4\Lambda_n$ in
Proposition~\ref{prop:cq-one-shot}(b). With $\gamma_n=\log(4\Lambda_n)+n^{1/4}$ the error penalty is
$2e^{-n^{1/4}/2}$, and $\gamma_n/\sqrt n\to0$ because the net has polynomial size.

The proof of Lemma~\ref{lem:cq-moments} applies with integration
against $\mu$ in place of the finite sum. It gives the same bounds,
depending only on $d$, on the average second moment and the average
third absolute centered moment of the NS variables relative to
$\sigma_\mu$.

To recover the lower envelope~\eqref{eq:cq-lower-envelope}, we take the
infimum in~\eqref{eq:cq-gn} over $\mathcal K^n$. At a fixed $u$, we can approach $\liminf_n g_n(u)$ by a
sequence of words along which, after passage to a subsequence, the empirical measures converge
weakly to some $\mu$. If $\chi(\mu)<C$, the mean falls short of the threshold by order $n$ while
the variance is $O(n)$, so the distribution function tends to one. If $\mu\in\Pi$, then
$\sigma_{\mu_n}\to\sigma_*$. On a neighborhood of this positive definite reference,
$(\rho,\sigma)\mapsto V(\rho\Vert\sigma)$ is uniformly continuous for $\rho\in\mathcal K$. Therefore
\begin{equation*}
\int V(\rho\Vert\sigma_{\mu_n})\,d\mu_n(\rho)
\longrightarrow\int V(\rho\Vert\sigma_*)\,d\mu(\rho).
\end{equation*}
We may thus use the normal approximation when the limiting variance is positive and Chebyshev's
inequality when it is zero, just as in Section~\ref{sec:cq-spectrum}. This establishes the lower
envelope and completes the converse for all three results.
\end{proof}

An arbitrary c-q channel with finite-dimensional output can be treated by taking $\mathcal K$ to
be the closure of its image. This preserves the infimum error for any fixed finite message set
and blocklength. Each of the finitely many states used by a code over the closure can be
approximated by an actual channel output, and the trace-norm error of a tensor product is at
most the sum of its one-letter approximation errors. We therefore define capacity and dispersion
on the closed image. In the original image a capacity-achieving ensemble or an optimal code
need not exist. For example, take all binary output laws
$(p,1-p)$ with $\delta<p<1-\delta$, where $0<\delta<1/2$.
To send a fair bit in one use, two chosen rows $p,q$ give minimum error
$(1-|p-q|)/2$. Its infimum is $\delta$, and every code has larger error.

Let $K_{\rm att}(n,\varepsilon)$ denote the largest
$k$ for which an actual code has error at most $\varepsilon$. Then
$K_{\rm att}(n,\varepsilon)\le K(n,\varepsilon)$, and the two lengths have the same second-order
expansion, both under~\eqref{eq:cq-source-clt} and
under~\eqref{eq:cq-source-zero}. At each lower bracketing length
in Section~\ref{sec:cq-main-proof} the infimum is strictly below
$\varepsilon$, so some code in the original image already meets the
error constraint. The upper bracket applies to $K$ itself.

\subsection{A criterion for the order of the remainder}\label{sec:compact-rate}

The order of the remainder depends on how far the standard deviation
can move outside the capacity-achieving interval at a given deficit.
As in Section~\ref{sec:general-converse}, we write
\[
 \Delta(\mu)=C-\chi(\mu),\qquad
 r(\mu)=\int V(\rho\Vert\sigma_*)\,d\mu(\rho).
\]
Let
\[
 \eta(\mu)=\operatorname{dist}\bigl(\sqrt{r(\mu)},[\sqrt{V_-},\sqrt{V_+}]\bigr),
 \qquad \omega(v)=\sup_{\Delta(\mu)\le v}\eta(\mu).
\]
Then $\omega(v)\to0$ as $v\downarrow0$. Otherwise, by compactness,
some sequence of ensembles with deficit tending to zero and
$\eta$ bounded away from zero would converge weakly to a maximizer
of $\chi$, contradicting continuity of $\eta$.

\begin{theorem}[Order of the remainder for compact images]\label{thm:compact-rate}
Let $\mathcal K$ be a compact set of states with $C>0$, and suppose
the source satisfies~\eqref{eq:source-information-be}. Let $q_n\ge1$
be nondecreasing with $q_n=o(\sqrt n)$. If $V_-=0$ and the positive
eigenvalues of states in $\mathcal K$ are not bounded away from zero,
assume in addition that $q_n\ge\log n$. For each fixed $0<\varepsilon<1$,
the expansion
\begin{equation}\label{eq:compact-rate}
 K(n,\varepsilon)H=nC+\sqrt n\,\mathcal E^{-1}(\varepsilon)
                     +\tfrac12\log n+O(q_n)
\end{equation}
holds if and only if
\[
 \omega(q_n/n)=O(q_n/\sqrt n).
\]
If the channel image is not closed, the same equivalence holds for
$K_{\rm att}(n,\varepsilon)$ with $\mathcal K$ the closure of the image.
\end{theorem}

In particular, the remainder after the first two terms is $O(\log n)$
exactly when $\omega(v)=O(\sqrt{v\log(1/v)})$ as $v\downarrow0$.
For $V_->0$, the term $\frac12\log n$ is accurate to within a
constant exactly when $\omega(v)=O(\sqrt v)$. These two criteria
follow by taking $q_n=1+\log n$ and $q_n=1$, respectively, and
using monotonicity of $\omega$ between consecutive values of $q_n/n$.
For a finite alphabet this last bound holds on every nonexotic
channel by~\eqref{eq:finite-distance}. On an exotic channel
$\omega(v)$ has order $v^{1/4}$ by~\eqref{eq:cq-sharp-raw-variance}
and the perturbation $P_0+th$. Balancing $(q_n/n)^{1/4}$ with
$q_n/\sqrt n$ recovers the order $n^{1/3}$ of the correction
computed in Theorem~\ref{thm:cq-exotic-coefficient}.

The idea behind necessity is to change the input distribution on a
single interval of self-information. If an ensemble moves the standard
deviation far enough beyond one endpoint, the gain on this interval
outweighs the loss in the mean. We give the quantitative bound since
we will use it again in Proposition~\ref{prop:cq-slow-remainder}.

When $V_-=0$ we need a third-moment estimate for both a random
letter and a fixed codeword. Take $q_n$ as in
Theorem~\ref{thm:compact-rate}. Let $Z$ be
the NS variable of $(\rho,\xi)$, where $\rho\in\mathcal K$ is
fixed or drawn from an ensemble and $\xi$ is a fixed reference
bounded below by a positive multiple of the identity. In the random
case the expectation includes the choice of $\rho$. In either case,
\begin{equation}\label{eq:compact-letter-third}
 \E|Z-\E Z|^3\le Kq_n\Var Z+O(n^{-4}\log^3 n).
\end{equation}
Indeed, $Z=\log a-\log b$, where $a$ and $b$ are positive eigenvalues
of $\rho$ and $\xi$, respectively. Both $\log b$ and $\E Z$ are
uniformly bounded. If the positive eigenvalues of the letter states
are bounded away from zero, then $|Z-\E Z|\le K$. Otherwise
$q_n\ge\log n$, and $|Z-\E Z|\le Kq_n$ on $a\ge n^{-4}$.
For each eigenvector of $\rho$ with $a<n^{-4}$ the NS weights over
the eigenvectors of $\xi$ sum to $a$. Its contribution is at most
$a(|\log a|+K)^3=O(n^{-4}\log^3 n)$. This bound is uniform in
$\rho$, and the dimension is fixed.
\begin{lemma}[Gain from a single interval of self-information]\label{lem:interval-gain}
Under the assumptions of Theorem~\ref{thm:compact-rate}, suppose that
along a sequence of blocklengths $n\to\infty$ there are ensembles
$\mu_n$ with
\[
 \Delta(\mu_n)\le q_n/n,\qquad
 \eta_n=\eta(\mu_n),\qquad
 \sqrt n\,\eta_n/q_n\longrightarrow\infty.
\]
For each fixed $0<\varepsilon<1$, there is a $c>0$ such that
\[
 K(n,\varepsilon)H\ge nC+\sqrt n\,\mathcal E^{-1}(\varepsilon)
                   +\tfrac12\log n+c\sqrt n\,\eta_n
\]
for all sufficiently large $n$ in the sequence. The same bound holds
for $K_{\rm att}(n,\varepsilon)$ on a nonclosed image.
\end{lemma}

\begin{proof}
We have $\eta_n\to0$ since $\eta_n\le\omega(q_n/n)$. Applying
Carath\'eodory's theorem to the map
\[
 \rho\mapsto\bigl(\rho,D(\rho\Vert\sigma_*),V(\rho\Vert\sigma_*)\bigr)
\]
allows us to take each $\mu_n$ supported on at most $d^2+2$ states,
preserving $\sigma_{\mu_n}$, $\Delta(\mu_n)$ and $r(\mu_n)$.
For a random input drawn from $\mu_n$, the one-letter NS variable
relative to $\sigma_{\mu_n}$ has mean $C-\Delta(\mu_n)$ and
standard deviation
\[
 \sqrt{r(\mu_n)}+O(\sqrt{\Delta(\mu_n)})
                  =\sqrt{r(\mu_n)}+o(\eta_n).
\]
To see this, we first use $\sigma_*$ as reference. The variance of
the conditional means is at most $C\Delta(\mu_n)$, since
$0\le C-D(\rho\Vert\sigma_*)\le C$ and its average is at most
$\Delta(\mu_n)$. Also $D(\sigma_{\mu_n}\Vert\sigma_*)\le\Delta(\mu_n)$,
so Pinsker's inequality and $\sigma_*>0$ give
$\|\log\sigma_{\mu_n}-\log\sigma_*\|_\infty=O(\sqrt{\Delta(\mu_n)})$.
This bounds the change in standard deviation by the triangle
inequality for the centered log differences in the mean square seminorm
$\bigl(\int\Tr\rho X_\rho^2\,d\mu_n(\rho)\bigr)^{1/2}$.

For $kH=nC+O(\sqrt n)$, write
\[
 u=(\ell_k-nC-\tfrac12\log n)/\sqrt n .
\]
We use $\mu_n$ on one interval of $u$ and the two extremal ensembles
elsewhere, choosing the smaller dispersion for $u\le0$ and the larger
one for $u>0$. All three average output states are uniformly positive
definite for large $n$. Proposition~\ref{prop:fixed-code} therefore
bounds the error by the average of the NS testing probabilities
at threshold $nC+\sqrt n\,u+1$, up to $O(n^{-1/2})$, with each
ensemble tested against its own average output state.

If $\sqrt{r(\mu_n)}$ exceeds a positive upper endpoint, we use
$\mu_n$ on $[1,2]$. If it falls below the lower endpoint, we use
it on $[-2,-1]$. In either case the standardized threshold there is
\[
 \frac{u+\sqrt n\,\Delta(\mu_n)+1/\sqrt n}{\sqrt{r(\mu_n)}+o(\eta_n)}.
\]
The numerator is $u+o(\eta_n)$. On the chosen interval the derivative
of $\Phi(u/a)$ with respect to $a$ is bounded away from zero in
absolute value near the relevant endpoint, with the sign that
lowers the error as $a$ moves outwards. By Lemma~\ref{lem:cq-moments}
the Berry--Esseen error is $O(n^{-1/2})=o(\eta_n)$. The testing
probability is thus at most $g(u)-c\eta_n$ throughout an interval of
source probability bounded away from zero.

When $V_+=0$, we use $\mu_n$ on $[\eta_n,2\eta_n]$. There $g=1$ and
the standardized threshold is at most $2+o(1)$. The variance of
the sum is asymptotic to $n\eta_n^2\to\infty$.
Applying~\eqref{eq:compact-letter-third} with $\rho\sim\mu_n$ and
$\xi=\sigma_{\mu_n}$ gives a sum of third absolute centered moments
of order $O(q_n n\eta_n^2)$. The Berry--Esseen error is therefore
$O(q_n/(\sqrt n\,\eta_n))=o(1)$. Thus the error falls by a fixed
positive amount on an interval of source probability at least
$c\eta_n$ by~\eqref{eq:source-information-be}.

In all cases we gain at least $c'\eta_n$ in average error compared
with $\E g(u)$, up to an $O(n^{-1/2})$ error on the remaining words
as in Section~\ref{sec:sharp-encoding}. By~\eqref{eq:source-information-be}
and $kV_s/n=w+O(n^{-1/2})$,
\[
 \E g(u)=\mathcal E\bigl((kH-nC-\tfrac12\log n)/\sqrt n\bigr)
            +O(n^{-1/2}).
\]
Since $\mathcal E'$ is bounded, rounding
$(nC+\sqrt n\,\mathcal E^{-1}(\varepsilon)+\frac12\log n+
2c\sqrt n\,\eta_n)/H$ down to an integer gives error strictly below
$\varepsilon$ for sufficiently small $c>0$ and all large $n$.
The rounding costs at most $H$ nats and $\sqrt n\,\eta_n\to\infty$.
The strict inequality also allows approximation in the original
image when it is not closed.
\end{proof}

\begin{proof}[Proof of Theorem~\ref{thm:compact-rate}]
If $\sqrt n\,\omega(q_n/n)/q_n$ is unbounded, we may choose a
subsequence and ensembles as in Lemma~\ref{lem:interval-gain}.
Along this subsequence the remainder in~\eqref{eq:compact-rate}
exceeds every constant multiple of $q_n$.

Conversely, suppose that $\omega(q_n/n)\le K q_n/\sqrt n$.
Writing $\eta=\eta(\mu)$ and $\Delta=\Delta(\mu)$, we first show that
for every integer $j\ge1$,
\[
 \sqrt j\,\eta\le K'(q_j+j\Delta).
\]
Only $\Delta>q_j/j$ and $\eta>0$ require proof. We mix $\mu$ in
proportion $\alpha=q_j/(j\Delta)$ with an ensemble attaining the
nearer endpoint. The mixture has deficit at most $q_j/j$ by
convexity, and its distance from the interval is at least
$\alpha\eta/2$ by taking the difference of the squares.
This gives the inequality. For $q_n/n<\Delta\le1$, the choice
$j=\lfloor q_n/\Delta\rfloor$ gives $j\ge q_n/(2\Delta)$ and
$q_j\le q_n$. It follows that
\[
 \sqrt n\,\eta\le K''\bigl(q_n+\sqrt{nq_n\Delta}\bigr),
\]
which also holds for $\Delta\le q_n/n$ by hypothesis and for
$\Delta>1$ by boundedness of $r$.

This proves~\eqref{eq:distance-control}, and $\omega(v)\to0$ gives
the required uniform convergence of $\eta$. To apply
Lemma~\ref{lem:distance-converse} when $V_-=0<V_+$, fix a codeword
and apply~\eqref{eq:compact-letter-third} separately to its $n$
letter states, all with the same reference $\xi(P)\ge\sigma_*/2$.
Independence gives
\[
 \sum_{i=1}^n\E|Z_i-\E Z_i|^3
 \le Kq_n\Var Z+O(n^{-3}\log^3 n).
\]
Since $s^2=\Var Z+\Var L$ and $L$ has positive variance and finite
third absolute moment, this implies~\eqref{eq:fixed-third}.

For $kH=nC+O(\sqrt n)$, the source bound~\eqref{eq:source-information-be}
implies~\eqref{eq:unit-mass}. The lemma thus gives the converse
with error $O(q_n/\sqrt n)$. For the direct bound we use
Proposition~\ref{prop:fixed-code} with the two finite ensembles
attaining $V_-$ and $V_+$, as in Section~\ref{sec:sharp-encoding}.
Inverting the bounds as in Section~\ref{sec:sharp-inversion}
proves~\eqref{eq:compact-rate}. The lower bracket gives error
strictly below $\varepsilon$, so we can approximate the code on
the closure by a code on the original image. This proves the same
claim for $K_{\rm att}$.
\end{proof}

The qualification on small eigenvalues matters even for the channel
whose image consists of all binary laws $(p,1-p)$, $0\le p\le1$. The two endpoints
already give a noiseless bit, and randomizing the output cannot
improve on it. Thus $C=\log 2$, $V_-=V_+=0$, and
\eqref{eq:compact-rate} holds with $q_n=1$ by
Theorem~\ref{thm:cq-log-remainder} applied to the endpoints.
Yet the equal mixture of the rows at $p$ and $1-p$ has deficit
$h_2(p)$ and variance $p(1-p)\log^2((1-p)/p)$. For $1\le q_n=o(\log n)$
we choose $p<1/2$ with $h_2(p)=q_n/n$. Since $h_2(p)=(1+o(1))p\log(1/p)$,
we get $\omega(q_n/n)\ge c\sqrt{q_n\log n/n}$, which violates the
condition $\omega(q_n/n)=O(q_n/\sqrt n)$.

\section{Proofs of the channel coding theorems}\label{sec:channel-proofs}

\subsection{Exotic channels}\label{sec:uniform-expurgation}

\begin{proof}[Proof of Theorem~\ref{thm:cq-exotic-uniform}]
For equiprobable messages a single tilt suffices in the converse,
and a single input distribution suffices in the direct part. We use
the minimizing direction $h$ of Section~\ref{sec:exotic-tilt}.
Throughout the proof $\varepsilon$ ranges over a compact subinterval
of $(0,1)$. Write
\[
 z=\Phi^{-1}(\varepsilon),\qquad
 u=(z_+/\lambda)^{4/3},\qquad a=nC+n^{1/3}u,\qquad s=s_n(z).
\]
For the input distribution used in the direct part, $s$ will be the
standard deviation of the NS sum up to a bounded error. To see why the two regimes in~\eqref{eq:uniform-scale}
meet at $n^{1/4}$, write $t=s^2/n$. In the normal approximation
the gain is $sz$ and the cost is $s^4/(\kappa n)$. Both are
bounded when $|z|=O(n^{-1/4})$ and $s=O(n^{1/4})$.

\paragraph{Converse.}
We use $\bar s=s_n(z_+)$ and $t=\bar s^2/n$.
For each codeword, let $Z$ be its NS sum relative to the reference
$\sigma_t^{\otimes n}$ of Lemma~\ref{lem:cq-tilt}. Write $\mu$ and
$\varsigma^2$ for the mean and variance of $Z+L$, where $L$ is an
independent standard logistic variable.
With $z_++1/\bar s$ in place of $z$, \eqref{eq:tilted-optimization}
gives
\[
 \mu+\varsigma(z_++1/\bar s)\le
 nC+\frac{nt^2}{\kappa}+\frac{\kappa(z_++1/\bar s)^2}{8t}+O(1)
 \le a+O(1).
\]
To see the last inequality, we have $nt^3=O(1)$,
$z_+/(t\bar s)\le4/\kappa$ and $1/(t\bar s^2)\le1$. With $z_+$ alone
the two explicit terms after $nC$ sum to $n^{1/3}u$ if
$\bar s>n^{1/4}$ and are bounded otherwise.

For a sufficiently large constant $K$, this implies
\[
 \Pr\{Z+L\le a+K\}\ge\Phi(z_+)+c/\bar s.
\]
If $(a+K-\mu)/\varsigma$ exceeds a sufficiently large fixed constant
$c_1$, Cantelli's inequality gives a fixed margin above the largest
$\Phi(z_+)$ under consideration. Otherwise the normal density on
$[0,c_1]$ is bounded below, and increasing $K$ absorbs the
$O(1/\varsigma)$ Berry--Esseen error while leaving the margin
from $1/\bar s$. Since $\Phi(z_+)-\Phi(z)\ge c'(-z)_+$ on the chosen
compact interval and $1/s=1/\bar s+(-z)_+$, every codeword satisfies
$\Pr\{Z+L\le a+K\}\ge\varepsilon+c''/s$, uniformly in $z$. Applying the
harmonic-mean bound~\eqref{eq:harmonic-test} to each message with the
test $D_m$ and the threshold $a+K$, and averaging over the $M$ messages, we
obtain
\[
 P_e+\frac{e^{a+K}}M\sum_m\Tr\sigma_t^{\otimes n}D_m\ge\varepsilon+\frac{c''}{s},
\]
and $\sum_m\Tr\sigma_t^{\otimes n}D_m\le1$. A code with
$P_e\le\varepsilon$ therefore has $M\le e^{a+K}s/c''$, or
$\log M\le a+\log s+O(1)$.

\paragraph{Direct part.}
We take $t=s^2/n$ and use the i.i.d.\ distribution
$P_0+th$. We first consider $s$ larger than a sufficiently large fixed
constant. Let $Z$ be the NS sum for a random codeword relative to
$(\sigma_*+tW_h)^{\otimes n}$. Lemma~\ref{lem:cq-sharp-variance-deficit}
gives
\[
 a-\E Z=sz+O(1),\qquad \sqrt{\Var Z}=s+O(1).
\]
For $s>n^{1/4}$ we have $sz-s^4/(\kappa n)=n^{1/3}u$, and for
$s\le n^{1/4}$ both sides are bounded. The error terms from the lemma are $O(nt^3)$ for the mean
and $O(st)$ for the standard deviation, both bounded.
Proposition~\ref{prop:uniform-code} gives
\begin{equation}\label{eq:uniform-conditional}
 P_{e|m}\le
 \Pr\{Z<\log M-\log s+1\mid x^n(m)\}+\delta_m,\qquad
 \frac1M\sum_m\E\delta_m=O(1/s),\quad\delta_m\ge0 .
\end{equation}
We take $M=\lfloor e^a s e^{-K}\rfloor$. Averaging over the codebook
and the messages and using the Berry--Esseen bound for $Z$ gives
average error at most $\varepsilon$ for sufficiently large $K$.

We explain why passing to maximal error costs only a constant in
$\log M$. On the support of $P_0$, \eqref{eq:tilt-certificate} gives
$\Tr\Xi_h W_x\ge0$, with equality at each letter since
$\Tr\Xi_h\sigma_*=0$. The expansion
\[
 \log(\sigma_*+tW_h)=\log\sigma_*+t\Xi_h+O(t^2)
\]
and~\eqref{eq:rep-sd-change} show that the conditional one-letter
mean and variance are $C+O(t^2)$ and $O(t^2)$ on this support.
The other letters used by $P_0+th$
are peripheral and have total probability $O(t)$. On these letters
the mean and variance are $C+O(t)$ and $O(1)$, respectively.
Consequently the conditional mean and variance of $Z$ fluctuate
about their expectations with standard deviations
$O(\sqrt{nt^3})=O(1)$ and $O(s)$, respectively. The expected
conditional variance differs from $\Var Z$ by $O(nt^3)=O(1)$.

Under a random codebook and an independent uniform message $m$,
Chebyshev's inequality bounds the fluctuations of the two
conditional moments, and Markov's inequality bounds $\delta_m$
in~\eqref{eq:uniform-conditional}. In particular, with probability
at least $1/2$, the conditional mean differs from $\E Z$ by $O(1)$,
the conditional variance differs from $\Var Z$ by $O(s)$, and
$\delta_m\le K'/s$. The conditional standard deviation thus differs
from $\sqrt{\Var Z}$ by $O(1)$. All these constants are independent
of $M$.

For such a word the conditional summands are independent and
uniformly bounded, with total variance of order $s^2$. The
conditional Berry--Esseen error is therefore $O(1/s)$. For any
fixed $c_2>0$, increasing $K$ makes the standardized threshold
in~\eqref{eq:uniform-conditional} at most $z-c_2/s$. The normal
density has a positive minimum on the range of $z$ enlarged by
one. Thus for sufficiently large $c_2$ and $s\ge c_2$, the difference
$\Phi(z)-\Phi(z-c_2/s)$ covers both the Berry--Esseen error and
$K'/s$. Some codebook has at least half its words with this property.
Retaining these words and their decoding operators gives maximal
error at most $\varepsilon$.

For bounded $s$, $a+\log s=nC+O(1)$. We take $b$ with $8e^{-b}$ below
the smallest error under consideration. With $P_0$, $c=1$, $\gamma=b$ and
$\lfloor e^{nC-b}\rfloor$ messages, the testing tail
in~\eqref{eq:cq-one-shot-direct} is empty and the average error is
at most $4e^{-b}$. Again we can keep at least half the words.
For classical exotic channels the constant-order upper bound at
fixed error below $1/2$ is due to Tomamichel and
Tan~\cite[Proposition~9]{TT13Third}.

Finally, if $\log M_n=nC+un^{1/3}+O(1)$ with $u>0$, two fixed
errors in $(1/2,1)$ on either side of $F(u)$ give lower and upper
bounds on the limiting error by the expansion just proved. Since
these errors can be taken arbitrarily close to $F(u)$, the limit
is $F(u)$. For $u<0$ the codes at fixed error below $1/2$ suffice
for every fixed positive error, giving limit zero.
\end{proof}
\subsection{Channels with equal positive dispersions}\label{sec:singular}

In Theorem~\ref{thm:singular} we assume $V_-=V_+=V>0$. In case~(a)
the channel is singular and the input set is arbitrary. In case~(b)
the input alphabet is finite and some capacity-achieving distribution
has nonsingular support.

The useful feature of case~(a) is that a single observable gives
the NS law for every input. Let $\Xi_*=\log A-\log\sigma_*$. The
operator $A$ commutes with every $W_x$ and hence with $\sigma_*$.
On the support of $W_x$, $\log A$ agrees with $\log W_x$.
Taking eigenbases of both states that respect the eigenspaces of
$A$, we see that the NS variable of $(W_x,\sigma_*)$ has the law of
$\Xi_*$ measured in $W_x$. Since the conditional means equal $C$
on every capacity-achieving support, averaging gives
\[
 \Tr\sigma_*\Xi_*=C,\qquad
 V_-=V_+=V=\Tr\sigma_*(\Xi_*-CI)^2.
\]

For singular classical channels Altu\u{g} and Wagner proved the
converse in~\eqref{eq:singular-uniform} under symmetry, and for
asymmetric channels under a constant-composition restriction away
from $\varepsilon=1/2$~\cite{AW14,AW19}. They left open whether
one can dispense with this restriction~\cite[Section~IV-B]{AW19}.
For classical channels the lower bound in case~(a) follows
from~\cite[Theorem~47]{Polyanskiy10Thesis}, and the average-error
lower bound in case~(b) from~\cite[Theorem~53 and
Corollary~54]{Polyanskiy10Thesis}. For c-q channels, the
average-error lower bound with a bounded loss after the Gaussian
term follows from~\cite[Eq.~(4.5)]{GW26}. Fang and
Song~\cite[Theorem~10.1]{FS26} obtain the same two logarithmic
coefficients for a class of covariant channels with entanglement
assistance.
Theorem~\ref{thm:singular} gives the singular converse without
symmetry or constant composition. In case~(b) it establishes the
$\frac12\log n$ term, including its attainability for noncommuting
outputs under maximal error.

\begin{proof}[Proof of Theorem~\ref{thm:singular}]
In case~(a) we work on the closure of the channel image.
For any input distribution $P$ on this image the representation
of the NS variable by $\Xi_*$ gives
\[
 r(P)-V=\Tr(W_P-\sigma_*)\Xi_*^2
         +\int\bigl(C^2-D(W_x\Vert\sigma_*)^2\bigr)\,dP(x).
\]
The first term is $O(\sqrt{\Delta(P)})$ by Pinsker's inequality,
since $D(W_P\Vert\sigma_*)\le\Delta(P)$. The second lies between
zero and $2C\int\Delta_x\,dP(x)\le2C\Delta(P)$. Since $V>0$, we obtain
\begin{equation}\label{eq:positive-sd}
 \bigl|\sqrt{r(P)}-\sqrt V\bigr|\le K\sqrt{\Delta(P)} .
\end{equation}
In case~(b) this follows directly from~\eqref{eq:finite-distance}.

For the optimal average error of Section~\ref{sec:messages} we claim that
\begin{equation}\label{eq:singular-error}
 c_n(M)=\Phi_V(t)+O(n^{-1/2}),\qquad
 t=\frac{\log M-nC-\gamma\log n}{\sqrt n},
\end{equation}
uniformly for $t$ in compact intervals. In case~(a) we can count
the cost of each reference operator just once for all the words
assigned to the same net point.

For a codeword of empirical distribution $P$ we choose the net
point $\xi$ nearest to $\tau_P=(W_P+\sigma_*)/2$, with weight
$w_\xi$ as in Section~\ref{sec:general-converse}. In case~(b) the harmonic
bound~\eqref{eq:harmonic-test} at
$a=\log M-\frac12\log n+\log w_\xi$ costs at most $n^{-1/2}$
after averaging, by~\eqref{eq:cq-logistic-test}. In case~(a)
we can raise this threshold by $\frac12\log n$ by keeping only
part of the reference operator. With $A_n=A^{\otimes n}$, let
\[
 \Xi=\log A_n-\log\xi^{\otimes n},\qquad
 a=\log M+\log w_\xi,\qquad
 T=e^{(aI-\Xi)/2}\{\Xi\le a\}.
\]
Every net point $\xi$ commutes with $A$. Hence $T$ preserves the
eigenspaces of $A_n$, and measuring $\Xi$ in the codeword output
$\rho$ gives its NS law relative to $\xi^{\otimes n}$.

The Cauchy--Schwarz proof of~\eqref{eq:harmonic-test} allows any
positive semidefinite second operator. With $A_nT$ in place of
$e^a\sigma$, it gives, for the decoding operator $D_m$,
\[
 \Tr\rho(I-D_m)+\Tr A_nT D_m
 \ge\Tr\rho\,T(I+T)^{-1}
 =\Pr_\rho\{\Xi+2L_+\le a\}.
\]
On each eigenspace of $A_n$ with eigenvalue $\lambda$, the
nonzero eigenvalues of $\rho$ are all $\lambda$ and the second
operator is $\lambda T$. Their harmonic expression therefore
reduces to the trace displayed above. The last equality follows
by conditioning on the outcome of measuring $\Xi$ in $\rho$,
with $L_+=\max\{L,0\}$ for an independent standard logistic $L$.

In both cases $a=nC+\sqrt n\,t+\log w_\xi$. The
bounds~\eqref{eq:midpoint-moments} on the mean $\mu$ and
standard deviation $s$ also hold with $2L_+$ in place of $L$,
since this changes the mean and standard deviation by at most
constants. Together with~\eqref{eq:positive-sd} they give, for
$\Delta=\Delta(P)$,
\[
 |s-\sqrt{nV}|\le K\bigl(1+\sqrt{n\Delta}\bigr),\qquad
 a-\mu-s\,t/\sqrt V\ge c n\Delta-O(1+\sqrt{n\Delta})\ge-O(1).
\]
For small $\Delta$ we have $s\ge c'\sqrt n$. Since
$\xi\ge\sigma_*/2$, the one-letter NS variables have uniformly
bounded third absolute moments, by the bound on $u|\log u|^3$
for $0<u\le1$. The independent summand $2L_+$ in case~(a) or $L$
in case~(b) also has finite third moment. The Berry--Esseen error
is therefore $O(n/s^3)=O(n^{-1/2})$, and the probability in the
test is at least $\Phi_V(t)-O(n^{-1/2})$. For $\Delta$ bounded
away from zero, Chebyshev's inequality gives $1-O(n^{-1})$.

It remains in case~(a) to bound the cost of $A_nT$. The decoding
operators of words assigned to $\xi$ sum to at most $I$, so their
contribution after division by $M$ is at most
\[
 M^{-1}\Tr A_nT
 =w_\xi\Tr\xi^{\otimes n}e^{(\Xi-aI)/2}\{\Xi\le a\}.
\]
Measuring $\Xi$ in $\xi^{\otimes n}$ gives a sum of $n$ independent
copies of the outcome of measuring $\log A-\log\xi$ in $\xi$.
This one-letter outcome is uniformly bounded, and its variance tends
to $V>0$ as $\xi\to\sigma_*$. Thus for $\xi$ near $\sigma_*$,
Berry--Esseen bounds the probability of any unit interval by
$O(n^{-1/2})$. On $(a-j-1,a-j]$ the exponential factor is at most
$e^{-j/2}$. Summing over $j\ge0$ gives $O(w_\xi/\sqrt n)$. The
remaining net points have exponentially small total weight. This
proves the converse.

For achievability we choose a capacity-achieving distribution of
finite support, with nonsingular support in case~(b). In case~(a)
such a finite distribution on the closure exists by the proof of
Theorem~\ref{thm:cq-compact}. Averaging the conditional error
bound of Proposition~\ref{prop:positive-code} gives
\[
 c_n(M)\le\Pr\{Z<\log M-\gamma\log n+1\}+O(n^{-1/2}),
\]
where $Z$ is the sum of $n$ independent NS variables of mean $C$
and variance $V$. Berry--Esseen proves the upper bound
in~\eqref{eq:singular-error}. Inversion gives~\eqref{eq:singular-uniform}
for average error. Proposition~\ref{prop:positive-code} gives the
matching lower bound with maximal error strictly below $\varepsilon$,
so we can approximate the states by actual outputs on a nonclosed
image. The converse for average error applies to maximal error as well.
\end{proof}

\section{Covariant channels with memory}
\label{sec:cq-covariant-memory}

A classical additive-noise channel illustrates why a channel with memory can admit a
particularly simple joint coding theorem. On a finite abelian group $\mathcal G$, the word $a^n$
produces $a^n+N^n$. A uniform input makes the output uniform, whatever the dependence among the
noise symbols. More importantly, every input word has the same information-density law, that of
$n\log|\mathcal G|+\log P_{N^n}(N^n)$. We replace translations by unitary conjugations below. The testing
bounds of Lemma~\ref{lem:cq-testing} are independent of dimension, so we can apply them to an
entire block at once. For second-order quantum hypothesis testing beyond the i.i.d.\ setting,
see~\cite{DPR16}.

For each $n$, let $g\mapsto U_g$ be a unitary or projective unitary representation of a finite
group $\mathcal G_n$ on a finite-dimensional space. The dimension may grow arbitrarily with $n$. Given a
state $\tau_n$ on this space, we allow the inputs $g\in \mathcal G_n$ and write
\[
 W_g^{(n)}=U_g\tau_nU_g^\dagger,\qquad
 \sigma_n=\frac1{|\mathcal G_n|}\sum_{g\in \mathcal G_n}W_g^{(n)}.
\]
Phases cancel under conjugation. Thus $\sigma_n$ is invariant and its support contains that of
every $W_g^{(n)}$, and the NS variable for $(W_g^{(n)},\sigma_n)$ has the same law for every
$g$. We denote a variable with this law by $Z_n$. A code consists of an encoder from
$\mathcal M^k$ to $\mathcal G_n$ and a decoding measurement on the output space. We use the same infimum
error $e^*(k,n)$ and length $K(n,\varepsilon)$ as before. Consistent states $\tau_n$ with
compatible product actions describe a channel with memory in the usual sense, although the
theorem also allows an unrelated channel at each blocklength.

\begin{theorem}[Covariant block channels]\label{thm:cq-covariant-memory}
Suppose that, for constants $C>0$ and $V_c\ge0$,
\begin{equation*}
 \frac{Z_n-nC}{\sqrt n}\xrightarrow{\,d\,}\mathcal N(0,V_c).
\end{equation*}
Suppose also that the finite-alphabet source satisfies
\[
 \frac{\ell_k-kH}{\sqrt k}\xrightarrow{\,d\,}\mathcal N(0,V_s),
 \qquad H>0,\quad V_s\ge0.
\]
Let $w=CV_s/H$. If $w+V_c>0$ and
$k_nH=nC+\sqrt n\,R+o(\sqrt n)$, then
\begin{equation}\label{eq:cq-memory-error}
 e^*(k_n,n)\longrightarrow\Phi\bigl(R/\sqrt{w+V_c}\bigr).
\end{equation}
Consequently, for each fixed $\varepsilon\in(0,1)$,
\begin{equation}\label{eq:cq-memory-length}
 K(n,\varepsilon)H
 =nC+\sqrt{n(w+V_c)}\,\Phi^{-1}(\varepsilon)+o(\sqrt n).
\end{equation}
If $w+V_c=0$, equation~\eqref{eq:cq-memory-length} remains valid
with zero second-order coefficient. The error tends to $\1\{R>0\}$
for $R\ne0$ and may depend on finer spectral terms at $R=0$.
\end{theorem}

\begin{proof}
A uniform group element has average output state $\sigma_n$, and
this same reference works for every codeword in the converse with
$\Lambda=1$. Thus Proposition~\ref{prop:cq-one-shot} gives, for $c,\gamma>0$,
\begin{align*}
 e^*(k,n)&\le(1+c)\Pr\{Z_n<\ell_k+\gamma\}
                 +(2+c+c^{-1})e^{-\gamma},\\
 e^*(k,n)&\ge\Pr\{Z_n\le\ell_k-\gamma\}-2e^{-\gamma/2}.
\end{align*}
In both bounds $Z_n$ may be taken independent of $\ell_k$. Hence
\[
 \frac{\ell_{k_n}-Z_n}{\sqrt n}\xrightarrow{\,d\,}\mathcal N(R,w+V_c).
\]
When $w+V_c>0$, zero is a continuity point of the limit law.
Taking $\gamma=n^{1/4}$ and letting first $n\to\infty$ and then
$c\downarrow0$ gives~\eqref{eq:cq-memory-error}.

For each fixed $n$, the output dimension is finite. The dimension
bound and prefix argument in the proof of Theorem~\ref{thm:cq-main}
therefore show that $e^*(k,n)$ increases monotonically to one as
$k\to\infty$. Bracketing the Gaussian quantile gives
\eqref{eq:cq-memory-length}. If $w+V_c=0$, the error tends to zero
for $R<0$ and to one for $R>0$, which still brackets the length to
$o(\sqrt n)$.
\end{proof}

\begin{remark}
The proof needs only a reference $\sigma_n$ that is the average
output state of an allowed input ensemble and a common NS law for
$(W_x^{(n)},\sigma_n)$ for every input $x$. This also covers
compact unitary groups. Their Haar average is invariant, and by
Carath\'eodory's theorem it is the average of an ensemble of at
most $d_n^2$ orbit states, where $d_n$ is the block output dimension.
\end{remark}

\paragraph{A maximally mixed group average.}
If the group action is a unitary one-design, then $\sigma_n=I/d_n$.
For product Weyl inputs with $d_n=d^n$ we have
\[
 Z_n=n\log d+\log\lambda_n,
\]
where $\lambda_n$ is an eigenvalue of $\tau_n$ sampled with its
eigenvalue weight, counting multiplicity. Thus
\[
 \frac{-\log\lambda_n-nh_c}{\sqrt n}\xrightarrow{\,d\,}\mathcal N(0,V_c)
\]
gives the theorem with $C=\log d-h_c$ if $h_c<\log d$. Subject to
this spectral condition, $\tau_n$ may contain arbitrary correlations,
including entanglement.

\paragraph{Conditional additive noise.}
For the classical channel $a^n\mapsto(a^n+N^n,Y^n)$ on
$\mathcal G^n$ with input-independent noise and finite side information,
the common NS variable is
\[
 Z_n=n\log|\mathcal G|+\log P_{N^n|Y^n}(N^n|Y^n).
\]
Theorem~\ref{thm:cq-covariant-memory} applies whenever the conditional
self-information satisfies a central limit theorem with centering
$nh_c$, where $C=\log|\mathcal G|-h_c>0$. This includes the
non-hidden Markov model of~\cite{YH19}. The joint chain is irreducible
and aperiodic, and the transition law of $Y$ depends only on the
previous $Y$, so the conditional self-information is a sum of bounded
Markov increments and a bounded initial term.

The same law can occur for noncommuting outputs. We conjugate the
diagonal state $P_{N^nY^n}$ by $U^{\otimes n}$ on the noise register
and allow product Weyl inputs on that register alone. Their average
output state is $|\mathcal G|^{-n}I\otimes P_{Y^n}$, so the choice
of $U$ does not affect the NS law.

\paragraph{A noncommuting example with Markov correlations.}
Let $N_1,N_2,\ldots$ be a stationary binary Markov chain with
transition matrix and stationary law
\[
 (q_{ij})=\begin{pmatrix}0.9&0.1\\0.3&0.7\end{pmatrix},\qquad
 \nu=(3/4,1/4).
\]
With $U=\exp(-i\pi\mathrm Y/8)$, the states
\[
 \tau_n=U^{\otimes n}
 \left(\sum_{a^n}P_{N^n}(a^n)|a^n\rangle\langle a^n|\right)
 (U^\dagger)^{\otimes n}
\]
form a consistent correlated family. Product Pauli conjugations
give average state $I/2^n$. The entropy spectrum is the classical
Markov self-information, so the finite-state Markov central limit
theorem gives the required limit with
\[
 h_c=\tfrac34 h_2(0.1)+\tfrac14 h_2(0.3),\qquad C=\log2-h_c>0.
\]
The variance $V_c$ can vanish only if $-\log q_{ij}-h_c$ is a
coboundary $f(i)-f(j)$ on the allowed transitions. To see this,
one chooses $f$ so that $-\log q_{ij}-h_c+f(j)-f(i)$ has conditional
mean zero given $i$. The Poisson equation for $f$ is solvable
because the centered increments have stationary mean zero. The
resulting martingale differences have second moment $V_c$, since
the correction telescopes to a bounded term. Here the two self-loops
would require $-\log0.9=h_c=-\log0.7$, so $V_c>0$.
Noncommutativity is already visible in $\tau_1$. Its nonzero
Bloch vector points along $(\mathrm X+\mathrm Z)/\sqrt2$, which
conjugation by $\mathrm Z$ sends to a nonparallel vector.

\section{Examples and separation}\label{sec:cq-examples}

\subsection{A noncommuting channel with unequal dispersions}\label{sec:qutrit}

We construct two triples of qutrit states, all with the same entropy, such that each triple
averages to the maximally mixed state. The uniform distribution on either triple then achieves
capacity, although the two triples have different dispersions.

Let $a\in(1/3,1)$ be the unique solution of
\[
 -a\log a-(1-a)\log\frac{1-a}{2}=\log2,
 \qquad b=\frac{1-a}{2}.
\]
The left side decreases continuously from $\log3$ to zero on that interval, so $a$ is well
defined. Let $e_0,e_1,e_2$ be the standard basis and $f_0,f_1,f_2$ its Fourier basis, with
$|\langle e_j,f_l\rangle|^2=1/3$. Define the output states
\begin{equation}\label{eq:qutrit-channel}
 \rho_j=\frac12(I-|e_j\rangle\langle e_j|),\qquad
 \omega_l=bI+(a-b)|f_l\rangle\langle f_l|,
 \qquad j,l=0,1,2.
\end{equation}
Every state has entropy $\log2$, and each triple averages to $I/3$. Consequently
\[
 I(P;W)=S(W_P)-\log2\le\log(3/2),
\]
with equality for the uniform distribution on either triple. Thus $C=\log(3/2)$ and
$\sigma_*=I/3$. Moreover $[\rho_j,\omega_l]\ne0$, since the two rank-one projections in
\eqref{eq:qutrit-channel} have overlap strictly between zero and one.

For $\rho_j$, the information density with respect to $I/3$ is the constant $\log(3/2)$.
For $\omega_l$ it takes the values $\log(3a)$ and $\log(3b)$ with probabilities $a$ and
$1-a$. Hence
\begin{equation*}
 V_-=0,\qquad
 V_+=a(1-a)\log^2\frac{a}{b}>0.
\end{equation*}
The dispersion of a capacity-achieving distribution is its total
weight on the $\omega_l$ times the displayed positive variance,
and both extreme weights are attainable. Numerically,
$a\approx0.7729$ and $V_+\approx0.6457$.

\begin{figure}[tbp]
\centering
\begin{tikzpicture}
\begin{axis}[
 width=.86\textwidth,height=6.1cm,
 xmin=-1.6,xmax=1.6,ymin=0,ymax=1,
 xlabel={Second-order offset $R$},ylabel={Limiting error},
 xtick={-1.5,-1,-.5,0,.5,1,1.5},ytick={0,.25,.5,.75,1},
 grid=major,grid style={gray!18},
 legend style={at={(.02,.98)},anchor=north west,draw=none,fill=white,font=\small},
 tick label style={font=\small},label style={font=\small}]
\addplot[gray!75,dashed,thick] coordinates {
(-1.6000,0.00067428)
(-1.5600,0.00088811)
(-1.5200,0.00116276)
(-1.4800,0.00151326)
(-1.4400,0.00195772)
(-1.4000,0.00251771)
(-1.3600,0.00321875)
(-1.3200,0.00409074)
(-1.2800,0.00516845)
(-1.2400,0.00649187)
(-1.2000,0.00810663)
(-1.1600,0.01006427)
(-1.1200,0.01242241)
(-1.0800,0.01524480)
(-1.0400,0.01860123)
(-1.0000,0.02256723)
(-0.9600,0.02722350)
(-0.9200,0.03265521)
(-0.8800,0.03895097)
(-0.8400,0.04620155)
(-0.8000,0.05449831)
(-0.7600,0.06393148)
(-0.7200,0.07458809)
(-0.6800,0.08654980)
(-0.6400,0.09989054)
(-0.6000,0.11467410)
(-0.5600,0.13095172)
(-0.5200,0.14875972)
(-0.4800,0.16811733)
(-0.4400,0.18902480)
(-0.4000,0.21146172)
(-0.3600,0.23538594)
(-0.3200,0.26073283)
(-0.2800,0.28741520)
(-0.2400,0.31532370)
(-0.2000,0.34432792)
(-0.1600,0.37427804)
(-0.1200,0.40500702)
(-0.0800,0.43633343)
(-0.0400,0.46806456)
(0.0000,0.50000000)
(0.0400,0.53193544)
(0.0800,0.56366657)
(0.1200,0.59499298)
(0.1600,0.62572196)
(0.2000,0.65567208)
(0.2400,0.68467630)
(0.2800,0.71258480)
(0.3200,0.73926717)
(0.3600,0.76461406)
(0.4000,0.78853828)
(0.4400,0.81097520)
(0.4800,0.83188267)
(0.5200,0.85124028)
(0.5600,0.86904828)
(0.6000,0.88532590)
(0.6400,0.90010946)
(0.6800,0.91345020)
(0.7200,0.92541191)
(0.7600,0.93606852)
(0.8000,0.94550169)
(0.8400,0.95379845)
(0.8800,0.96104903)
(0.9200,0.96734479)
(0.9600,0.97277650)
(1.0000,0.97743277)
(1.0400,0.98139877)
(1.0800,0.98475520)
(1.1200,0.98757759)
(1.1600,0.98993573)
(1.2000,0.99189337)
(1.2400,0.99350813)
(1.2800,0.99483155)
(1.3200,0.99590926)
(1.3600,0.99678125)
(1.4000,0.99748229)
(1.4400,0.99804228)
(1.4800,0.99848674)
(1.5200,0.99883724)
(1.5600,0.99911189)
(1.6000,0.99932572)
};
\addlegendentry{Fixed ensemble $P^-$}
\addplot[teal!75!black,dashdotted,thick] coordinates {
(-1.6000,0.04537750)
(-1.5600,0.04955919)
(-1.5200,0.05404286)
(-1.4800,0.05884172)
(-1.4400,0.06396876)
(-1.4000,0.06943663)
(-1.3600,0.07525758)
(-1.3200,0.08144333)
(-1.2800,0.08800501)
(-1.2400,0.09495302)
(-1.2000,0.10229699)
(-1.1600,0.11004560)
(-1.1200,0.11820654)
(-1.0800,0.12678641)
(-1.0400,0.13579060)
(-1.0000,0.14522321)
(-0.9600,0.15508697)
(-0.9200,0.16538318)
(-0.8800,0.17611159)
(-0.8400,0.18727038)
(-0.8000,0.19885608)
(-0.7600,0.21086354)
(-0.7200,0.22328588)
(-0.6800,0.23611448)
(-0.6400,0.24933896)
(-0.6000,0.26294720)
(-0.5600,0.27692530)
(-0.5200,0.29125769)
(-0.4800,0.30592708)
(-0.4400,0.32091458)
(-0.4000,0.33619975)
(-0.3600,0.35176065)
(-0.3200,0.36757395)
(-0.2800,0.38361504)
(-0.2400,0.39985815)
(-0.2000,0.41627643)
(-0.1600,0.43284214)
(-0.1200,0.44952674)
(-0.0800,0.46630106)
(-0.0400,0.48313547)
(0.0000,0.50000000)
(0.0400,0.51686453)
(0.0800,0.53369894)
(0.1200,0.55047326)
(0.1600,0.56715786)
(0.2000,0.58372357)
(0.2400,0.60014185)
(0.2800,0.61638496)
(0.3200,0.63242605)
(0.3600,0.64823935)
(0.4000,0.66380025)
(0.4400,0.67908542)
(0.4800,0.69407292)
(0.5200,0.70874231)
(0.5600,0.72307470)
(0.6000,0.73705280)
(0.6400,0.75066104)
(0.6800,0.76388552)
(0.7200,0.77671412)
(0.7600,0.78913646)
(0.8000,0.80114392)
(0.8400,0.81272962)
(0.8800,0.82388841)
(0.9200,0.83461682)
(0.9600,0.84491303)
(1.0000,0.85477679)
(1.0400,0.86420940)
(1.0800,0.87321359)
(1.1200,0.88179346)
(1.1600,0.88995440)
(1.2000,0.89770301)
(1.2400,0.90504698)
(1.2800,0.91199499)
(1.3200,0.91855667)
(1.3600,0.92474242)
(1.4000,0.93056337)
(1.4400,0.93603124)
(1.4800,0.94115828)
(1.5200,0.94595714)
(1.5600,0.95044081)
(1.6000,0.95462250)
};
\addlegendentry{Fixed ensemble $P^+$}
\addplot[blue!65!black,very thick] coordinates {
(-1.6000,0.00038112)
(-1.5600,0.00050307)
(-1.5200,0.00066011)
(-1.4800,0.00086108)
(-1.4400,0.00111664)
(-1.4000,0.00143957)
(-1.3600,0.00184507)
(-1.3200,0.00235106)
(-1.2800,0.00297849)
(-1.2400,0.00375162)
(-1.2000,0.00469833)
(-1.1600,0.00585035)
(-1.1200,0.00724347)
(-1.0800,0.00891764)
(-1.0400,0.01091706)
(-1.0000,0.01329010)
(-0.9600,0.01608913)
(-0.9200,0.01937021)
(-0.8800,0.02319264)
(-0.8400,0.02761834)
(-0.8000,0.03271108)
(-0.7600,0.03853554)
(-0.7200,0.04515621)
(-0.6800,0.05263619)
(-0.6400,0.06103583)
(-0.6000,0.07041131)
(-0.5600,0.08081311)
(-0.5200,0.09228462)
(-0.4800,0.10486057)
(-0.4400,0.11856577)
(-0.4000,0.13341382)
(-0.3600,0.14940608)
(-0.3200,0.16653088)
(-0.2800,0.18476299)
(-0.2400,0.20406337)
(-0.2000,0.22437926)
(-0.1600,0.24564465)
(-0.1200,0.26778101)
(-0.0800,0.29069840)
(-0.0400,0.31429685)
(0.0000,0.33846797)
(0.0400,0.36309682)
(0.0800,0.38806391)
(0.1200,0.41324725)
(0.1600,0.43852447)
(0.2000,0.46377490)
(0.2400,0.48888151)
(0.2800,0.51373275)
(0.3200,0.53822410)
(0.3600,0.56225949)
(0.4000,0.58575235)
(0.4400,0.60862639)
(0.4800,0.63081616)
(0.5200,0.65226722)
(0.5600,0.67293610)
(0.6000,0.69279001)
(0.6400,0.71180633)
(0.6800,0.72997191)
(0.7200,0.74728224)
(0.7600,0.76374052)
(0.8000,0.77935669)
(0.8400,0.79414641)
(0.8800,0.80813008)
(0.9200,0.82133182)
(0.9600,0.83377866)
(1.0000,0.84549967)
(1.0400,0.85652524)
(1.0800,0.86688644)
(1.1200,0.87661452)
(1.1600,0.88574049)
(1.2000,0.89429471)
(1.2400,0.90230673)
(1.2800,0.90980504)
(1.3200,0.91681700)
(1.3600,0.92336875)
(1.4000,0.92948523)
(1.4400,0.93519016)
(1.4800,0.94050610)
(1.5200,0.94545450)
(1.5600,0.95005577)
(1.6000,0.95432934)
};
\addlegendentry{Joint optimum}
\addplot[only marks,mark=*,mark size=1.8pt,blue!65!black] coordinates {(0,0.3384679672)};
\end{axis}
\end{tikzpicture}
\caption{Limiting error for the qutrit channel in~\eqref{eq:qutrit-channel}
and a Bernoulli$(1/5)$ source. Using $P^-$ for every source word gives
the dashed curve $\Phi_{w+V_-}(R)$, and using $P^+$ gives the dash-dotted
curve $\Phi_{w+V_+}(R)$. Choosing the ensemble separately for each
word gives the solid curve. The dot marks $\mathcal E(0)\approx0.3385$.}
\label{fig:qutrit-law}
\end{figure}
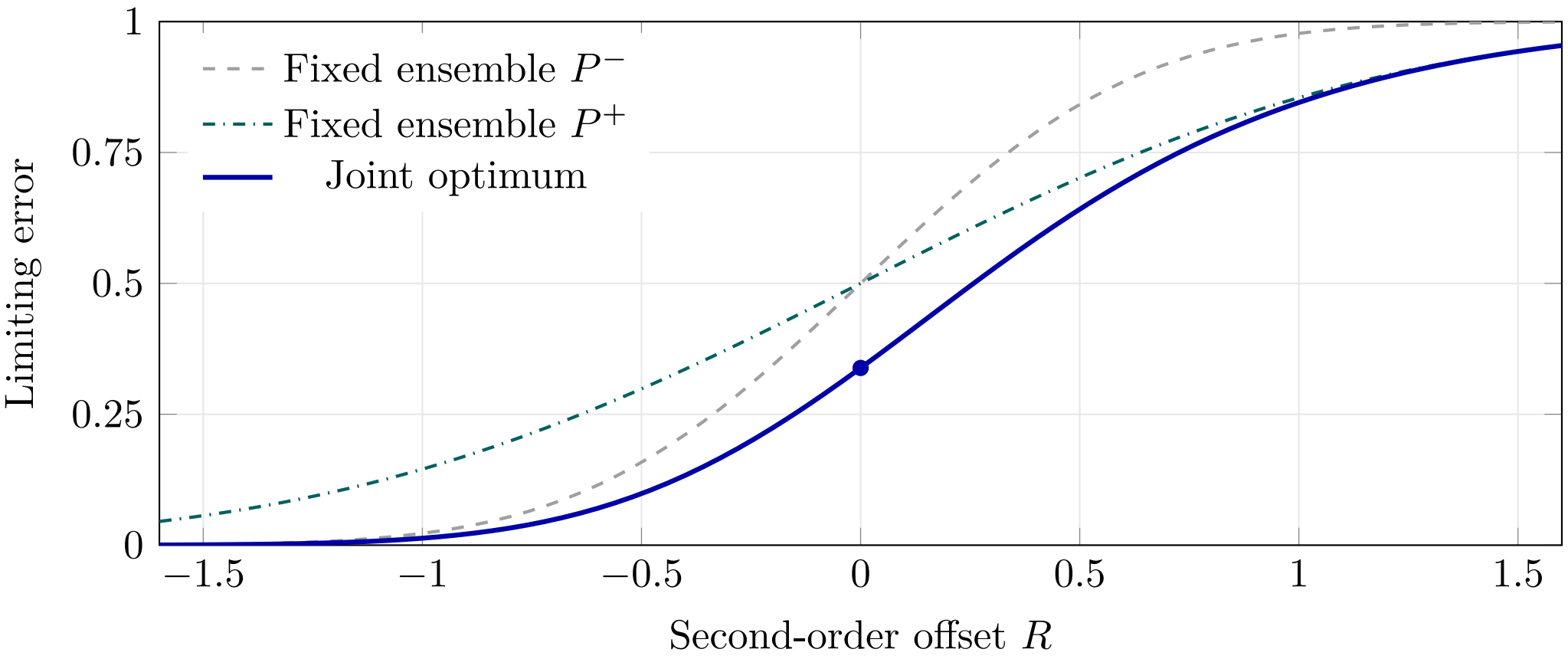

For an i.i.d.\ Bernoulli$(1/5)$ source, put
\[
 H=h_2(1/5),\qquad V_s=\frac4{25}(\log4)^2,
 \qquad w=\frac{C}{H}V_s.
\]
At zero second-order offset, the limiting optimal error is
\begin{equation*}
 \mathcal E(0)=\int_0^\infty\Phi\!\left(\frac{y}{\sqrt{V_+}}\right)
       \frac{e^{-y^2/(2w)}}{\sqrt{2\pi w}}\,dy
 =\frac14+\frac1{2\pi}\arctan\sqrt{\frac{w}{V_+}}
 \approx0.3385.
\end{equation*}
The integral follows from
$\frac{d}{dt}\int_0^\infty\Phi(tz)\varphi(z)\,dz=1/[2\pi(1+t^2)]$
and the value $1/4$ at $t=0$. Since $V_-<V_+$, the criterion
following Theorem~\ref{thm:cq-main} rules out a Gaussian limit.
Figure~\ref{fig:qutrit-law} compares the switched law with the two
Gaussian laws obtained by fixing the input distribution.

\subsection{Examples of exotic channels}
\label{sec:cq-zero-remainder}

We compute the coefficient first for a classical channel, then for
the qutrit channel of Section~\ref{sec:qutrit} after removing the input
letters corresponding to $\omega_1$ and $\omega_2$.

\begin{example}[A classical exotic channel]\label{ex:cq-zero-remainder}
We return to the three-input channel of Section~\ref{sec:cq-exotic-main},
\[
 W_1=(\tfrac12,\tfrac12,0),\qquad
 W_2=(0,0,1),\qquad W_3=(a,0,1-a),
\]
where the root $a\in(0,1)$ of $h_2(a)=a\log2$ is the same as in
Section~\ref{sec:qutrit}. All three divergences from
$\sigma_*=(1/4,1/4,1/2)$ equal $\log2$. The distribution
$P_0=(1/2,1/2,0)$ achieves capacity and is the only one with
average output state $\sigma_*$. The second output coordinate
fixes $P(1)=1/2$, after which the first forces $P(3)=0$.
The information densities for $W_1$ and $W_2$ are constant, so
$V_-=V_+=0$. We normalize the perturbation by $h_3=1$, giving
\[
 B_h=V(W_3\Vert\sigma_*)=a(1-a)\left[\log\frac{2a}{1-a}\right]^2>0.
\]
If $h_1=\beta$, then $h_2=-1-\beta$ and the output displacement
is $W_h=(a+\beta/2,\ \beta/2,\ -a-\beta)$. Its cost is
\[
 \mathcal A(W_h)=2(a+\beta/2)^2+2(\beta/2)^2+(a+\beta)^2
                =a^2+2(a+\beta)^2.
\]
At the minimum $\beta=-a$ we have $W_h=(a/2,-a/2,0)$ and $A_h=a^2$.
Hence $\kappa=B_h^2/a^2$ and $c_*\approx0.1741$.

The remainder in~\eqref{eq:cq-sharp-variance-deficit} is necessary even for this channel. Along
$P_t=P_0+t(-a,-(1-a),1)$, the output is
$(1/4+at/2,1/4-at/2,1/2)$. Write $\theta=\log(2a/(1-a))$.
The first input contributes an equally weighted two-point variance,
the second has zero conditional variance, and the third contributes
a Bernoulli variance. Thus
\begin{align*}
 V(P_t,W)
 &=\frac{1/2-at}{4}
     \left[\log\frac{1+2at}{1-2at}\right]^2
   +t a(1-a)[\theta-\log(1+2at)]^2\\
 &=B_ht+B't^2+O(t^3),\qquad
 B'=2a^2[1-2(1-a)\theta]>0,\\
 \Delta(P_t)
 &=\frac14\bigl[(1+2at)\log(1+2at)
                  +(1-2at)\log(1-2at)\bigr]\\
 &=a^2t^2+O(t^4).
\end{align*}
The defining equation for $a$ gives
$\theta=-\log(1-a)/a$. Also $a>3/4$, since
$h_2(3/4)-(3/4)\log2=\tfrac14\log(32/27)>0$.
The function $b\log(1/b)/(1-b)$ is increasing on $(0,1)$, so
$(1-a)\theta<(\log4)/3<1/2$, proving $B'>0$. It follows that
\[
 V(P_t,W)^2-\kappa\Delta(P_t)=2B_hB't^3+O(t^4).
\]
Thus the positive remainder in~\eqref{eq:cq-sharp-variance-deficit}
can have order $\Delta(P_t)^{3/2}$.

For this channel $v_*\approx0.08712$. With the Bernoulli$(1/5)$
source the $n^{1/6}$ coefficient is approximately $-0.08554$ at error
$0.1$ and $+0.08554$ at error $0.9$. Both errors give the same
$n^{1/3}$ coefficient $c_*\approx0.1741$. To put the smaller term in perspective, its magnitude
is only $0.86$ nats at $n=10^6$, where $\frac{7}{12}\log n\approx8.06$ nats.
Without an explicit bound on the $O(1)$ remainder, the expansion
does not resolve a shift of $0.86$ nats at that blocklength.
\end{example}

\begin{example}[A noncommuting exotic channel]
We keep $\rho_0,\rho_1,\rho_2$ and only $\omega_0$ from the
second triple in~\eqref{eq:qutrit-channel}. All four states have
entropy $\log2$ and $C=\log(3/2)$. Any positive weight on
$\omega_0$ gives nonzero off-diagonal entries in the standard basis.
The only distribution with average output state $I/3$ is therefore
the uniform one on the $\rho_j$. Thus $V_-=V_+=0$, while the
peripheral state $\omega_0$ has positive relative entropy variance
$V(\omega_0\Vert I/3)\approx0.6457$ and fails to commute with each
$\rho_j$. This four-input channel is exotic.

Giving $\omega_0$ unit weight in the perturbation and removing
equal weights from the $\rho_j$ gives $B_h=V(\omega_0\Vert I/3)$
and $W_h=\omega_0-I/3$. This displacement has zero diagonal.
Redistributing weights among the $\rho_j$ changes the average output
state by a traceless diagonal matrix. At $I/3$ the Hessian inner
product is proportional to the Hilbert--Schmidt inner product, so
these changes are orthogonal to $\omega_0-I/3$. Removing equal
weights therefore minimizes the cost, giving
\[
 A_h=\frac32\Tr(\omega_0-I/3)^2=\frac{(3a-1)^2}{4},
 \qquad \kappa=\frac{4B_h^2}{(3a-1)^2},
 \qquad c_*\approx0.1936.
\]
The corresponding variance of $T_\kappa$ is $v_*\approx0.1077$.
\end{example}

\subsection{Comparison with separate source and channel coding}\label{sec:cq-separation}

We compare joint coding with separate source and channel coding in
the model of Yaguchi and Hayashi~\cite[Section~VII]{YH19}. The source
encoder produces one of $M$ descriptions and the channel code
transmits one of $M$ labels. The two codes are fixed independently
of the uniform random permutation that assigns descriptions to labels.
Both terminals know the permutation, and a failure of either code
counts as an error. Each correctly compressed word is assigned a
uniform label, so its conditional probability of channel error,
averaged over the permutation, is the uniform-label error of the
channel code.

Let $s_k(M)$ be the minimum source coding error with $M$ descriptions
and recall the average channel coding error $c_n(M)$ of
Section~\ref{sec:messages}. For component errors $s$ and $c$ the
probability that both codes succeed is $(1-s)(1-c)$. Optimizing over
the two codes and over $M$ gives
\begin{equation}\label{eq:cq-separation-finite}
 e^*_{\rm sep}(k,n)
 =\inf_{M\ge1}\bigl[1-(1-s_k(M))(1-c_n(M))\bigr].
\end{equation}
We write $K_{\rm sep}(n,\varepsilon)=\max\{k:e^*_{\rm sep}(k,n)\le\varepsilon\}$.

\begin{proposition}[Second-order coefficient under separation]\label{prop:cq-separation}
Suppose the source and channel satisfy the hypotheses of
Theorem~\ref{thm:cq-main}, allowing arbitrary input sets as in
Section~\ref{sec:cq-extensions}. For fixed $0<\varepsilon<1$, let
\[
 R_{\rm sep}(\varepsilon)
 =\sup_{\substack{0<s,c<1\\(1-s)(1-c)\ge1-\varepsilon}}
 \bigl\{\sqrt w\,\Phi^{-1}(s)+g^{-1}(c)\bigr\},
\]
where $w=CV_s/H$ and $g^{-1}$ is the channel-coding coefficient
in~\eqref{eq:cq-zero-coefficient}. Then
\begin{equation}\label{eq:cq-separation-length}
 K_{\rm sep}(n,\varepsilon)H
 =nC+\sqrt n\,R_{\rm sep}(\varepsilon)+o(\sqrt n).
\end{equation}
\end{proposition}

\begin{proof}
We first determine the two component errors at a fixed offset for
$\log M$, then optimize over the offset. For every $\gamma>0$ the
source coding error satisfies
\begin{equation}\label{eq:cq-source-threshold}
 \Pr\{\ell_k\ge\log M+\gamma\}-e^{-\gamma}
 \le s_k(M)\le\Pr\{\ell_k>\log M-\gamma\}.
\end{equation}
For the upper bound we encode the words of probability at least $e^\gamma/M$, of which there are
at most $M$. For the lower bound, at most $M$ words can be recovered, and each recovered word in
the high-information tail has probability at most $e^{-\gamma}/M$.
Suppose now that $k_nH=nC+R\sqrt n+o(\sqrt n)$ and that
$t_n=(\log M_n-nC)/\sqrt n\to t\in\mathbb R$. Taking
$\gamma=n^{1/4}$ in~\eqref{eq:cq-source-threshold} and applying
the source central limit theorem gives
\begin{equation}\label{eq:cq-separation-source-limit}
 s_{k_n}(M_n)\longrightarrow\Phi_w(R-t).
\end{equation}
For equiprobable messages the self-information is $\log M_n$, so
Proposition~\ref{prop:cq-spectrum} with constant limiting offset $t$ gives
\begin{equation}\label{eq:cq-separation-channel-limit}
 c_n(M_n)\longrightarrow g(t)\qquad(t\ne0).
\end{equation}
At $t=0$ we retain the lower bound $g(0-)$ on the lower limit.

We claim that $e^*_{\rm sep}(k_n,n)$ converges to
\begin{equation}\label{eq:cq-separation-error-limit}
 \mathcal E_{\rm sep}(R)
 =\min_{t\in\mathbb R}\bigl\{1-\Phi_w(t-R)[1-g(t-)]\bigr\}.
\end{equation}
The minimum exists because the objective is lower semicontinuous
in $t$, tends to one at both ends of the real line and is strictly
below one for every finite $t<0$. For fixed $t\ne0$ and
$M_n=\lfloor e^{nC+t\sqrt n}\rfloor$,
\eqref{eq:cq-separation-source-limit} and
\eqref{eq:cq-separation-channel-limit} bound the upper limit by
$1-\Phi_w(t-R)[1-g(t)]$. Letting $t\uparrow0$ includes $t=0$ with
$g(0-)$. For the lower bound we choose $M_n$ whose error is
within $1/n$ of the infimum in~\eqref{eq:cq-separation-finite}. Their offsets
$t_n$ stay bounded. Along $t_n\to-\infty$ the source error
would tend to one by~\eqref{eq:cq-source-threshold}. Along
$t_n\to+\infty$ the channel error would tend to one by comparison
with every fixed positive offset, since $c_n(M)$ is nondecreasing in
$M$. Both possibilities contradict the upper bound strictly below one.
On a convergent subsequence $t_n\to t$, the limiting source error is
$\Phi_w(R-t)$ and the lower limit of the channel error is at least
$g(t-)$. Taking the minimum over $t$ proves the lower bound.

As a function of $R$, the minimum is Lipschitz with constant
$1/\sqrt{2\pi w}$, since each objective has this property.
It is strictly increasing. At any minimizer $t$ we have $g(t-)<1$,
so decreasing $R$ at that $t$ strictly lowers the objective.
The choice $t=R/2$ shows that the minimum tends to zero as
$R\to-\infty$. Splitting at $t=R/2$ bounds the minimum below by
$\min\{\Phi_w(R/2),g((R/2)-)\}$, which tends to one as $R\to+\infty$.

For $0<c<1$, the offsets with $g(t-)\le c$ form
$(-\infty,g^{-1}(c)]$, including when $g$ has a jump. Thus a channel
error at most $c$ and a source error at most $s$ are compatible
exactly when
\[
 R-\sqrt w\,\Phi^{-1}(s)\le t\le g^{-1}(c)
 \quad\text{for some }t.
\]
Hence $\mathcal E_{\rm sep}^{-1}(\varepsilon)=R_{\rm sep}(\varepsilon)$.
If a minimizing split has channel error zero, we may first decrease
$R$ slightly to allow a positive $c$ and then let $R$ increase to
the desired offset. Finally, $e^*_{\rm sep}(k,n)$ is nondecreasing
in $k$ by prefix consistency and is at least the optimal joint error.
Bracketing its limiting error at fixed offsets proves
\eqref{eq:cq-separation-length}.
\end{proof}

The loss under separation is easiest to see on a single probability
space. As in Theorem~\ref{thm:cq-main}, let $Y\sim\mathcal N(0,w)$
and let $U$ be an independent random threshold with distribution
function $g$. The limiting normalized self-information is $R+Y$, so the
limiting success probability for joint coding is $\Pr\{R+Y<U\}$. Under separation the number of
descriptions fixes one threshold $t$ for all words. Thus by
\eqref{eq:cq-separation-error-limit} the limiting success probability is
$\max_t\Pr\{R+Y\le t\le U\}$.

\begin{proposition}[Joint coding versus separation]\label{prop:cq-strict-separation}
Under the hypotheses of Proposition~\ref{prop:cq-separation}, consider
the Yaguchi--Hayashi separation model with uniform random relabeling.
For each fixed $0<\varepsilon<1$ the following hold.
\begin{enumerate}
\item[\textup{(a)}] If $V_+>0$, then
$\mathcal E^{-1}(\varepsilon)>R_{\rm sep}(\varepsilon)$.
If $V_+=0$, then
$\mathcal E^{-1}(\varepsilon)=R_{\rm sep}(\varepsilon)=\sqrt w\,z_\varepsilon$.
\item[\textup{(b)}] Suppose that the input alphabet is finite, the
channel is exotic and the source satisfies~\eqref{eq:source-information-be}.
Then
\[
 -O(1)\le K_{\rm sep}(n,\varepsilon)H-nC-\sqrt{nw}\,z_\varepsilon
 \le\tfrac12\log n+O(1),
\]
and consequently
\[
 \bigl(K(n,\varepsilon)-K_{\rm sep}(n,\varepsilon)\bigr)H
 \ge c_*n^{1/3}+\frac{z_\varepsilon v_*}{2\sqrt w}\,n^{1/6}
             +\tfrac1{12}\log n-O(1).
\]
For the three-input channel of Example~\ref{ex:cq-zero-remainder},
the upper bound on $K_{\rm sep}$ and the lower bound on the gain
both hold with equality up to $O(1)$.
\end{enumerate}
\end{proposition}

\begin{proof}
If $V_+>0$, then $U$ has unbounded support to the right, so
$\Pr\{t<R+Y<U\}>0$ for every finite $t$. In particular the
maximum of $\Pr\{R+Y\le t\le U\}$ is strictly less than $\Pr\{R+Y<U\}$.
Inverting the two error laws gives the strict inequality in~(a).
If $V_+=0$, then $U=0$ almost surely and $t=0$ attains the joint
success probability.

For~(b) we use a sharper estimate of the source-coding error.
With $X_k\sim\mathcal N(kH,kV_s)$ and $kH=nC+O(\sqrt n)$ we have,
uniformly in $M$,
\begin{equation}\label{eq:sharp-source-code}
 s_k(M)=\Pr\{X_k\ge\log M+\tfrac12\log n\}+O(n^{-1/2}).
\end{equation}
The lower bound follows from~\eqref{eq:cq-source-threshold} with
$\gamma=\frac12\log n$ and~\eqref{eq:source-information-be}.
For the upper bound, summing~\eqref{eq:unit-mass} over successive
unit intervals below $b$ bounds the number of words with $\ell_k\le b$ by
\[
 \E[e^{\ell_k}\1\{\ell_k\le b\}]\le K e^b/\sqrt n.
\]
Thus all words up to $b=\log M+\frac12\log n-\log K$ can be
encoded, and~\eqref{eq:source-information-be} gives the upper bound.

With $M=\lfloor e^{nC}/\sqrt n\rfloor$ we have $c_n(M)=O(n^{-1/2})$.
For a capacity-achieving distribution the NS sum equals $nC$ almost
surely, so this follows from~\eqref{eq:cq-one-shot-direct} with
$c=1$ and $\gamma=\frac12\log n$. By~\eqref{eq:sharp-source-code},
choosing $kH$ a sufficiently large constant below
$nC+\sqrt{nw}\,z_\varepsilon$ absorbs the channel error.

Conversely, for $k=K_{\rm sep}(n,\varepsilon)$ there is an $M_n$
with $(1-s_k(M_n))(1-c_n(M_n))\ge1-\varepsilon-1/n$.
By~(a) and Proposition~\ref{prop:cq-separation},
$kH=nC+\sqrt{nw}\,z_\varepsilon+o(\sqrt n)$, and the offsets
$(\log M_n-nC)/\sqrt n$ are bounded as in the preceding proof. In
fact they tend to zero, because a positive limit along a subsequence
would force $c_n(M_n)\to1$ there, while a negative limit would make
the source error exceed $\varepsilon$ in the limit. Consequently
$s_k(M_n)\to\varepsilon$ and $c_n(M_n)\to0$. For large $n$ we thus have $c_n(M_n)<1/4$, so
Theorem~\ref{thm:cq-exotic-uniform} at the fixed error $1/4$ gives
$\log M_n\le nC+O(1)$.
Now~\eqref{eq:sharp-source-code}, $s_k(M_n)\le\varepsilon+1/n$
and $\sqrt{kV_s}=\sqrt{nw}+O(1)$ give the upper bound on
$K_{\rm sep}(n,\varepsilon)H$. The gain follows from
Theorem~\ref{thm:cq-exotic-coefficient}. In
Example~\ref{ex:cq-zero-remainder} the first two inputs have disjoint
output supports and hence transmit $2^n=e^{nC}$ labels without
error. Equation~\eqref{eq:sharp-source-code} then gives equality
up to $O(1)$.
\end{proof}

For the qutrit channel and Bernoulli source of Section~\ref{sec:qutrit}, the optimized coefficients are
\begin{center}
\small
\begin{tabular}{@{}rrrrr@{}}
\toprule
$\varepsilon$ & $\mathcal E^{-1}(\varepsilon)$ & $R_{\rm sep}(\varepsilon)$ & $(s,c)$ & $(\mathcal E^{-1}-R_{\rm sep})/H$\\
\midrule
$0.1$ & $-0.4950$ & $-0.6397$ & $(0.1,0)$ & $0.2891$\\
$0.5$ & $\phantom{-}0.2578$ & $\phantom{-}0$ & $(0.5,0)$ & $0.5153$\\
$0.9$ & $\phantom{-}1.228$ & $\phantom{-}0.6779$ & $(0.5306,0.7869)$ & $1.100$\\
\bottomrule
\end{tabular}
\end{center}
The final column gives the coefficient of $\sqrt n$ in the number of additional source symbols
that joint coding can transmit. Entries with $c=0$ are endpoint limits, with $c\downarrow0$ and
$s\to\varepsilon$. At total error $0.9$, the optimal split has channel error above $1/2$.

\subsection{Logarithmic terms under separation}\label{sec:log-separation}

For a noiseless channel the $\frac12\log n$ term in joint coding
comes entirely from the source. Under separation the channel code
can contribute a logarithmic term of its own.

\begin{corollary}[Joint and separate coding]\label{cor:singular-joint}
In either case of Theorem~\ref{thm:singular}, if the source
satisfies~\eqref{eq:source-information-be}, then
\begin{align*}
 K(n,\varepsilon)H
 &=nC+\sqrt{n(w+V)}\,\Phi^{-1}(\varepsilon)+\tfrac12\log n+O(1),\\
 K_{\rm sep}(n,\varepsilon)H
 &=nC+\sqrt n\,R_{\rm sep}(\varepsilon)
        +(\tfrac12+\gamma)\log n+O(1),
\end{align*}
where $K_{\rm sep}$ refers to separation with uniform random relabeling.
\end{corollary}

A $\frac12\log n$ term in the coding of equiprobable messages,
when present, adds to that of the source under separation. The
joint code has a single $\frac12\log n$ term in both cases.

\begin{proof}[Proof of Corollary~\ref{cor:singular-joint}]
By~\eqref{eq:positive-sd}, $\omega(v)=O(\sqrt v)$ in both cases.
Theorem~\ref{thm:compact-rate} with $q_n=1$ gives the joint expansion.

For separation write $R_0=(kH-nC-(\frac12+\gamma)\log n)/\sqrt n$.
For bounded $R_0$ and $t$ as in~\eqref{eq:singular-error}, the
source estimate~\eqref{eq:sharp-source-code} and the channel
estimate~\eqref{eq:singular-error} give
\[
 1-(1-s_k(M))(1-c_n(M))
 =1-\Phi_w(t-R_0)[1-\Phi_V(t)]+O(n^{-1/2}).
\]
The optimizing offsets stay bounded uniformly on compact
$R_0$-intervals. At $t$ near zero the error is bounded away from
one, whereas $t\to-\infty$ forces the source error to one and
$t\to+\infty$ forces the channel error to one, by monotonicity
and comparison at fixed offsets. Rounding $M$ at a minimizing
real offset changes the Gaussian expression by $o(n^{-1/2})$.
Thus $e^*_{\rm sep}(k,n)=\mathcal E_{\rm sep}(R_0)+O(n^{-1/2})$.
On these compact intervals the derivative of the Gaussian
objective with respect to $R_0$ has a positive lower bound,
which also bounds the difference quotients after minimization
from below. Bracketing $R_{\rm sep}(\varepsilon)$ within
$O(n^{-1/2})$ gives the separation formula.
\end{proof}

\section{Discussion}\label{sec:cq-discussion}

Under~\eqref{eq:source-information-be}, the logarithmic term in
joint coding for a finite input alphabet has coefficient $\frac12$
or $\frac7{12}$. For exotic channels, how much survives under
separation remains open in general. In the three-input channel of
Example~\ref{ex:cq-zero-remainder}, two inputs transmit a bit without
error, and separate coding retains $\frac12\log n$ of the
$\frac7{12}\log n$. When no capacity-achieving distribution allows
zero-error transmission at rate $C$,
Proposition~\ref{prop:cq-strict-separation} leaves a gap of
$\frac12\log n$. Closing it requires knowing how fast the channel
error can vanish as the number of messages approaches $e^{nC}$.

For equiprobable messages Theorem~\ref{thm:singular} assumes
$V_-=V_+>0$. Even then, its two cases leave out a finite channel
that is nonsingular only because of inputs unused at capacity.

For infinite input alphabets Theorem~\ref{thm:compact-rate}
relates the order of the remainder to the variance available near
capacity. It leaves open the leading coefficient when this remainder
grows faster than $\log n$. For example, can one recover a random
threshold from the local geometry of the channel image, as we did
for finite exotic channels?

At the other extreme, both source and channel dispersion may vanish.
Example~\ref{ex:cq-markov-boundary} shows that the error at the first-order boundary can then
depend even on the endpoints of a source word. For channels with memory,
Theorem~\ref{thm:cq-covariant-memory} leaves a different question.
Beyond the Markov examples in Section~\ref{sec:cq-covariant-memory},
for which correlated quantum states does the required spectral
central limit theorem hold?

\appendix
\section{Source models, compact images, and boundary cases}\label{sec:cq-refinements}

\subsection{Sources satisfying the quantitative hypothesis}
\label{sec:source-quantitative-assumption}

\begin{proposition}[Memoryless and Markov sources]\label{prop:quantitative-source-extension}
An i.i.d.\ source on a finite alphabet with $H>0$ and $V_s>0$
satisfies~\eqref{eq:source-information-be}. So does every stationary finite-state irreducible
aperiodic Markov source with $H>0$ and positive asymptotic variance $V_s$ of its self-information.
\end{proposition}

\begin{proof}
For an i.i.d.\ source, $\ell_k$ is the sum of $k$ independent copies of $-\log p_1(M_1)$, a bounded
random variable on the support of $p_1$. The usual Berry--Esseen theorem
gives~\eqref{eq:source-information-be} when $V_s>0$.

For a Markov source let $(q_{ij})$ be the transition matrix and
$\pi$ the stationary distribution. The pair process $(M_t,M_{t+1})$
is again an irreducible aperiodic Markov chain on the allowed
transitions $\{(i,j):q_{ij}>0\}$, with stationary distribution
$\pi_iq_{ij}$. The function $f(i,j)=-\log q_{ij}$ is bounded on
this set, has mean $H$, and satisfies
\[
 \ell_k-kH
 =\sum_{t=1}^{k-1}\bigl(f(M_t,M_{t+1})-H\bigr)-\log\pi_{M_1}-H .
\]
We may now apply the Berry--Esseen theorem for a bounded functional of a finite irreducible
aperiodic Markov chain~\cite{Bolthausen80} to the sum over pairs. Its asymptotic variance is
$V_s>0$. The initial term $-\log\pi_{M_1}-H$ is bounded, so including it shifts the two
comparison thresholds by $O(k^{-1/2})$ after normalization. Replacing $k-1$ by $k$ in the
variance scale costs only $O(k^{-1})$. This yields~\eqref{eq:source-information-be}. In this
setting exponential mixing makes the covariance series for $V_s$ absolutely convergent and
$\Var(\ell_k)=kV_s+O(1)$.
\end{proof}

\subsection{Compact images without a logarithmic remainder}\label{sec:cq-slow-remainder}

For infinite input alphabets, mutual information need not decay quadratically away from the
capacity-achieving set~\cite[Example~2]{NC25}. The following construction shows that
compactness of the channel image is also insufficient for a logarithmic coding remainder, even
with three classical output symbols and $V_-=V_+>0$.

\begin{proposition}[A compact image with remainder of order $\sqrt{n/\log n}$]\label{prop:cq-slow-remainder}
There is a compact classical channel image with three output
symbols, $C>0$ and $V_-=V_+=v_0>0$ with the following property.
For every source satisfying~\eqref{eq:source-information-be} and
every fixed $0<\varepsilon<1$ there are constants $0<c<c'$ such
that, for all sufficiently large $n$,
\[
 c\sqrt{\frac n{\log n}}
 \le K(n,\varepsilon)H-nC-\sqrt{n(w+v_0)}\,\Phi^{-1}(\varepsilon)
 \le c'\sqrt{\frac n{\log n}},
\]
where $w=CV_s/H$.
\end{proposition}

\begin{proof}
We construct channel rows whose variance increases by $t$ while
their entropy increases by only $e^{-1/t^2}$. For a positive
probability vector $p$ on three symbols and $u=(1/3,1/3,1/3)$,
we have $V(p\Vert u)=\Var_p(\log p_i)$. Let
\[
 p_0=(1/2,3/10,1/5),\qquad h_0=S(p_0),\qquad
 v_0=V(p_0\Vert u)>0.
\]
With $l_i=\log p_{0,i}$, the vector
\[
 a=(l_2-l_3,l_3-l_1,l_1-l_2)
\]
has zero sum and satisfies $\mathrm D S_{p_0}(a)=0$, whereas
\[
 \left.\frac{d}{dt}V(p_0+ta\Vert u)\right|_{t=0}
 =\sum_i a_i l_i^2
 =(l_1-l_2)(l_1-l_3)(l_2-l_3)>0.
\]
The entropy derivative along $(1,-1,0)$ is $\log(3/5)\ne0$, so the
map $p\mapsto(S(p),V(p\Vert u))$ has nonsingular derivative on
the probability simplex at $p_0$. The inverse function theorem
gives a smooth local family $p(t,s)$ with
\[
 S(p(t,s))=h_0+s,\qquad V(p(t,s)\Vert u)=v_0+t,
 \qquad p(0,0)=p_0.
\]
For sufficiently small $t_0>0$, the curve
$p(t)=p(t,e^{-1/t^2})$ for $0<t\le t_0$, with $p(0)=p_0$, has
entries bounded away from zero. The channel image consists of all
permutations of $p(t)$ for $0\le t\le t_0$.

Averaging the permutations of $p(t)$ gives $u$. Every row has
entropy at least $h_0$, with equality only at $t=0$. Therefore
\[
 C=\log3-h_0\approx0.06896>0,\qquad \sigma_*=u.
\]
Every capacity-achieving ensemble is supported on permutations of $p_0$ and has average $u$. All
those rows have variance $v_0\approx0.133$, so $V_-=V_+=v_0$.

A row at $t>0$ has deficit $C-D(p(t)\Vert u)=e^{-1/t^2}$ and
variance $v_0+t$. Taking the deficit to be zero at $t=0$, we have
$\int e^{-1/t^2}\,d\mu\le\Delta(\mu)$ for every ensemble $\mu$.
If $\Delta(\mu)\le\delta$, the set where $t\ge\sqrt{2/\log(1/\delta)}$
has mass at most $\sqrt\delta$, since the deficit there is at
least $\sqrt\delta$. Thus
\[
 r(\mu)-v_0=\int t\,d\mu
 \le\sqrt{2/\log(1/\delta)}+t_0\sqrt\delta .
\]
It follows that $\omega(\delta)=O(1/\sqrt{\log(1/\delta)})$.
Theorem~\ref{thm:compact-rate} with $q_n=\sqrt{n/(1+\log n)}$
gives the upper bound.

For the lower bound, let $\mu_n$ be uniform over the permutations
of $p(t_n)$ with $t_n=(2\log n)^{-1/2}$. Its deficit is
$e^{-1/t_n^2}=n^{-2}$, and
\[
 \eta(\mu_n)=\sqrt{v_0+t_n}-\sqrt{v_0}\ge c/\sqrt{\log n}.
\]
Lemma~\ref{lem:interval-gain} with $q_n=1$ gives the lower bound.
It holds even for $\varepsilon<1/2$ because a positive fraction
of the source words, measured by probability, still carry more
than $nC$ nats.
\end{proof}

\subsection{Finer scales at a zero-dispersion boundary}\label{sec:cq-two-scale}

At a zero-dispersion boundary, words with self-information within $O(1)$ of the available number
of nats can affect the limiting error. On a noiseless channel we can keep track of those words
exactly.

\begin{proposition}[The noiseless boundary]\label{prop:cq-noiseless-refinement}
Suppose a noiseless block channel has $N_n$ distinguishable labels.
For a finite source law $p_n$, let
\[
 J_n=-\log p_n(\widetilde M_n)-\log N_n,\qquad \widetilde M_n\sim p_n.
\]
The optimal error $e_n^*$ of transmitting $\widetilde M_n$ over this channel is
\begin{equation}\label{eq:cq-noiseless-finite}
 e_n^*=\sup_{0\le q\le1}
 \left\{\E\min(1,qe^{J_n})-q\right\}.
\end{equation}
If $J_n\xrightarrow{\,d\,} J$ on the extended real line, let $\beta_+=\Pr\{J=+\infty\}$ and let
$\nu$ be the restriction of the law of $J$ to $\mathbb R$. Then
\begin{equation}\label{eq:cq-noiseless-refined-limit}
 e_n^*\longrightarrow\beta_++
 \sup_{0\le q\le1}\left\{
 \int_{\mathbb R}\min(1,qe^a)\,d\nu(a)-q\right\},
\end{equation}
where the integral at $q=0$ is zero.
\end{proposition}

\begin{proof}
A noiseless code preserves the $N_n$ most probable messages. Sorting their probabilities shows that its discarded mass is
\begin{equation*}
 \sup_{t\ge0}\left\{\sum_m\min(p_n(m),t)-N_nt\right\}.
\end{equation*}
Bounding the first $N_n$ summands by $t$ leaves at most the discarded mass. Any $t$
between the $N_n$th and $(N_n+1)$st probabilities attains that mass, where we append zero
probabilities if necessary. If there are fewer than $N_n$ messages the optimum is zero at $t=0$.
With $q=N_nt$ we obtain~\eqref{eq:cq-noiseless-finite}, since $q>1$ cannot improve on zero.

For fixed $q>0$, the integrand $\min(1,qe^a)$ extends continuously to $[-\infty,+\infty]$, with
endpoint values zero and one. Weak convergence therefore gives the lower bound
in~\eqref{eq:cq-noiseless-refined-limit} after taking the supremum
over $q>0$. The limit $q\downarrow0$ includes the value $\beta_+$.
For the reverse bound we take maximizers $q_n\in[0,1]$ and pass
to a convergent subsequence realizing the upper limit. If
its limit is positive, the integrands converge uniformly on the compactified real line, so we
recover the objective at the limiting $q$. If $q_n\to0$, then for each finite continuity point
$a$ of the law of $J$,
\begin{equation*}
 \E\min(1,q_ne^{J_n})\le q_ne^a+\Pr\{J_n>a\}.
\end{equation*}
Taking the upper limit and then $a\to\infty$ bounds this subsequence by $\beta_+$, which is
already included in the right side of~\eqref{eq:cq-noiseless-refined-limit}.
\end{proof}

For a noiseless $d$-ary memoryless channel, $N_n=d^n$ and $C=\log d$.
A uniform source on $m_n$ messages with $\log m_n-nC\to a$ therefore
has limiting error $(1-e^{-a})_+$. Varying $a$ and allowing it to
tend slowly to infinity gives every limiting error in $[0,1]$ with
$(\log m_n-nC)/\sqrt n\to0$. For nonuniform sources the optimization
in~\eqref{eq:cq-noiseless-refined-limit} is essential since the same
$q$ in that formula must serve all messages.

\begin{example}[A stationary source with bounded information fluctuations]\label{ex:cq-markov-boundary}
Let a stationary Markov source have transition matrix and invariant law
\begin{equation*}
 (q_{ij})=\begin{pmatrix}0&0&1\\0&0&1\\1/4&1/4&1/2\end{pmatrix},
 \qquad \pi=(1/6,1/6,2/3).
\end{equation*}
This chain is irreducible and aperiodic. With $r=(1,1,2)$, every allowed length-$n$ path
beginning at $i$ and ending at $j$ has probability
\begin{equation*}
 p_n(m^n)=\frac{r_ir_j}{3\,2^n}.
\end{equation*}
Here $q_{ij}=r_j/(2r_i)$ on allowed transitions, and $\pi_i=r_i^2/6$. Thus $H=\log2$,
$\ell_n=n\log2+O(1)$ uniformly, and $V_s=0$. The endpoint states become independent with law
$\pi$, so $\ell_n-n\log2$ converges to the law
\begin{equation*}
 \Pr\{J=\log3\}=\frac19,\qquad
 \Pr\{J=\log(3/2)\}=\frac49,\qquad
 \Pr\{J=\log(3/4)\}=\frac49.
\end{equation*}
Over $n$ uses of a binary noiseless channel, Proposition~\ref{prop:cq-noiseless-refinement}
gives limiting error $1/9$. More precisely,
\begin{equation}\label{eq:cq-markov-exact-error}
 e_n^*=\frac19+
 \begin{cases}
 (9\cdot2^n)^{-1},&n\text{ odd},\\
 2(9\cdot2^n)^{-1},&n\text{ even}.
 \end{cases}
\end{equation}
For the exact count, let $\mathrm B$ be the adjacency matrix of the allowed transitions,
\[
 \mathrm B=\begin{pmatrix}0&0&1\\0&0&1\\1&1&1\end{pmatrix},
 \qquad \operatorname{spec}(\mathrm B)=\{2,-1,0\}.
\]
The $(i,j)$ entry of $\mathrm B^{n-1}$ counts paths from $i$ to $j$. For $n\ge2$ the two nonzero
eigenvalues contribute $2^{n-1}rr^\top/6$ and $(-1)^{n-1}vv^\top/3$, where $v=(1,1,-1)^\top$ and
$r=(1,1,2)^\top$. Thus, writing $N=2^n$ and $s=(-1)^{n-1}$, we count $(N+s)/3$ paths with both
endpoints in state $3$, $(2N-4s)/3$ with one such endpoint, and $(N+4s)/3$ with neither. An
individual path in these three classes has probability $4/(3N)$, $2/(3N)$ and $1/(3N)$,
respectively. Since the first two classes contain $N-s$ paths, keeping the $N$ most probable
paths yields~\eqref{eq:cq-markov-exact-error}.
For $n=1$, the two most probable letters have total probability
$2/3+1/6=5/6$, giving the same formula. Thus even stationary Markov sources with the same $H$
and zero $V_s$ can have different errors at exact first-order
equality. The i.i.d.\ fair binary source has error zero.
\end{example}

An operator inequality lets us recover the error at scales that diverge more slowly than
$\sqrt n$, even for noncommuting outputs, when the limiting law of the centered and scaled
self-information has no atom at zero.

\begin{proposition}[Channels whose max-divergence radius equals capacity]\label{prop:cq-fine-scale}
Suppose a c-q channel with finite-dimensional output, compact
image and capacity $C>0$ admits a state $\sigma$ with
\begin{equation}\label{eq:cq-capacity-domination}
 W_x\le e^C\sigma\qquad\text{for all }x,
\end{equation}
or equivalently $D_{\max}(W_x\Vert\sigma)\le C$ for all $x$.
Then $\sigma=\sigma_*$ and $V_-=V_+=0$.

Let $p_n$ be distributions on finite message sets, $e_n^*$ the
optimal error of transmitting $\widetilde M_n\sim p_n$ over $n$ channel uses,
and $J_n=-\log p_n(\widetilde M_n)-nC$. For all $\gamma,c>0$,
\begin{align}
 \Pr\{J_n\ge\gamma\}-e^{-\gamma}
 &\le e_n^*\notag\\
 &\le(1+c)\Pr\{J_n>-\gamma\}
 +(2+c+c^{-1})e^{-\gamma}.\label{eq:cq-fine-scale-finite}
\end{align}
If $b_n\to\infty$ and $J_n/b_n\xrightarrow{\,d\,} J$, then
\begin{equation*}
 \Pr\{J>0\}\le\liminf_n e_n^*
 \le\limsup_n e_n^*\le\Pr\{J\ge0\}.
\end{equation*}
In particular the error converges to $\Pr\{J>0\}$ when $\Pr\{J=0\}=0$.
\end{proposition}

\begin{proof}
For an output state $\rho$, the Petz--R\'enyi divergence of order
two satisfies
\[
 D(\rho\Vert\sigma)\le D_2(\rho\Vert\sigma)
 =\log\Tr\rho^2\sigma^{-1}\le D_{\max}(\rho\Vert\sigma)\le C.
\]
The first inequality follows by Jensen's inequality for the NS
variable $Z$ of $(\rho,\sigma)$, since $\E e^Z=\Tr\rho^2\sigma^{-1}$.
For the second, with $\lambda=D_{\max}(\rho\Vert\sigma)$, the
operator $B=\sigma^{-1/2}\rho\sigma^{-1/2}$ satisfies
$0\le B\le e^\lambda I$ on the support of $\sigma$.
Conjugating $B^2\le e^\lambda B$ by $\sigma^{1/2}$ gives
$\rho\sigma^{-1}\rho\le e^\lambda\rho$.
Averaging over a finite capacity-achieving ensemble and applying
\eqref{eq:cq-relative-identity} gives $\sigma=\sigma_*$.
Whenever $D(\rho\Vert\sigma_*)=C$, equality in Jensen's inequality forces
$Z=C$ almost surely. Each eigenvector with positive eigenvalue is therefore an eigenvector of
$\sigma_*$, with eigenvalue smaller by the factor $e^C$. With $E_\rho$ the support projection,
\begin{equation*}
 \rho=e^C\sigma_*E_\rho,\qquad
 [\sigma_*,E_\rho]=0,\qquad
 \Tr\sigma_*E_\rho=e^{-C}.
\end{equation*}
This also proves that both dispersions vanish.

For the converse, the conditional success probability $s_m$ for
message $m$ with decoder element $D_m$ is at most
$e^{nC}\Tr(\sigma^{\otimes n}D_m)$ by~\eqref{eq:cq-capacity-domination},
so $\sum_m s_m\le e^{nC}$. Each message with $J_n\ge\gamma$ has
probability at most $e^{-nC-\gamma}$. Together these messages
contribute at most $e^{-\gamma}$ to success.

For achievability we draw codewords i.i.d.\ from a finite
capacity-achieving ensemble. Its NS sum equals $nC$ almost surely,
so~\eqref{eq:cq-one-shot-direct} gives the upper bound. For the
limit we take $\gamma_n\to\infty$ with $\gamma_n/b_n\to0$
and $c=e^{-\gamma_n/2}$. For any fixed $\delta>0$, the open- and
closed-set bounds in the portmanteau theorem give
\[
 \liminf_n\Pr\{J_n\ge\gamma_n\}
 \ge\liminf_n\Pr\{J_n/b_n>\delta\}
 \ge\Pr\{J>\delta\},
\]
\[
 \limsup_n\Pr\{J_n>-\gamma_n\}
 \le\limsup_n\Pr\{J_n/b_n\ge-\delta\}
 \le\Pr\{J\ge-\delta\}.
\]
Letting $\delta\downarrow0$ proves the assertion, since the additive
terms in~\eqref{eq:cq-fine-scale-finite} and $c$ tend to zero.
\end{proof}

For example, the three qubit trine states
$|\psi_j\rangle=(|0\rangle+e^{2\pi i j/3}|1\rangle)/\sqrt2$, $j=0,1,2$, average to $I/2$ and
have capacity $\log2$. They satisfy~\eqref{eq:cq-capacity-domination}, although they are
nonorthogonal and do not commute. Proposition~\ref{prop:cq-fine-scale} applies at every
divergent scale. The constant-order error remains sensitive to the channel.
\section{A decoder for the logarithmic term}\label{sec:sharp-decoder}

There is a simple reason to expect a gain of $\frac12\log n$ in
joint coding. Under~\eqref{eq:source-information-be}, when
$k=nC/H+O(\sqrt n)$, the words whose
self-information lies in any given interval of length one have total
probability $O(n^{-1/2})$. For a classical channel we can use this
observation after conditioning on the output. When the output states
do not commute, the receiver has no such observation to condition on.
We construct a measurement that averages over the words as part of
the decoding.

Here are the four coding bounds we need. In each, we draw the
codewords independently. For a word $m$ assigned input distribution
$P$, we draw $x^n(m)$ from $P^{\otimes n}$ and write $Z_m$ for the NS
variable of its output relative to $Q^{\otimes n}$, where
$Q=\sum_xP(x)W_x$. Unless we condition on $x^n(m)$, the probability
includes the draw of this codeword.

\begin{proposition}[A bounded number of input distributions]\label{prop:fixed-code}
Suppose $\sup_a\Pr\{a\le\ell_k\le a+1\}\le K_0/\sqrt n$.
Assign the source words to at most $l$ input distributions, each
supported on at most $N_0$ letters and with positive definite average
output. There is a code with
\[
 P_e\le\sum_m p_m\Pr\{Z_m<-\log p_m-\tfrac12\log n+1\}
                 +O(n^{-1/2}).
\]
The implied constant depends only on $K_0,l,N_0$ and the output
dimension. The distributions may vary with $n$.
\end{proposition}

\begin{proposition}[Joint coding for an exotic channel]\label{prop:variable-code}
Suppose the channel is exotic with finite input alphabet and the
source satisfies~\eqref{eq:unit-mass}. For the classes
$r=0,\ldots,r_{\max}$, input distributions $P_0+t_rh$ and constants
$b_0,\theta_r,d_r$ of Section~\ref{sec:sharp-encoding}, there is a
code with
\[
 P_e\le \Pr\{\ell_k>b_0+r_{\max}^2\}
   +\sum_{m\text{ retained}}p_m
       \Pr\{Z_m<-\log p_m+\log\theta_r+5d_r+2\}+O(n^{-1/2}),
\]
where $r$ in the sum is the class of $m$.
\end{proposition}

For $M$ equiprobable messages, we need a bound that allows us to
discard a fraction of the codewords after drawing the code. Given
$\beta_n$ and $\nu_n$, we seek a decoder whose conditional error
for every codebook and every message $m$ satisfies
\begin{equation}\label{eq:decoder-conditional}
 P_{e|m}\le\Pr\{Z_m<\log M-\beta_n+1\mid x^n(m)\}+\delta_m,
 \qquad \delta_m\ge0,\quad \frac1M\sum_m\E\delta_m=O(\nu_n).
\end{equation}
The expectation is over the random codebook. The bound on the
average loss is uniform in $M\ge1$.

\begin{proposition}[Equiprobable messages for an exotic channel]\label{prop:uniform-code}
For a finite-input exotic channel, let $P=P_0+th$ with $h$ as in
Lemma~\ref{lem:cq-tilt}. For sufficiently small $t>0$ with
$nt\ge1$ and $nt^3$ bounded, there is a decoder satisfying
\eqref{eq:decoder-conditional} with $\beta_n=\frac12\log(nt)$ and
$\nu_n=(nt)^{-1/2}$. The constant may depend on the bound on $nt^3$.
\end{proposition}

\begin{proposition}[Equiprobable messages at positive dispersion]\label{prop:positive-code}
Suppose $V_-=V_+=V>0$ and fix a capacity-achieving distribution $P$
of finite support. Let $\gamma=0$ if the channel is singular and
$\gamma=1/2$ if $P$ has nonsingular support, in the sense of
\eqref{eq:common-spectrum}. In either case there is a decoder satisfying
\eqref{eq:decoder-conditional} with $\beta_n=\gamma\log n$ and
$\nu_n=n^{-1/2}$. In particular, for fixed $0<\varepsilon<1$,
for all sufficiently large $n$ one can achieve maximal error
strictly below $\varepsilon$ with
\[
 \log M\ge nC+\sqrt{nV}\,\Phi^{-1}(\varepsilon)+\gamma\log n-O(1).
\]
\end{proposition}

We use a modification of the integral pretty-good measurement of
Beigi and Tomamichel~\cite{BT24}. To bound its success probability
we compare the weighted output of the transmitted word with a
spectral cutoff of an auxiliary operator $\Omega$. Two terms
reduce the resulting bound, the interference from competing
words and the cost of moving the cutoff. For a fixed input
distribution, the source bound controls both
(Section~\ref{sec:fixed-sweep}).

In Proposition~\ref{prop:variable-code} the number of input
distributions grows with $n$. We take $\Omega$ to be a weighted sum of their product
outputs. We bound the interference in Section~\ref{sec:operator-posterior}
and the cost of moving the cutoff first for one product output and
then for the mixture (Sections~\ref{sec:product-increase}
and~\ref{sec:move-cutoff}). Finally, Section~\ref{sec:product-return}
compares the test against the mixture with the test against each
product output. The last two subsections treat equiprobable messages.

\subsection{The measurement and its success probability}\label{sec:integrated-measurement}

We may count some words as errors. For each remaining word $m$ of
probability $p_m>0$, fix $d_m\ge0$ before drawing the code and write
$\rho_m$ for the output state of its codeword. Decompose the output
space into mutually orthogonal subspaces, called \emph{blocks},
invariant under $\rho_m$. This decomposition may depend on $x^n(m)$
alone. On each block where $\rho_m$ does not vanish, put
\[
 \rho=\rho_m|_{\rm block},\qquad \Lambda=\|\rho\|_\infty,\qquad
 X=\rho/\Lambda.
\]
The operator $\Lambda_m$ equals $\Lambda I$ on each such block.
We omit zero blocks throughout.

To analyze the measurement we use two operators $\Omega>0$ and
$T\ge0$ that preserve every block of every possible codeword.
Neither needs to have trace one. Write
$\mathsf P_j=\{\log\Omega\le j\}$ for $j\in\mathbb Z$ and set
$\alpha=7/8$. The \emph{scale} of the block is $\log(p_m\Lambda)$.
We define its \emph{cutoff} $a$ and the function $F_\rho$ by
\[
 a=\lfloor\log(p_m\Lambda)-4d_m\rfloor,\qquad
 F_\rho(j)=\Tr\bigl(\sqrt\rho\,\mathsf P_j\sqrt\rho\bigr)^\alpha.
\]
For $S>0$ we use the norm $\|B\|_S=\|S^{-1/4}BS^{-1/4}\|_2$.
For states $B,S$, its square is the exponential of the sandwiched
R\'enyi divergence of order two.

Let $f(v)=e^{v-|v|/2}$. On each block of word $m$, define $B_m(z)$
to be $f(z+\log(p_m\Lambda)-d_m)X$, and set it to zero on the
omitted blocks. Our decoding operators are
\begin{equation}\label{eq:integrated-povm}
 C(z)=\Bigl(I+\sum_mB_m(z)\Bigr)^{-1},\qquad
 D_m=\int_{\mathbb R}C(z)B_m'(z)C(z)\,dz.
\end{equation}
The integrands are positive and sum to $-C'(z)$ almost everywhere.
Since $C(-\infty)=I$, the $D_m$ sum to at most $I$. We may assign
the unused part to any one word.

With $e^v$ in place of $f(v)$ we would have
$B_m(z)=e^zp_me^{-d_m}\rho_m$, and the substitution $s=e^{-z}$
would give the integral pretty-good measurement of Beigi and
Tomamichel~\cite{BT24} (see also~\cite[Eq.~(9)]{CL25}).
Our choice makes $e^{-v}f(v)$ decay exponentially in both directions,
so that we can sum contributions from different scales.

\begin{lemma}[Success probability of the integrated measurement]\label{lem:integrated}
Suppose a single operator $T$ bounds the contribution of every unit
interval of scales, in the sense that for all $q\in\mathbb R$ and
$b\in\{1,4\}$,
\begin{equation}\label{eq:scale-posterior}
 \sum_m p_m e^{-d_m}\E\bigl[\rho_m
 \{\log(p_m\Lambda_m)-bd_m\in[q,q+1)\}\bigr]\le T .
\end{equation}
For integers $N\ge0$ put
\[
 \mathcal L_N=\sum_m p_m e^{-d_m/16}\E\sum_{\rm blocks}
    \Lambda^{1-\alpha}\bigl[F_\rho(a)-F_\rho(a-N)\bigr].
\]
Then the expected success probability is at least
\begin{equation}\label{eq:integrated-lower}
 \sum_m p_m\E\sum_{\rm blocks}\Tr\rho\,\mathsf P_a
 -K\|T\|_\Omega^2
 -K\int_0^\infty e^{-y/16}\mathcal L_{\lceil2y\rceil}\,dy
\end{equation}
for a numerical constant $K$. For each realization of the code the conditional
success probability of word $m$ is at least
$\sum_{\rm blocks}\Tr\rho\,\mathsf P_a-\delta_m$, with
$\delta_m\ge0$ and $\sum_m p_m\E\delta_m$ bounded by the sum of
the two losses in~\eqref{eq:integrated-lower}.
\end{lemma}

\begin{proof}
On a block, $B_m(z)=e^zp_me^{-d_m}e^{-|v|/2}\rho$ with
$v=z+\log(p_m\Lambda)-d_m$. Splitting the $v$-axis into unit
intervals and applying~\eqref{eq:scale-posterior} with $b=1$ gives
$\sum_m\E B_m(z)\le K e^z T$.

Fix the transmitted word $m$ and its codeword. In the success
probability we keep the terms in which $\rho_m$ and $B'_m$ come
from the same block. All omitted traces are nonnegative. Each
retained term in the integrand has the form
\[
 p_m\Lambda f'(v)\Tr(\sqrt X C(z)\sqrt X)^2.
\]
Let $B(z)$ be the compression of $\sum_{m'\ne m}B_{m'}(z)$ to
this block. The compression of an inverse dominates the inverse of
the compression, by the Schur complement. We can therefore replace
the compression of $C(z)$ by $(I+f(v)X+B(z))^{-1}$ in a lower bound,
since the trace of the square increases in the positive semidefinite
order. The resolvent identity gives the following lower bound
for the block's contribution,
\[
 p_m\Lambda\int_{\mathbb R} f'(v)\Tr g_v(\widehat X)\,dv,\qquad
 \widehat X=\sqrt X(I+B(z))^{-1}\sqrt X,\qquad
 g_v(x)=\frac{x^2}{(1+f(v)x)^2}.
\]
If $\widehat X$ were independent of $v$, we could integrate exactly since
$\int_{\mathbb R}f'(v)g_v(x)\,dv=x$ for $x\ge0$.

We replace $\widehat X$ by $\widehat X_a$, where $\widehat X_j=\sqrt X \mathsf P_j\sqrt X$.
We use twice the fact that, for $0\le A\le B$, the ordered
eigenvalues satisfy $\lambda_i(A)\le\lambda_i(B)$, so that
\begin{equation}\label{eq:ordered-eigenvalues}
 \Tr g_v(B)-\Tr g_v(A)
 =\sum_i\int_{\lambda_i(A)}^{\lambda_i(B)}g_v'(x)\,dx\ge0 .
\end{equation}

First put $y=v-d_m$, $N=\lceil2\max(y,0)\rceil$ and $j=a-N$.
Completing the square gives $A^{-1}\ge2J-JAJ$ for $A>0$ and
$J=J^\dagger$. With $A=I+B(z)$ and $J=\mathsf P_j$ we obtain
$\widehat X+E\ge \widehat X_j$ with $E=\sqrt X \mathsf P_j B(z) \mathsf P_j\sqrt X\ge0$.
Since $0\le f'(v)g'_v(x)\le K$ for $x\ge0$,
\eqref{eq:ordered-eigenvalues} gives
\[
 f'(v)\Tr g_v(\widehat X)\ge f'(v)\Tr g_v(\widehat X+E)-K\Tr E
                  \ge f'(v)\Tr g_v(\widehat X_j)-K\Tr E.
\]
Thus the interference costs at most
\begin{equation}\label{eq:integrated-interference}
 Kp_m\Lambda\Tr E=Kp_m\Tr\rho\,\mathsf P_j B(z)\mathsf P_j
\end{equation}
per block in the integrand. This estimate holds without
\eqref{eq:scale-posterior}, a fact we shall use in
Section~\ref{sec:singular-decoder}.

Conditional on the transmitted codeword, independence bounds the expectation
of $B(z)$ by the compression of $K e^z T$. Now
$z\le y-2d_m-j-N\le-|y|-d_m-j$.
For each $y$ we sum first over the blocks and words with the same $j$.
By~\eqref{eq:scale-posterior} with $b=4$ and $q=j+N$ the total
cost after averaging and integrating is at most
\[
 K\int_{\mathbb R}e^{-|y|}\,dy\sum_{j\in\mathbb Z}
   e^{-j}\Tr T \mathsf P_j T \mathsf P_j\le K'\|T\|_\Omega^2 .
\]
In an eigenbasis of $\Omega$, the coefficient of
$|T_{il}|^2$ in the sum is bounded by
$K/\max(\omega_i,\omega_l)\le K/\sqrt{\omega_i\omega_l}$,
where $\omega_i,\omega_l$ are the corresponding eigenvalues.

It remains to replace $\widehat X_j$ by $\widehat X_a$. They coincide for $y\le0$.
For $y>0$ we have $v=y+d_m>0$ and $f(v)=e^{v/2}$. With
$u=f(v)x$,
\[
 f'(v)g_v'(x)=\frac{u}{(1+u)^3}\le u^{\alpha-1}
             =e^{-v/16}x^{\alpha-1}\qquad(x>0).
\]
Since $\widehat X_j\le \widehat X_a$ and $\Tr \widehat X_j^\alpha=\Lambda^{-\alpha}F_\rho(j)$,
integrating this bound in~\eqref{eq:ordered-eigenvalues} gives
\[
 f'(v)\bigl[\Tr g_v(\widehat X_a)-\Tr g_v(\widehat X_j)\bigr]
 \le Ke^{-v/16}\Lambda^{-\alpha}\bigl[F_\rho(a)-F_\rho(a-N)\bigr].
\]
After multiplication by $p_m\Lambda$, summation and integration
over $y>0$, this gives the last term of~\eqref{eq:integrated-lower}.
With $\widehat X_a$ fixed, integration of the main term now gives
$p_m\Lambda\Tr \widehat X_a=p_m\Tr\rho \mathsf P_a$.
Both losses are nonnegative for each realization of the codebook.
Summing the two bounds over the blocks of word $m$, integrating
and dividing by $p_m$ gives $\delta_m$. We used
\eqref{eq:scale-posterior} only to bound the average interference.
\end{proof}

\paragraph{From a spectral cutoff to an NS tail.}
We record how the first term of~\eqref{eq:integrated-lower} gives
the desired probability for a single product reference $S=Q^{\otimes n}$.
Fix $x^n(m)$ and suppose $S>0$ preserves its blocks. Choose
eigenbases $(v_i)$ of $\rho_m$ and $(u_j)$ of $S$ within the blocks,
with respective eigenvalues $\xi_i$ and $\lambda_j$. The NS law
assigns probability $\xi_i|\langle v_i,u_j\rangle|^2$ to $(i,j)$.
Thus the two sampled vectors belong to the same block $\mathcal B$
almost surely, and the marginal weight of $u_j$ is
$\langle u_j,\rho_m u_j\rangle$.

Write $a_{\mathcal B}$ for the cutoff on this block. For $\theta>0$
and an integer $b\ge0$, the marginal identity gives
\begin{align}
 \sum_{\rm blocks}\Tr\rho\,\{\log(\theta S)\le a-b\}
 &=\Pr\{\log(\theta\lambda_j)\le a_{\mathcal B}-b\mid x^n(m)\}
 \notag\\
 &\ge\Pr\{Z_m\ge-\log p_m+\log\theta+4d_m+b+1\mid x^n(m)\}.
 \label{eq:single-reference-acceptance}
\end{align}
Indeed, $Z_m=\log(\xi_i/\lambda_j)$ and
$a_{\mathcal B}\ge\log(p_m\xi_i)-4d_m-1$ since $\xi_i\le\Lambda$.
For $\Omega=\theta S$ we take $b=0$. The extra shift $b$ will
be useful when we pass from the mixture to a single reference in
Section~\ref{sec:product-return}.

\subsection{The contribution of a fixed input distribution}\label{sec:fixed-sweep}

We divide the $n$ positions into two halves differing in length by
at most one. Within each half we collect the occurrences of each
input letter and decompose their tensor product into isotypic
subspaces for the permutation group on these positions
(Schur--Weyl duality). Our blocks are tensor products of these
subspaces over the letters and the two halves. The codeword state
preserves the blocks, as does any operator invariant under
permutations within each half. All traces include the multiplicity
spaces. The two halves let us control the gap between the block
maximum and a sampled eigenvalue on one half and apply an interval
bound on the other. We use this independence in
Sections~\ref{sec:operator-posterior} and~\ref{sec:singular-decoder}.

We need a version of the trace estimate of Grootveld and
Wilde~\cite[Lemma~3.3]{GW26} that is uniform even when the letter
states vary with $n$.

\begin{lemma}[Block moments]\label{lem:block-moments}
For every codeword using at most $N_0$ distinct letters and
$1/4\le\beta\le1$,
\begin{equation}\label{eq:block-moment}
 \sum_{\rm blocks}\Lambda^{1-\beta}\Tr\rho^\beta
 \le\sum_{\rm blocks}\Tr\rho\,(\Lambda/\rho)^{3/4}\le K,
\end{equation}
where the ratio is taken on the support of $\rho$ and $K$ depends
only on $N_0$ and the dimension. The same bound holds on either
half.
\end{lemma}

\begin{proof}
The first inequality follows from $\rho\le\Lambda I$.
For the occurrences of one letter in one half, let
$p_1\ge\cdots\ge p_d>0$ be the eigenvalues of the letter state.
In a Schur block of highest weight $\lambda$,
the eigenvalues, apart from the common multiplicity, are indexed
by the Gelfand--Tsetlin patterns with top row $\lambda$
\cite[Eq.~(2.3) and Remark~2.2]{Molev06}. If $\lambda^{(j)}$ is
row $j$, the exponent of $p_j$ in the eigenvalue is
$|\lambda^{(j)}|-|\lambda^{(j-1)}|$, where $|\cdot|$ denotes the
row sum and row zero is empty. Put
$e_{ji}=\lambda_i-\lambda^{(j)}_i$ for $1\le i\le j$.
The ratio to the largest eigenvalue $\prod_i p_i^{\lambda_i}$ is
\[
 x=\prod_{j<d}(p_{j+1}/p_j)^{\sum_{i\le j}e_{ji}}.
\]
Replacing every $e_{ji}$ by $\lfloor e_{ji}/4\rfloor$ preserves
the interlacing inequalities
$e_{j+1,i}\le e_{ji}\le e_{j+1,i+1}+\lambda_i-\lambda_{i+1}$.
The new ratio is at least $x^{1/4}$, and each pattern has at
most $4^{d(d-1)/2}$ preimages. Thus $\sum x^{1/4}\le
4^{d(d-1)/2}\sum x$. Multiplying by the largest eigenvalue and
the common multiplicity gives the bound for this block, with its
trace on the right. It extends to singular states by continuity.
Taking products over the letters and the halves and summing over
blocks proves~\eqref{eq:block-moment}.
\end{proof}

In particular, for a fixed codeword, sample an eigenvector of
the output with probability equal to its eigenvalue $\xi$, using
an eigenbasis within the blocks. By~\eqref{eq:block-moment} and
Markov's inequality the gap $\log(\Lambda/\xi)$ on its block
exceeds $k\ge0$ with probability at most $K e^{-3k/4}$.
The same estimate holds on either half. We choose a basis in each
half using only its own letters and sample independently in the
two bases. Under the i.i.d.\ input law the letters and sampled
vector in one half are then independent of those in the other.

For joint coding we use the unit interval bound~\eqref{eq:unit-mass}.
Suppose a class of words uses one input distribution with product
output $S$ on average and the same $d_m=d$. In computing the
expectation we may first sum over the words with the codeword
held fixed. On each block, the condition in~\eqref{eq:scale-posterior}
restricts $\ell_k$ to a unit interval. Thus the contribution of the
class to that sum is at most $K e^{-d}S/\sqrt n$. Likewise, each
integer cutoff $a$ accounts for mass at most $K/\sqrt n$.
As $a$ varies, every unit increment of $F_\rho$ occurs at most $N$
times in $F_\rho(a)-F_\rho(a-N)$. The increments are nonnegative
and sum to $\Tr\rho^\alpha$. Hence the contribution to
$\mathcal L_N$ is at most
\begin{equation}\label{eq:sweep}
 \frac{K N e^{-d/16}}{\sqrt n}\,
 \E\sum_{\rm blocks}\Lambda^{1-\alpha}\Tr\rho^\alpha
 \le \frac{K' N e^{-d/16}}{\sqrt n}
\end{equation}
by Lemma~\ref{lem:block-moments}.

If the distributions in Proposition~\ref{prop:fixed-code} have
the same average output $Q$, we can already finish the proof.
Take $S=Q^{\otimes n}$, $d_m=0$, $\Omega=S/\sqrt n$ and
$T=K\Omega$. Since $\|\Omega\|_\Omega^2=\Tr\Omega$, both losses
in~\eqref{eq:integrated-lower} are $O(n^{-1/2})$.
Applying~\eqref{eq:single-reference-acceptance} with
$\theta=n^{-1/2}$ and $b=0$ gives the threshold
$-\log p_m-\frac12\log n+1$. We fix a codebook with at least
the expected success probability. For different average outputs
we also need Lemma~\ref{lem:projection-change} below.

\subsection{The input distributions for an exotic channel}\label{sec:exotic-sweep}

For Proposition~\ref{prop:variable-code} recall the classes
$0,1,\ldots,r_{\max}$ of Section~\ref{sec:sharp-encoding}, their masses
$\pi_r$, and the i.i.d.\ input distributions $P_0+t_r h$. Write
\[
 Q_r=\sigma_*+t_rW_h,\quad S_r=Q_r^{\otimes n},\quad
 \theta_0=n^{-1/2},\quad \theta_r=n^{-2/3}\quad(r>0).
\]
For a word in class $r$ take $d_m=d_r$, where
$d_0=0$ and $d_r=64(1+u_r^{3/2})$ for $r>0$. Set
\[
 \omega_r=\theta_r e^{-u_r^{3/2}},\qquad
 \Omega=\sum_r\omega_r S_r .
\]
We use $t_0=u_0=0$. Put $\chi_r=1+\Tr\sqrt{S_r}\sqrt{\Omega/\theta_r}$.
We will use three estimates,
\begin{equation}\label{eq:mixture-cost}
 \Tr\Omega=\sum_r\omega_r=O(n^{-1/2}),\qquad
 \max_r\chi_r=O(n^{1/12}),\qquad
 \sum_r\omega_r\chi_r=O(n^{-1/2}).
\end{equation}
The total weight controls the interference. We need the uniform
bound when moving the cutoff in Section~\ref{sec:move-cutoff} and
the weighted sum when returning to the individual product outputs
in Section~\ref{sec:product-return}.

Since $u_r^{3/2}=r^3/\sqrt n$, comparison with the integral gives
$\sum_{r\ge1}e^{-u_r^{3/2}}=O(n^{1/6})$, proving the first estimate.
For the other two we bound $\chi_r-1$ by the trace norm of the
product and use
\[
 \|\sqrt{S_r}\sqrt{\Omega/\theta_r}\|_1
 \le \sum_j\sqrt{\omega_j/\theta_r}\,\|\sqrt{S_r}\sqrt{S_j}\|_1
 \le \sum_j\sqrt{\omega_j/\theta_r}\, e^{-c(r-j)^2}.
\]
The first inequality follows by writing $\sqrt{S_r}\Omega\sqrt{S_r}$
as a sum and using subadditivity of the trace of the square root.
For the second, fidelity multiplies under tensor products, and
$\|\sqrt{Q_r}\sqrt{Q_j}\|_1^2\le1-\|Q_r-Q_j\|_1^2/4$.
Since $Q_r-Q_j=(r-j)W_h/\sqrt{3An}$ and $W_h\ne0$, the overlap
of their tensor powers is at most $e^{-c(r-j)^2}$. For $r=0$ all
the weight ratios are at most one. For $r>0$ this remains true when
$j>0$, so these terms sum to at most $\sum_{k\in\mathbb Z}e^{-ck^2}$.
The exceptional term $j=0$ for $r>0$ is at most
$n^{1/12}e^{-cr^2}$, proving the uniform bound. These terms
contribute at most
$n^{-2/3}n^{1/12}\sum_{r\ge1}e^{-cr^2}=O(n^{-7/12})$
to the weighted sum, which proves the last estimate.

For $r>0$ we write $s_r=\sqrt{nt_r}$ and use
\begin{equation}\label{eq:mass-weights}
 \frac{\pi_r e^{-d_r/16}}{s_r}\le K\omega_r .
\end{equation}
Indeed, for $r\ge2$ we have $\pi_r=O(r/\sqrt n)$ and
$s_r=(n/(3A))^{1/4}\sqrt r$, so
\[
 \frac{\pi_r}{s_r}=O(n^{-3/4}\sqrt r)
                  =O(n^{-2/3}u_r^{1/4}),\qquad
 \frac{\pi_r e^{-d_r/16}}{s_r\omega_r}
                  =O\bigl(u_r^{1/4}e^{-3u_r^{3/2}}\bigr).
\]
The last expression is bounded. The first positive class has
$\pi_1/s_1=O(n^{-3/4}\log n)=O(n^{-2/3})$, and
$\omega_1=n^{-2/3}e^{-1/\sqrt n}$.

\subsection{A local limit bound in operator form}\label{sec:operator-posterior}

For each input distribution we need a single operator that bounds
the average output on \emph{every} unit interval of scales. The next
lemma plays the role of the posterior probability estimate in the
classical coding argument of Fang and Song~\cite[Section~9.3]{FS26}.

\begin{lemma}[Operator local limit bound]\label{lem:scale-interval}
Let $P$ have average output $Q>0$. Consider either of the following
choices of $P$ and $s$.
\begin{enumerate}
 \item $P=P_0+th$ for a finite-input exotic channel as in
 Lemma~\ref{lem:cq-tilt}, with $t>0$ sufficiently small,
 $nt\ge1$ and $s=\sqrt{nt}$.
 \item $P$ is fixed with finite support on which
 \eqref{eq:common-spectrum} fails, and $s=\sqrt n$.
\end{enumerate}
For a codeword drawn from $P^{\otimes n}$, let $\tau$ be its output
and $\Lambda$ the operator of block maxima from
Section~\ref{sec:fixed-sweep}. There is an operator $T_P\ge0$,
invariant under permutations within each half, with
$\|T_P\|_{Q^{\otimes n}}\le K$ uniformly in $n$ and, in the first
case, in $t$, such that for every interval $I$ of length one,
\begin{equation}\label{eq:posterior-ceiling}
 \E\bigl[\tau\,\{\log\Lambda\in I\}\bigr]\le T_P/s.
\end{equation}
\end{lemma}

\begin{proof}
We first use the actual eigenvalue in place of the maximum. For
each $l$ such that $e^l$ is a positive eigenvalue of a used letter, put
\[
 \Upsilon_l=Q^{-1/4}\Big(\sum_x P(x)W_x\{\log W_x=l\}\Big)Q^{-1/4},
 \qquad \Upsilon(v)=\sum_l e^{ivl}\Upsilon_l .
\]
For sufficiently small $|v|$ we claim that
\begin{equation}\label{eq:posterior-fourier}
 1-\|\Upsilon(v)\|_2^2
 =\sum_{l,j}(1-\cos(v(l-j)))\Tr \Upsilon_l \Upsilon_j
 \ge c\,\frac{s^2}n v^2 .
\end{equation}
The identity follows by expanding the square and using
$\sum_l\Upsilon_l=\sqrt Q$. All terms in the sum are nonnegative.
For the inequality it suffices to find a pair $l\ne j$ with
$\Tr\Upsilon_l\Upsilon_j\ge c's^2/n$, since
$1-\cos(v(l-j))$ is then bounded below by a positive constant
times $v^2$ near zero.

For a fixed ensemble, $s^2/n=1$. Suppose all $\Upsilon_l$ with
distinct indices had orthogonal supports. Each would then
commute with $\sqrt Q$. The eigenspaces of the used letters
belonging to different positive eigenvalues would be orthogonal,
since $Q^{1/4}\Upsilon_l Q^{1/4}$ has the same support as $\Upsilon_l$.
Assigning $A$ the value $e^l$ on that support would then yield~\eqref{eq:common-spectrum}, contrary to assumption.

For the exotic ensemble, $s^2/n=t$. At $t=0$ each $\Upsilon_j$
is $\sqrt{\sigma_*}$ restricted to the eigenspace of $\sigma_*$
with eigenvalue $e^{j-C}$.
This follows from the constant NS variable of each letter used
by $P_0$. Since $B_h=1$, there is an exotic letter $x$ with $h_x>0$. Some positive
eigenvalue $e^l$ of $W_x$ has eigenspace overlapping one of
these spaces with $j\ne l$, since its NS variance is positive.
Let $\mathsf P_{x,l}$ and $\mathsf P_{*,j}$ project onto these two spaces.
Keeping just the contribution of $x$ to $\Upsilon_l$ gives
\[
 \liminf_{t\downarrow0}\frac{\Tr \Upsilon_l \Upsilon_j}{t}
 \ge h_x e^l\Tr \mathsf P_{x,l}\mathsf P_{*,j}>0,
\]
since $\sigma_*^{-1/4}\Upsilon_j(0)\sigma_*^{-1/4}=\mathsf P_{*,j}$. This proves~\eqref{eq:posterior-fourier}.

On either half, of length $m$, write $S=Q^{\otimes m}$ and
$\tau'$ for the random output. For $I$ centered at $a$, a majorant
of its indicator is $\phi_a(y)=K\bigl(\sin(\delta(y-a))/(\delta(y-a))\bigr)^2$
with $\delta>0$ small. Its Fourier transform
$\widehat\phi_a(v)=\int e^{-ivy}\phi_a(y)\,dy$ is bounded uniformly
in $a$ and supported in $[-2\delta,2\delta]$. Independence and
Fourier inversion give
\[
 \E[\tau'\phi_a(\log\tau')]
 =\frac1{2\pi}\int_{-2\delta}^{2\delta}
      \widehat\phi_a(v)\,S^{1/4}\Upsilon(v)^{\otimes m}S^{1/4}\,dv .
\]
By polar decomposition,
$2|\langle z,Bz\rangle|\le\langle z,(|B|+|B^\dagger|)z\rangle$.
Applying this with $B=\Upsilon(v)^{\otimes m}$ and $z=S^{1/4}y$
for arbitrary $y$ gives a bound independent of $a$,
\[
 \E[\tau'\,\{\log\tau'\in I\}]\le
 \bar D:=K\int_{-2\delta}^{2\delta}
 S^{1/4}\bigl(|\Upsilon(v)|^{\otimes m}+|\Upsilon(v)^\dagger|^{\otimes m}\bigr)
 S^{1/4}\,dv .
\]
The norm $\|\cdot\|_S$ of the integrand is at most
$2\|\Upsilon(v)\|_2^m\le 2e^{-cs^2v^2}$ by~\eqref{eq:posterior-fourier},
taking $\delta$ sufficiently small. Hence $\|\bar D\|_S\le K/s$.

For the two halves $i=1,2$ we write $S_i,\tau_i,\bar D_i$ for the respective operators and put
$\Gamma_i=\log\Lambda_i-\log\tau_i$ on the support of $\tau_i$.
For each fixed codeword the operators $\tau_i,\Lambda_i,\Gamma_i$
for $i=1,2$ commute on the product support. On
$k\le \Gamma_1<k+1$, $\Gamma_2\le \Gamma_1$, the condition $\log\Lambda\in I$
requires $\log\tau_2$ to belong to
$I-\log\tau_1+[-2k-2,0]$. For each eigenvalue of $\tau_1$ this
is covered by $O(k+1)$ unit intervals. By independence, adding also
the reversed order, we can take
\[
 T_P= K s\sum_{k\ge0}(k+1)
  (A_{1k}\otimes \bar D_2+\bar D_1\otimes A_{2k}),\qquad
 A_{ik}=\E[\tau_i\{\Gamma_i\ge k\}] .
\]
We have $A_{ik}\le S_i$ and $\Tr A_{ik}\le K e^{-3k/4}$ by
\eqref{eq:block-moment}. Hence $\|A_{ik}\|_{S_i}^2\le\Tr A_{ik}$, by replacing one
copy of $A_{ik}$ by $S_i$ under the trace.
Since the weighted norm is multiplicative on tensor products,
$\|T_P\|_{Q^{\otimes n}}\le K\sum_{k\ge0}(k+1)e^{-3k/8}$.
Permutation invariance follows from the i.i.d.\ law on each half.
\end{proof}

To combine these bounds over the classes we use the following
inequality.

\begin{lemma}[Subadditivity of the squared norm]\label{lem:subadditive-norm}
For operators $A_i$ and $B_i>0$,
\[
 \Big\|\sum_i A_i\Big\|_{\sum_i B_i}^2\le\sum_i\|A_i\|_{B_i}^2.
\]
\end{lemma}

\begin{proof}
On Hilbert--Schmidt space let $\mathcal L_B,\mathcal R_B$ denote
left and right multiplication by $B>0$ and put
$\mathcal G_B=(\mathcal L_B\mathcal R_B)^{1/2}$.
The block matrix with diagonal entries $\mathcal L_B,\mathcal R_B$
and both off-diagonal entries $\mathcal G_B$ is positive because
the two multiplications commute. We sum these matrices for the
$B_i$ and take the Schur complement. With $B=\sum_i B_i$ and
$\mathcal G=\sum_i\mathcal G_{B_i}$ this gives
$\mathcal G\mathcal L_B^{-1}\mathcal G\le\mathcal R_B$, or
\[
 (\mathcal L_B^{-1/2}\mathcal G\mathcal L_B^{-1/2})^2
 \le\mathcal L_B^{-1}\mathcal R_B .
\]
Taking square roots and conjugating by $\mathcal L_B^{1/2}$
gives $\mathcal G\le\mathcal G_B$. Now
\[
 \|A\|_B^2=\langle A,\mathcal G_B^{-1}A\rangle
 =\sup_X\bigl(2\Re\langle A,X\rangle-\langle X,\mathcal G_BX\rangle\bigr).
\]
For $A=\sum_i A_i$, replacing $\mathcal G_B$ by $\mathcal G$
and taking each supremum separately gives the asserted bound.
\end{proof}

We now verify~\eqref{eq:scale-posterior} for the exotic channel.
For $1\le r\le r_{\max}$ we have $t_r\to0$ uniformly and
$nt_r\ge\sqrt{n/(3A)}$. Hence $Q_r$ stays uniformly positive
and Lemma~\ref{lem:scale-interval} gives an operator $T_r$ with
$\|T_r\|_{S_r}\le K$ for every such class. For a word $m$ in
class~$r$, the condition in~\eqref{eq:scale-posterior} is
\[
 \log\Lambda_m\in[q-\log p_m+bd_r,\ q+1-\log p_m+bd_r).
\]
The same $T_r$ works for all these intervals. Multiplying
\eqref{eq:posterior-ceiling} by $p_m e^{-d_r}$ and summing over
the class gives the bound $\pi_r e^{-d_r} T_r/s_r$.
Class~$0$ contributes at most $K S_0/\sqrt n$ by
Section~\ref{sec:fixed-sweep}. We may therefore take
\[
 T=K\omega_0 S_0+\sum_{r>0} \pi_r e^{-d_r}T_r/s_r .
\]
Both $\Omega>0$ and $T\ge0$ preserve every codeword's blocks,
since each $S_r$ and $T_r$ is invariant under permutations within
each half. Lemma~\ref{lem:subadditive-norm} with $B_r=\omega_r S_r$ gives
\[
 \|T\|_\Omega^2\le K^2\omega_0+
   \sum_{r>0}\frac{\pi_r^2e^{-2d_r}}{s_r^2\omega_r}\|T_r\|_{S_r}^2
 \le K'\sum_r\omega_r=O(n^{-1/2}),
\]
by~\eqref{eq:mass-weights} and~\eqref{eq:mixture-cost}.

\subsection{Moving the cutoff for a product state}\label{sec:product-increase}

To estimate the second loss $\mathcal L_N$ in
Lemma~\ref{lem:integrated}, we first estimate the effect of moving
the cutoff by one unit for a product reference $S=Q^{\otimes n}$
with $Q>0$. Let $\tau$ denote the output of a given codeword.
For any decomposition into blocks invariant under $\tau$ and $S$,
write $\rho$ for the restriction of $\tau$ to a block,
$\Lambda=\|\rho\|_\infty$ and
\[
 \mathsf P(a)=\{\log S\le a\},\qquad
 G_\rho(a)=\Tr\bigl(\sqrt\rho\,\mathsf P(a)\sqrt\rho\bigr)^\alpha .
\]
We will use the spectral shift of Grootveld and
Wilde~\cite[Section~3]{GW26} for two different decompositions.

\begin{lemma}[Spectral shift]\label{lem:spectral-shift}
Suppose $x$ occurs $M_x\ge1$ times in the codeword. In an eigenbasis
of $Q$ let $Y_0$ be a matrix unit times a phase such that
\[
 QY_0=e^gY_0Q,\qquad g>0,\qquad \mu=\Tr W_xY_0>0.
\]
Suppose also that $Y=(M_x\mu)^{-1}\sum_{i:x_i=x}Y_0^{(i)}$
preserves the blocks. For any choice of a real number $a$ on
each block,
\[
 \sum_{\rm blocks}\Lambda^{1-\alpha}
   \bigl[G_\rho(a)-G_\rho(a-g)\bigr]
 \le \frac K{\sqrt{M_x}}\Bigl(\sum_{\rm blocks}
      \Lambda^{2-2\alpha}\Tr\rho^{2\alpha-1}\Bigr)^{1/2},
\]
where $K$ depends only on a positive lower bound for $\mu$.
\end{lemma}

\begin{proof}
Put $U=2Y(I+Y^\dagger Y)^{-1}$. As $SY=e^gYS$, the operator
$Y^\dagger Y$ commutes with $S$ and $SU=e^gUS$. Thus $U$ preserves
the blocks, is a contraction and satisfies
$\mathsf P(a)U=\mathsf P(a)U\mathsf P(a-g)$.
Also
\[
 \|(I-U)v\|\le 2\|(I-Y)v\|+\|(I-Y^\dagger)v\|
\]
by expanding $I-U=I-Y+Y(I+Y^\dagger Y)^{-1}
[Y^\dagger(Y-I)+(Y^\dagger-I)]$. In the product output $\tau$,
the mean squares of $I-Y$ and $I-Y^\dagger$ are $O(1/M_x)$,
since each centered summand has mean zero and terms on distinct
sites factor. Hence $\|(I-U)\sqrt\tau\|_2=O(M_x^{-1/2})$.

On one block set $A=\mathsf P(a)\sqrt\rho$, $B=\mathsf P(a)U\sqrt\rho$ and
$p=2\alpha$. Then $\Tr|B|^p\le G_\rho(a-g)$.
For the polar decomposition $A=V|A|$, Schatten H\"older and
the scalar Young inequality give
\[
 \Tr|A|^p-\Tr|B|^p
 \le p\Re\Tr |A|^{p-1} V^\dagger(A-B)
 \le p(\Tr\rho^{p-1})^{1/2}\|(I-U)\sqrt\rho\|_2 ,
\]
since $A^\dagger A\le\rho$. By Cauchy--Schwarz, the weighted sum
of these bounds is at most
\[
 p\Bigl(\sum_{\rm blocks}\Lambda^{2-2\alpha}\Tr\rho^{2\alpha-1}\Bigr)^{1/2}
 \Bigl(\sum_{\rm blocks}\|(I-U)\sqrt\rho\|_2^2\Bigr)^{1/2}.
\]
The sum in the second factor is $\|(I-U)\sqrt\tau\|_2^2$,
which proves the claim.
\end{proof}

If $[\log Q,W_x]\ne0$, we can find a matrix unit as in the lemma.
In an eigenbasis of $Q$, some entry of the commutator has
modulus at least $\|[\log Q,W_x]\|_2/d$, where $d$ is the output dimension. This modulus is
the product of a log eigenvalue gap and the modulus of a matrix
entry of $W_x$. Choosing the order of the indices and the phase
gives $g$ and $\mu$ equal to those two positive factors. In fixed
dimension they are bounded away from zero whenever
$\|[\log Q,W_x]\|_2$ and the least eigenvalue of $Q$ are. A bounded
number of such shifts then covers an interval of length one.

\begin{lemma}[Moving the cutoff for a product state]\label{lem:product-increase}
There are $t_{\circ}>0$ and $K$ with the following property. Let
$0<t\le t_{\circ}$, $nt\ge1$, $Q=\sigma_*+tW_h$ and $s=\sqrt{nt}$.
For a codeword drawn from $(P_0+th)^{\otimes n}$, with $h$ as in
Lemma~\ref{lem:cq-tilt} and the blocks of Section~\ref{sec:fixed-sweep},
we have, for every $b\in\mathbb R$,
\[
 \E\sum_{\rm blocks}\Lambda^{1-\alpha}
 \big[G_\rho(\log\Lambda+b)-G_\rho(\log\Lambda+b-1)\big]
 \le K\bigl(s^{-1}+t\bigr).
\]
\end{lemma}

\begin{proof}
We use two different sources of variation. A letter which does not
commute with $\sigma_*$ lets us shift the spectral projection in
$G_\rho$. If every letter in the support commutes with $\sigma_*$,
we use the fluctuations of the information density at the positions
occupied by exotic letters.

\smallskip
\noindent\emph{A letter not commuting with $\sigma_*$.}
Fix such a letter $x$ in the support of $P_0+th$ for small $t>0$.
As $t\downarrow0$, $\|[\log Q,W_x]\|_2$ stays bounded away from
zero. The operator $Y$ in Lemma~\ref{lem:spectral-shift} preserves
the Schur blocks since it is invariant under permutations of the
occurrences of $x$ within each half. The sum under the square
root in the lemma is bounded by
\eqref{eq:block-moment} with $\beta=2\alpha-1$. The probability of
$x$ is at least $ct$, so except with probability $O(e^{-c'nt})$
we have $M_x\ge cnt/2$. The lemma therefore bounds the increment
over a unit interval by $K/s$ whenever this holds. On the exceptional
event, \eqref{eq:block-moment} with $\beta=\alpha$ bounds it by $K$.

\smallskip
\noindent\emph{All used letters commute with $\sigma_*$.}
They need not commute with one another. Let $\mathcal I_{\rm e}$
be the set of positions occupied by exotic letters and
$\mathcal I_{\rm r}$ its complement. With
$b_*=\sum_{x:r_x>0}h_x$, each position belongs to $\mathcal I_{\rm e}$
with probability $tb_*$. Except with probability $O(e^{-cnt})$,
each half contains between $c'nt$ and $c''nt$ such positions for
suitable $0<c'<c''$. Again~\eqref{eq:block-moment} bounds the
contribution of the exception. We condition on $\mathcal I_{\rm e}$
satisfying these bounds.

The letters in the two sets of positions are independent and
within each set they are i.i.d. On $\mathcal I_{\rm e}$ their
conditional law is $h_x/b_*$ on the exotic letters. The NS
variable for this law relative to $\sigma_*$ has variance $1/b_*$
since $B_h=1$ and each letter has relative entropy $C$.

We use subscripts $\mathrm r$ and $\mathrm e$ for the two sets of
positions. Every block is the tensor product of a \emph{regular
block} on $\mathcal I_{\rm r}$ and a block on $\mathcal I_{\rm e}$,
with $\rho=\rho_{\rm r}\otimes\rho_{\rm e}$ and
$\Lambda=\Lambda_{\rm r}\Lambda_{\rm e}$. Write
$S=S_{\rm r}\otimes S_{\rm e}$ and
$J_{\rm e}=\log(\sigma_*^{\otimes|\mathcal I_{\rm e}|})$.
Call each eigenspace of $J_{\rm e}$ within a block on
$\mathcal I_{\rm e}$ a \emph{slice}. Both $\rho_{\rm e}$ and
$S_{\rm e}$ preserve the slices because every used letter and
hence $Q$ commute with $\sigma_*$. We keep the same
$\Lambda_{\rm e}$ on all slices of a block.

On a regular block and a slice of eigenvalue $q$, put
\[
 \mathsf R_d=\sqrt{\rho_{\rm r}}\{\log S_{\rm r}\le d\}\sqrt{\rho_{\rm r}},
 \qquad
 \mathsf N_j=\sqrt{\rho_{\rm e}}\{\log S_{\rm e}-qI\in[j,j+1)\}\sqrt{\rho_{\rm e}}.
\]
For $a=\log\Lambda+b$ the increase in $G_\rho$ from $a-1$ to
$a$ on this subspace is at most
\begin{equation}\label{eq:rare-sum}
 \sum_{j\in\mathbb Z}
 (\Tr\mathsf R_{a-q-j}^\alpha-\Tr\mathsf R_{a-q-j-2}^\alpha)
 \Tr\mathsf N_j^\alpha .
\end{equation}
At the upper endpoint the compressed operator is at most
$\sum_j\mathsf R_{a-q-j}\otimes\mathsf N_j$, and at the lower
endpoint it is at least $\sum_j\mathsf R_{a-q-j-2}\otimes\mathsf N_j$.
For $0\le X\le Y$ and $D\ge0$,
\[
 \Tr[(Y+D)^\alpha-Y^\alpha]\le\Tr[(X+D)^\alpha-X^\alpha].
\]
This follows by integrating the derivative along $Y+vD$ and $X+vD$,
since $x^{\alpha-1}$ is operator decreasing. Adding $\delta I$
and letting $\delta\downarrow0$ covers singular matrices. We
therefore get~\eqref{eq:rare-sum} by increasing the summands one
at a time.

The next estimate lets us sum over the slices. Let $\tau_{\rm e}$
be the full output on $\mathcal I_{\rm e}$, put
$\eta_t=\Tr[(\E\tau_{\rm e})(\log S_{\rm e}-J_{\rm e})]$ and
$\lambda_t=\sqrt{1+nt^3}$. For each $l,j\in\mathbb Z$ we claim
\begin{equation}\label{eq:rare-interval}
 \E\sum_{\substack{\text{blocks on }\mathcal I_{\rm e}\text{ and slices}\\
            \log\Lambda_{\rm e}-q\in[l,l+1)}}
   \Lambda_{\rm e}^{1-\alpha}\Tr\mathsf N_j^\alpha
 \le \frac K s\,e^{-c(j-\eta_t)^2/\lambda_t^2}.
\end{equation}
The output $\tau_{\rm e}$ commutes with all projections onto blocks
and slices. Thus we may take an orthonormal eigenbasis respecting
both, formed of tensor products across the two halves. We draw each
basis vector $v$ with probability equal to its eigenvalue $\xi$
under $\tau_{\rm e}$.
On its slice we have
\[
 \rho_{\rm e}v=\xi v,\qquad J_{\rm e}v=qv,\qquad
 \Gamma=\log(\Lambda_{\rm e}/\xi),\qquad Z=\log\xi-q .
\]
With $\mathsf P$ the projection in $\mathsf N_j$, concavity gives
on each slice
\[
 \Tr\mathsf N_j^\alpha\le\sum_v\langle v,\mathsf N_jv\rangle^\alpha
 =\sum_v\xi^\alpha\|\mathsf Pv\|^{2\alpha}.
\]
After weighting and summing, the left side of~\eqref{eq:rare-interval}
is therefore at most
$\E[e^{\Gamma/8}\|\mathsf Pv\|^{2\alpha}\1\{Z+\Gamma\in[l,l+1)\}]$.
For $f_l(z)=\exp(-|z-l|/16)$ we have
$1\le e^{(\Gamma+1)/16}f_l(Z)$ on this event. Cauchy--Schwarz and
$\|\mathsf Pv\|^{4\alpha}\le\|\mathsf Pv\|^2$ bound the expectation by
\[
 K\bigl(\E e^{3\Gamma/8} f_l(Z)\bigr)^{1/2}
  \bigl(\E f_l(Z)\|\mathsf Pv\|^2\bigr)^{1/2}.
\]

Write $\Gamma=\Gamma_1+\Gamma_2$ and $Z=Z_1+Z_2$ for the two halves.
Each $Z_i$ has unit interval probabilities $O(1/s)$ by Berry--Esseen
since its one-letter variance is $1/b_*$. In particular
$\sup_l\E f_l(Z_i)=O(1/s)$. Using
$2e^{3\Gamma/8}\le e^{3\Gamma_1/4}+e^{3\Gamma_2/4}$, we apply
\eqref{eq:block-moment} on one half and the interval estimate on
the other to get $\E e^{3\Gamma/8}f_l(Z)=O(1/s)$.

For the second expectation, the vectors from all the blocks and
slices together form a full eigenbasis of $\tau_{\rm e}$. Summing
in that basis gives
\[
 \E f_l(Z)\|\mathsf Pv\|^2
 =\E\Tr\tau_{\rm e}\,f_l(\log\tau_{\rm e}-J_{\rm e})
                 \{\log S_{\rm e}-J_{\rm e}\in[j,j+1)\}.
\]
We can now evaluate this trace in product eigenbases of $\tau_{\rm e}$
and $S_{\rm e}$, each chosen to diagonalize $J_{\rm e}$. The
squared overlaps give a joint sampling law for the two log
differences, independent across positions. The second difference
is a sum of independent variables of range $O(t)$ since $Q=\sigma_*+tW_h$
and $\sigma_*>0$. On the indicated interval at least one half
deviates from its mean by $(|j-\eta_t|-1)_+/2$ or more. For each
choice of that half we condition on both of its sampled differences.
The other half contributes at most $\sup_a\E f_a(Z_i)=O(1/s)$.
Since $|\mathcal I_{\rm e}|t^2=O(nt^3)$, Hoeffding's inequality on
the chosen half gives a bound of $K e^{-c(j-\eta_t)^2/\lambda_t^2}/s$
for the second expectation. This proves~\eqref{eq:rare-interval}
after adjusting the constants.

For fixed $j$ and a fixed regular block we have
$a-q-j\in[v_l,v_l+1)$ with $v_l=\log\Lambda_{\rm r}+b+l-j$
on the slices in~\eqref{eq:rare-interval}. The increment in
\eqref{eq:rare-sum} is at most
$\Tr\mathsf R_{v_l+1}^\alpha-\Tr\mathsf R_{v_l-2}^\alpha$.
Summing over integer $l$ now gives $3\Tr\rho_{\rm r}^\alpha$
by telescoping. The Gaussian in~\eqref{eq:rare-interval} sums
to $O(\lambda_t)$ over $j$, and~\eqref{eq:block-moment} bounds
$\sum\Lambda_{\rm r}^{1-\alpha}\Tr\rho_{\rm r}^\alpha$ by a
constant. This proves the claim since $\lambda_t/s\le1/s+t$.
\end{proof}

\subsection{Moving the cutoff for the mixture}\label{sec:move-cutoff}

We now show that $\mathcal L_N\le K N/\sqrt n$ in Lemma~\ref{lem:integrated}.
For classes zero and one we use~\eqref{eq:sweep}.
For $r\ge2$, the self-information of a word in class $r$ lies in
$(b_0+(r-1)^2,b_0+r^2]$, of length $2r-1$.
For each of the $N$ unit steps, we sum over
the source probabilities with the codeword fixed, as in~\eqref{eq:sweep}.
Each integer cutoff has mass at most $K/\sqrt n$. The increases
therefore telescope, leaving at most $K/\sqrt n$ times
\[
 F_\rho(j)-F_\rho(j-2r),\qquad j=\lfloor\log\Lambda+b\rfloor ,
\]
where $b$ depends on the class and the step, but not on the block.
We will compare this difference with the increase for $S_r$.
We allow an extra $\zeta_n=\lceil(\log n)^2\rceil$ nats on each side
of the interval. This enlargement enters only the estimate of $\mathcal L_N$.
It leaves the threshold in~\eqref{eq:sharp-variable-code} unchanged.

Write $\mathsf P_j=\{\log\Omega\le j\}$ and
$\mathsf Q_j=\{\log(\theta_r S_r)\le j\}$. At the upper endpoint we
replace $\mathsf P_j$ by $\mathsf Q_{j+\zeta_n}$, and at the lower endpoint we replace
$\mathsf P_i$ by $\mathsf Q_{i-\zeta_n}$, with $i=j-2r$. These projections need not
commute. For either comparison let $(\mathsf E,\mathsf D)$ denote the pair
$(\mathsf P_j,\mathsf Q_{j+\zeta_n})$ or $(\mathsf Q_{i-\zeta_n},\mathsf P_i)$. In both cases
\begin{equation}\label{eq:cross-leakage}
 \E\sum_{\rm blocks}\Tr\rho \mathsf E(I-\mathsf D)\mathsf E=O(n^{-8}).
\end{equation}
For the first pair this follows in operator norm from
$\Omega\ge\omega_r S_r$, which gives
$\mathsf E(I-\mathsf D)\mathsf E\le e^{-\zeta_n+u_r^{3/2}}I$ with $u_r^{3/2}\le(\log n)^{3/2}$.
For the second, we sum first over the blocks with the same integer $i$.
Dropping this restriction only increases the trace, and the full
output averages to $S_r$. The resulting sum is at most
\[
 \sum_{i\in\mathbb Z}\Tr S_r \mathsf Q_{i-\zeta_n}(I-\mathsf P_i)\mathsf Q_{i-\zeta_n}.
\]
Under NS sampling with first state $S_r$, let $\Delta$ be the
sampled log eigenvalue of $\Omega$ minus that of $\theta_r S_r$.
A pair contributes for at most
$(1+\Delta-\zeta_n)\1\{\Delta\ge \zeta_n\}\le K e^{(\Delta-\zeta_n)/2}$
integers. Now $\E e^{\Delta/2}\le \chi_r=O(n^{1/12})$ by
Section~\ref{sec:exotic-sweep}, so the sum is $O(n^{-8})$.

To pass to the powers in $F_\rho$, put $\widehat X=\sqrt\rho \mathsf E(I-\mathsf D)\mathsf E\sqrt\rho$.
For $\delta>0$,
\[
 \mathsf E-\mathsf D\le \mathsf E(I-\mathsf D)+(I-\mathsf D)\mathsf E\le\delta I+\delta^{-1}\mathsf E(I-\mathsf D)\mathsf E.
\]
The first inequality is $(\mathsf D-\mathsf E)^2\ge0$. By monotonicity and
subadditivity of the trace of the $\alpha$ power,
\[
 \Tr(\sqrt\rho \mathsf E\sqrt\rho)^\alpha-\Tr(\sqrt\rho \mathsf D\sqrt\rho)^\alpha
 \le\delta^\alpha\Tr\rho^\alpha+
   \delta^{-\alpha}(\Tr\widehat X\Tr\rho^{2\alpha-1})^{1/2},
\]
where
$\Tr\widehat X^\alpha\le(\Tr\widehat X\Tr\widehat X^{2\alpha-1})^{1/2}$
by Cauchy--Schwarz and $\widehat X\le\rho$.
After weighting and averaging, the factor multiplying
$\delta^{-\alpha}$ is bounded by
\[
 \Bigl(\E\sum_{\rm blocks}\Tr\widehat X\Bigr)^{1/2}
 \Bigl(\E\sum_{\rm blocks}\Lambda^{2-2\alpha}\Tr\rho^{2\alpha-1}\Bigr)^{1/2}
 =O(n^{-4})
\]
by~\eqref{eq:cross-leakage} and~\eqref{eq:block-moment}. The block moment bound
also bounds the factor multiplying $\delta^\alpha$ by a constant.
Taking $\delta^\alpha=n^{-2}$ gives a total cost of $O(n^{-2})$.

The enlarged interval has length $2(r+\zeta_n)$. Rounding its endpoints
outwards, we may take both to be $\log\Lambda$ plus constants.
By Lemma~\ref{lem:product-increase}, each unit step costs
$O(1/s_r+t_r)$ in weighted expectation. Summing over the classes
gives the desired estimate for $\mathcal L_N$, since
\[
 \sum_{r=2}^{r_{\max}} e^{-d_r/16}
       \big[(r+\zeta_n)(1/s_r+t_r)+n^{-2}\big]=O(1+\zeta_n n^{-1/6})=O(1)
\]
by comparison with the integral on the scale $r/n^{1/6}$.
Both $r/s_r$ and $rt_r$ are constant multiples of
$n^{-1/6}(r/n^{1/6})^{1/2}$ and $n^{-1/6}(r/n^{1/6})^2$,
respectively, and the weight decays as $e^{-4(r/n^{1/6})^3}$.

\subsection{Returning to the product outputs}\label{sec:product-return}

It remains to interpret the first term of~\eqref{eq:integrated-lower}.
To recover the NS probability for a class we must replace the
test against $\Omega$ by one against a single product output. The
two families of spectral projections need not commute. We compare
their averages over all integer cutoffs at once.

\begin{lemma}[Change of reference]\label{lem:projection-change}
Let $S>0$ be a state, $\Omega>0$, $\theta>0$ and $b$ a nonnegative
integer. Put
\[
 \mathsf P_j=\{\log\Omega\le j\},\qquad
 \mathsf Q_j=\{\log(\theta S)\le j-b\},\qquad
 \chi=1+\Tr\sqrt S\sqrt{\Omega/\theta}.
\]
If $0\le A_j\le B$ for all $j\in\mathbb Z$, then
\begin{equation}\label{eq:projection-change}
 \sum_j\Tr A_j(\mathsf Q_j-\mathsf P_j)\le K\chi^{1/4}e^{-b/8}\|B\|_S.
\end{equation}
\end{lemma}

\begin{proof}
For projections $\mathsf Q,\mathsf H$, the inequality $(I-\mathsf Q-\mathsf H)^2\ge0$ gives
$\mathsf Q+\mathsf H-I\le \mathsf Q\mathsf H+\mathsf H\mathsf Q$. We apply this to $\mathsf Q_j$ and $I-\mathsf P_j$.
Let $\mathsf E_i$ and $\mathsf D_i$ be the spectral projections of
$\log(\theta S)$ and $\log\Omega$, respectively, on $(i-1,i]$.
We must bound products $\mathsf E_{j-b-k}\mathsf D_{j+l}$ with $k\ge0$ and $l\ge1$.
For fixed $k,l$ abbreviate these two projections by $\mathsf E,\mathsf D$.
We apply Cauchy--Schwarz to $\mathsf D\mathsf E A_j^{1/2}$ and $\mathsf D A_j^{1/2}$,
then to the sum over $j$, to obtain
\begin{align*}
 \sum_j|\Tr A_j \mathsf E \mathsf D|
 &\le\Big(\sum_j\Tr B \mathsf E \mathsf D \mathsf E\Big)^{1/2}
       \Big(\sum_j\Tr B \mathsf D\Big)^{1/2}\\
 &\le \|B\|_S\Big(\sum_j\Tr S \mathsf E \mathsf D \mathsf E\Big)^{1/4}.
\end{align*}
Here $0\le\sum_j \mathsf E \mathsf D \mathsf E\le I$, and for $0\le J\le I$,
$\Tr BJ\le\|B\|_S\sqrt{\Tr SJ}$ by Cauchy--Schwarz and
$\Tr\sqrt S J\sqrt S J\le\Tr SJ$.
The NS sampling law is normalized by its first state $S$, even
though $\Omega/\theta$ need not have trace one. The last sum is bounded
by the probability that the sampled log eigenvalue of $\Omega/\theta$
exceeds that of $S$ by at least $b+k+l-1$. If $\Delta$ denotes the sampled
difference, $\E e^{\Delta/2}=\Tr\sqrt S\sqrt{\Omega/\theta}=\chi-1$.
Thus Markov's inequality bounds this probability by $K \chi e^{-(b+k+l)/2}$.
Summing the two geometric series proves~\eqref{eq:projection-change}.
\end{proof}

\begin{proof}[Conclusion of the proof of Proposition~\ref{prop:variable-code}]
For class $r$ put $S=S_r$, $\theta=\theta_r$ and $b=\lceil d_r\rceil$.
For each integer $j$ let $A_j$ be the sum of $p_m\rho$ over
words of class $r$ and their blocks with $a=j$, averaged over the
codebook. By~\eqref{eq:posterior-ceiling} and the fixed-law bound for
class zero, $A_j\le B$ for all $j$, where
\[
 B=\pi_r T_r/s_r\quad(r>0),\qquad B=K S_0/\sqrt n\quad(r=0).
\]
Lemma~\ref{lem:projection-change} bounds the loss from replacing
$\mathsf P_a$ by $\mathsf Q_a$ in this class. By~\eqref{eq:mass-weights}
and~\eqref{eq:mixture-cost}, the losses sum to at most
$K\sum_r\omega_r\chi_r^{1/4}=O(n^{-1/2})$.
Now apply~\eqref{eq:single-reference-acceptance} with
$b=\lceil d_r\rceil$. Since $4d_r+b+1\le5d_r+2$, we obtain
\[
 1-\E P_e\ge
 \sum_{m\text{ retained}}p_m
 \Pr\{Z_m\ge-\log p_m+\log\theta_r+5d_r+2\}-O(n^{-1/2}).
\]
Fixing a codebook with at least this expected success probability
proves the proposition.
\end{proof}

\begin{proof}[Conclusion of the proof of Proposition~\ref{prop:fixed-code}]
Let $S_i$ denote the product outputs of the $l$ input distributions.
We take $d_m=0$, $\Omega=\sum_i S_i/\sqrt n$ and $T=K\Omega$.
The argument leading to~\eqref{eq:sweep} applies separately to
each distribution, giving both bounds on the losses
in~\eqref{eq:integrated-lower}. For the words assigned distribution
$i$ we apply Lemma~\ref{lem:projection-change} with $S=S_i$,
$\theta=n^{-1/2}$, $b=0$ and $B=KS_i/\sqrt n$. Cauchy--Schwarz
gives $\Tr\sqrt{S_i}\sqrt{\sum_j S_j}\le\sqrt l$.
The total cost is therefore $O(n^{-1/2})$ uniformly over the
distributions. Applying~\eqref{eq:single-reference-acceptance}
to each $S_i$ gives the claimed bound.
\end{proof}

\subsection{Equiprobable messages for an exotic channel}
\label{sec:uniform-decoder}

\begin{proof}[Proof of Proposition~\ref{prop:uniform-code}]
Here $p_m=1/M$, $s=\sqrt{nt}\ge1$ and
$S=(\sigma_*+tW_h)^{\otimes n}$. We take $d_m=0$ and
$\Omega=S/s$. By Lemma~\ref{lem:scale-interval},
\eqref{eq:scale-posterior} holds with $T=T_P/s$, so
$\|T\|_\Omega^2=O(1/s)$. Since $nt^3$ is bounded, $t=O(1/s)$.
Lemma~\ref{lem:product-increase} therefore gives
$\mathcal L_N=O(N/s)$. Here each unit step at a rounded cutoff
is covered by two steps starting at $\log\Lambda$ plus a constant.
Since $S$ preserves the blocks, \eqref{eq:single-reference-acceptance}
with $\theta=1/s$ and $b=0$ gives the threshold $\log M-\log s+1$.
The conditional bound in Lemma~\ref{lem:integrated} now
gives~\eqref{eq:decoder-conditional}.
\end{proof}

\subsection{Equiprobable messages at positive dispersion}
\label{sec:singular-decoder}

\begin{proof}[Proof of Proposition~\ref{prop:positive-code}]
Write $S=\sigma_*^{\otimes n}$. We use the measurement
\eqref{eq:integrated-povm} with $p_m=1/M$ and $d_m=0$. The two
cases differ in the choice of blocks and the estimate of the
interference.

\smallskip
\noindent\emph{Singular channel.}
Assume~\eqref{eq:common-spectrum}. Put $A_n=A^{\otimes n}$ and
$\Xi=\log A_n-\log S$. On each eigenspace of $A_n$ the output
$\rho_m=A_n(\bigotimes_i E_{x_i(m)})$ is a multiple of a projection.
We use these eigenspaces as blocks. Since $[A,\sigma_*]=0$,
$S$ preserves them. We take $\Omega=S$. On each nonzero block
$\Lambda$ is the eigenvalue of $A_n$. For the interference we use
\eqref{eq:integrated-interference} directly, without
assuming~\eqref{eq:scale-posterior}.

Fix $v=z+\log(\Lambda/M)$ and $N=\lceil2\max(v,0)\rceil$.
On this block the other words contribute in expectation at most
$Mf(v)S/\Lambda$ to $B(z)$ since their average output is $S$.
The projection $\mathsf P_{a-N}$ requires $\Xi\ge\log M+N$.
Thus the first loss at $v$, summed over blocks and averaged over
the transmitted word and codebook, is at most
\[
 K f(v)\Tr S e^{\log M-\Xi}\{\Xi\ge\log M+N\}
 \le K'f(v)e^{-N}/\sqrt n .
\]
Indeed, in $S$ the observable $\Xi$ has the law of a sum of $n$
independent copies of $\Xi_*$ measured in $\sigma_*$, each of
variance $V>0$ by Section~\ref{sec:singular}. Berry--Esseen gives
an $O(n^{-1/2})$ bound on every unit interval. Summing from
$\log M+N$ gives a geometric series. The bound is integrable in $v$.

For the second loss we need $\mathcal L_N=O(N/\sqrt n)$.
If all used letters commute with $\sigma_*$, the projections in
$F_\rho$ commute with $\rho$. Since $\rho$ is a multiple of a
projection, $\Lambda^{1-\alpha}F_\rho(j)=\Tr\rho\,\mathsf P_j$.
The same interval estimate for $\Xi$ in $S$ suffices, allowing
an extra nat for rounding.

Otherwise fix a used letter $x$ with $[W_x,\sigma_*]\ne0$.
We apply Lemma~\ref{lem:spectral-shift} with $Q=\sigma_*$ in a
common eigenbasis of $A$ and $\sigma_*$. The matrix unit $Y_0$
can be chosen within a single eigenspace of $A$ since $A$ commutes
with both $W_x$ and $\sigma_*$. Hence $Y$ preserves our blocks.
Here $\sum\Lambda^{2-2\alpha}\Tr\rho^{2\alpha-1}=\Tr\rho_m=1$.
With exponentially small exception the letter occurs at least
$cn$ times. This gives $\mathcal L_N=O(N/\sqrt n)$ by covering
each unit step by a fixed number of shifts. On the exceptional
event we use $\sum\Lambda^{1-\alpha}\Tr\rho^\alpha=1$.

For a fixed codebook, take $\delta_m$ to be the sum of the two
losses for word $m$ divided by $p_m$, as at the end of the proof
of Lemma~\ref{lem:integrated}. The direct interference estimate
and the bound on $\mathcal L_N$ give
$M^{-1}\sum_m\E\delta_m=O(n^{-1/2})$.

\smallskip
\noindent\emph{Nonsingular support.}
Suppose~\eqref{eq:common-spectrum} fails on the support of $P$.
We use the Schur blocks of Section~\ref{sec:fixed-sweep} and take
$\Omega=S/\sqrt n$. Lemma~\ref{lem:scale-interval} gives
\eqref{eq:scale-posterior} with $T=T_P/\sqrt n$ and
$\|T\|_\Omega^2=O(n^{-1/2})$. If some used letter does not commute
with $\sigma_*$, Lemma~\ref{lem:spectral-shift} again bounds
$\mathcal L_N$ by $O(N/\sqrt n)$. This time $Y$ preserves the
blocks by permutation invariance, and~\eqref{eq:block-moment}
bounds the two trace sums above.

Suppose now that every used letter commutes with $\sigma_*$.
In each half choose a common eigenbasis of the output and the
corresponding tensor power of $\sigma_*$ within the Schur blocks,
as in Section~\ref{sec:fixed-sweep}. Sample independently in the
two halves, giving each vector probability equal to its output
eigenvalue. In half $i$ let $\xi_i$ and $\lambda_i$ be the two
eigenvalues on this vector and $\Lambda_i$ the largest output
eigenvalue on its block. Put
\[
 Z_i=\log(\xi_i/\lambda_i),\qquad \Gamma_i=\log(\Lambda_i/\xi_i),
 \qquad Z=Z_1+Z_2,\qquad\Gamma=\Gamma_1+\Gamma_2 .
\]
The step from $a-j-1$ to $a-j$ selects the vectors for which
$a-j-1<\log(\lambda_1\lambda_2/\sqrt n)\le a-j$. Since
$a=\lfloor\log(\Lambda/M)\rfloor$, this puts
$Z+\Gamma=\log(\Lambda/(\lambda_1\lambda_2))$ in $[c_j,c_j+2)$,
where $c_j=\log M-\frac12\log n+j$. Each such vector has weight
$\Lambda^{1-\alpha}(\xi_1\xi_2)^\alpha=\xi_1\xi_2 e^{\Gamma/8}$.
Thus the contribution of this step to $\mathcal L_N$ is at most
\[
 \E\bigl[e^{\Gamma/8}\1\{Z+\Gamma\in[c_j,c_j+2)\}\bigr].
\]
Consider the contribution from $\Gamma_2\le\Gamma_1$. Here
$e^{\Gamma/8}\le e^{\Gamma_1/4}$, and the indicator can be nonzero
only if
\[
 c_j-Z_1-2\Gamma_1\le Z_2<c_j+2-Z_1-\Gamma_1 .
\]
With these bounds we can drop the restriction $\Gamma_2\le\Gamma_1$.
Condition on the input letters and the sampled basis vector in the
first half. This fixes the block, $Z_1$ and $\Gamma_1$. By independence,
$Z_2$ still has the law of a sum of i.i.d.\ NS variables of variance
$V>0$. Berry--Esseen bounds the probability of the interval above by
$K(2+\Gamma_1)/\sqrt n$. Hence this contribution is at most
\[
 \frac K{\sqrt n}\E[(2+\Gamma_1)e^{\Gamma_1/4}]
 \le\frac{2K}{\sqrt n}\E e^{3\Gamma_1/4}=O(n^{-1/2}),
\]
where we used $1+\Gamma_1/2\le e^{\Gamma_1/2}$ and~\eqref{eq:block-moment}.
Interchanging the halves bounds the remaining contribution. Summing
over $j=0,\ldots,N-1$ gives $\mathcal L_N=O(N/\sqrt n)$.

Thus in the nonsingular case
Lemma~\ref{lem:integrated} gives
$M^{-1}\sum_m\E\delta_m=O(n^{-1/2})$ as well.

\smallskip
In both cases $S$ preserves the blocks and $\Omega=n^{-\gamma}S$.
By~\eqref{eq:single-reference-acceptance} with $\theta=n^{-\gamma}$
and $b=0$, the conditional success probability is at least
\[
 \Pr\{Z_m\ge\log M-\gamma\log n+1\mid x^n(m)\}-\delta_m .
\]
This proves~\eqref{eq:decoder-conditional}.

For maximal error we start with $2M$ codewords. Each conditional
mean of $Z_m$ is $nC$ and the conditional variance
$\sum_i V(W_{x_i(m)}\Vert\sigma_*)$ is a sum of bounded i.i.d.\ terms
with expectation $V$ each.
For a uniformly chosen message and a random codebook, Chebyshev's
inequality for this sum and Markov's inequality for $\delta_m$
give probability at least $1/2$ that the conditional standard deviation
is within a fixed constant of $\sqrt{nV}$ and $\delta_m\le K/\sqrt n$.
Some codebook therefore has at least $M$ such words. We keep
$M$ of them, where
\[
 M=\left\lfloor\exp\bigl(nC+\sqrt{nV}\,\Phi^{-1}(\varepsilon)
                         +\gamma\log n-K'\bigr)\right\rfloor .
\]
For these words the conditional third absolute moments per letter
are bounded because the support is finite. Conditional Berry--Esseen
at $\log(2M)-\gamma\log n+1$ gives error strictly below $\varepsilon$
for all sufficiently large $n$ if $K'$ is large enough. Indeed the
normal density at $\Phi^{-1}(\varepsilon)$ is positive, so a
constant decrease in the threshold absorbs both $O(n^{-1/2})$
errors and the bounded change in standard deviation.
\end{proof}

\section*{Statements and Declarations}

\paragraph{Funding.}
Zahra Baghali Khanian acknowledges support through the Ada Lovelace
Postdoctoral Fellowship at Perimeter Institute for Theoretical Physics.
Research at Perimeter Institute receives funding from Canada's Department
of Innovation, Science and Economic Development and Ontario's Ministry
of Colleges, Universities, Research Excellence, and Security.
Masahito Hayashi acknowledges support from
the General R\&D Projects of the 1+1+1 CUHK--CUHK(SZ)--GDST Joint
Collaboration Fund (GRDP2025-022) and the Guangdong Provincial Quantum
Science Strategic Initiative (GDZX2505003).
Debbie Leung acknowledges support from
the Natural Sciences and Engineering Research Council of Canada (NSERC, RGPIN-2024-03823).
Farzin Salek acknowledges support from the European Commission through
a Marie Sk\l odowska-Curie Global Fellowship.
Graeme Smith acknowledges
support from the joint Alliance program of NSERC and the U.S. National
Science Foundation (ALLRP-586858-2023), and from the NSERC Discovery
Grants program (RGPIN-2025-02094).

\paragraph{Competing interests.}
The authors declare that they have no competing financial or
non-financial interests relevant to this work.

\paragraph{Data availability.}
The channel states and source laws used in the examples are specified
in the text. The LaTeX source includes the data for the figure and table.


\begin{thebibliography}{99}\small\setlength{\itemsep}{0.75pt}\raggedright
\bibitem{WIK11}
D. Wang, A. Ingber, and Y. Kochman, ``The dispersion of joint source-channel coding,'' in \emph{Proceedings of the 49th Annual Allerton Conference on Communication, Control, and Computing}, pp.~180--187, 2011. \href{https://doi.org/10.1109/Allerton.2011.6120166}{doi:10.1109/Allerton.2011.6120166}. \href{https://arxiv.org/abs/1109.6310}{arXiv:1109.6310}.

\bibitem{KV13}
V. Kostina and S. Verd\'u, ``Lossy joint source-channel coding in the finite blocklength regime,'' \emph{IEEE Transactions on Information Theory}, vol.~59, no.~5, pp.~2545--2575, 2013. \href{https://doi.org/10.1109/TIT.2013.2238657}{doi:10.1109/TIT.2013.2238657}. \href{https://arxiv.org/abs/1209.1317}{arXiv:1209.1317}.

\bibitem{YH19}
R. Yaguchi and M. Hayashi, ``Second order analysis for joint source-channel coding with general channel and Markovian source,'' \emph{IEEE Transactions on Information Theory}, vol.~65, no.~9, pp.~5750--5770, 2019. \href{https://doi.org/10.1109/TIT.2019.2917200}{doi:10.1109/TIT.2019.2917200}. \href{https://arxiv.org/abs/1701.03290}{arXiv:1701.03290}.

\bibitem{TT15}
M. Tomamichel and V.~Y.~F. Tan, ``Second-order asymptotics for the classical capacity of image-additive quantum channels,'' \emph{Communications in Mathematical Physics}, vol.~338, pp.~103--137, 2015. \href{https://doi.org/10.1007/s00220-015-2382-0}{doi:10.1007/s00220-015-2382-0}. \href{https://arxiv.org/abs/1308.6503}{arXiv:1308.6503}.

\bibitem{PPV10}
Y. Polyanskiy, H.~V. Poor, and S. Verd\'u, ``Channel coding rate in the finite blocklength regime,'' \emph{IEEE Transactions on Information Theory}, vol.~56, no.~5, pp.~2307--2359, 2010. \href{https://doi.org/10.1109/TIT.2010.2043769}{doi:10.1109/TIT.2010.2043769}.

\bibitem{Polyanskiy10Thesis}
Y. Polyanskiy, \emph{Channel coding: Non-asymptotic fundamental limits}, Ph.D. dissertation, Princeton University, 2010. \href{https://people.lids.mit.edu/yp/homepage/data/thesis.pdf}{Author's dissertation}.

\bibitem{FS26}
K. Fang and Z. Song, ``Second-order entanglement-assisted classical capacity,'' 2026. \href{https://arxiv.org/abs/2612.20511v1}{arXiv:2612.20511v1}.

\bibitem{Sticky26}
Anonymous, ``How many messages fit when runs are stretched: Fixed-error coding for sticky channels and exotic memoryless channels,'' Evidence Press, version 0.1.0-candidate, 2026. \href{https://evidencepress.org/releases/sticky-channel-finite-length/}{Release} and \href{https://github.com/ipitchford/sticky-channel-finite-length/blob/main/manuscript.tex}{manuscript}.

\bibitem{AW14}
Y. Altu\u{g} and A.~B. Wagner, ``The third-order term in the normal approximation for singular channels,'' in \emph{Proceedings of the IEEE International Symposium on Information Theory}, pp.~1897--1901, 2014. \href{https://doi.org/10.1109/ISIT.2014.6875163}{doi:10.1109/ISIT.2014.6875163}. Extended version: \href{https://arxiv.org/abs/1309.5126}{arXiv:1309.5126}.

\bibitem{AW19}
Y. Altu\u{g} and A.~B. Wagner, ``On exact asymptotics of the error probability in channel coding: Symmetric channels,'' \emph{IEEE Transactions on Information Theory}, vol.~67, no.~2, pp.~844--868, 2021. \href{https://doi.org/10.1109/TIT.2020.3042592}{doi:10.1109/TIT.2020.3042592}. \href{https://arxiv.org/abs/1908.11419}{arXiv:1908.11419}.

\bibitem{BT24}
S. Beigi and M. Tomamichel, ``Lower bounds on error exponents via a new quantum decoder,'' \emph{IEEE Transactions on Information Theory}, vol.~70, no.~11, pp.~7882--7891, 2024. \href{https://doi.org/10.1109/TIT.2024.3446614}{doi:10.1109/TIT.2024.3446614}. \href{https://arxiv.org/abs/2310.09014}{arXiv:2310.09014}.

\bibitem{GW26}
A. Grootveld and M.~M. Wilde, ``Attaining the limits of quantum hypothesis testing: Optimal errors up to constant factors,'' 2026. \href{https://arxiv.org/abs/2612.22836v1}{arXiv:2612.22836v1}.

\bibitem{Strassen62}
V. Strassen, ``Asymptotische Absch\"atzungen in Shannons Informationstheorie,'' in \emph{Transactions of the Third Prague Conference on Information Theory, Statistical Decision Functions, Random Processes} (Liblice, 1962), Publishing House of the Czechoslovak Academy of Sciences, Prague, pp.~689--723, 1964.

\bibitem{Hayashi09}
M. Hayashi, ``Information spectrum approach to second-order coding rate in channel coding,'' \emph{IEEE Transactions on Information Theory}, vol.~55, no.~11, pp.~4947--4966, 2009. \href{https://doi.org/10.1109/TIT.2009.2030478}{doi:10.1109/TIT.2009.2030478}. \href{https://arxiv.org/abs/0801.2242}{arXiv:0801.2242}.

\bibitem{NH07}
H. Nagaoka and M. Hayashi, ``An information-spectrum approach to classical and quantum hypothesis testing for simple hypotheses,'' \emph{IEEE Transactions on Information Theory}, vol.~53, no.~2, pp.~534--549, 2007. \href{https://doi.org/10.1109/TIT.2006.889463}{doi:10.1109/TIT.2006.889463}. \href{https://arxiv.org/abs/quant-ph/0206185}{arXiv:quant-ph/0206185}.

\bibitem{Li14}
K. Li, ``Second-order asymptotics for quantum hypothesis testing,'' \emph{Annals of Statistics}, vol.~42, no.~1, pp.~171--189, 2014. \href{https://doi.org/10.1214/13-AOS1185}{doi:10.1214/13-AOS1185}. \href{https://arxiv.org/abs/1208.1400}{arXiv:1208.1400}.

\bibitem{TH13}
M. Tomamichel and M. Hayashi, ``A hierarchy of information quantities for finite block length analysis of quantum tasks,'' \emph{IEEE Transactions on Information Theory}, vol.~59, no.~11, pp.~7693--7710, 2013. \href{https://doi.org/10.1109/TIT.2013.2276628}{doi:10.1109/TIT.2013.2276628}. \href{https://arxiv.org/abs/1208.1478}{arXiv:1208.1478}.

\bibitem{DL15}
N. Datta and F. Leditzky, ``Second-order asymptotics for source coding, dense coding and pure-state entanglement conversions,'' \emph{IEEE Transactions on Information Theory}, vol.~61, no.~1, pp.~582--608, 2015. \href{https://doi.org/10.1109/TIT.2014.2366994}{doi:10.1109/TIT.2014.2366994}. \href{https://doi.org/10.1109/TIT.2017.2661311}{Correction}. Corrected version: \href{https://arxiv.org/abs/1403.2543v6}{arXiv:1403.2543v6}.

\bibitem{NS09}
M. Nussbaum and A. Szko\l a, ``The Chernoff lower bound for symmetric quantum hypothesis testing,'' \emph{Annals of Statistics}, vol.~37, no.~2, pp.~1040--1057, 2009. \href{https://doi.org/10.1214/08-AOS593}{doi:10.1214/08-AOS593}.

\bibitem{PW23}
Y. Pautrat and S. Wang, ``Ke Li's lemma for quantum hypothesis testing in general von Neumann algebras,'' \emph{Annales Henri Poincar\'e}, vol.~24, pp.~2323--2339, 2023. \href{https://doi.org/10.1007/s00023-023-01269-2}{doi:10.1007/s00023-023-01269-2}. \href{https://arxiv.org/abs/2010.02177}{arXiv:2010.02177}.

\bibitem{CT23}
M.~X. Cao and M. Tomamichel, ``Comments on `Channel coding rate in the finite blocklength regime': On the quadratic decaying property of the information rate function,'' \emph{IEEE Transactions on Information Theory}, vol.~69, no.~9, pp.~5528--5531, 2023. \href{https://doi.org/10.1109/TIT.2023.3276203}{doi:10.1109/TIT.2023.3276203}.

\bibitem{NC25}
B. Nakibo\u{g}lu and H.-C. Cheng, ``The mutual information in the vicinity of capacity-achieving input distributions,'' \emph{IEEE Transactions on Information Theory}, vol.~71, no.~8, pp.~5771--5787, 2025. \href{https://doi.org/10.1109/TIT.2025.3562098}{doi:10.1109/TIT.2025.3562098}.

\bibitem{CTT17}
C.~T. Chubb, V.~Y.~F. Tan, and M. Tomamichel, ``Moderate deviation analysis for classical communication over quantum channels,'' \emph{Communications in Mathematical Physics}, vol.~355, no.~3, pp.~1283--1315, 2017. \href{https://doi.org/10.1007/s00220-017-2971-1}{doi:10.1007/s00220-017-2971-1}. \href{https://arxiv.org/abs/1701.03114}{arXiv:1701.03114}.

\bibitem{OB26}
A. Oufkir and M. Berta, ``Channel dichotomies,'' 2026. \href{https://arxiv.org/abs/2610.41858v1}{arXiv:2610.41858v1}.

\bibitem{Holevo98}
A.~S. Holevo, ``The capacity of the quantum channel with general signal states,'' \emph{IEEE Transactions on Information Theory}, vol.~44, no.~1, pp.~269--273, 1998. \href{https://doi.org/10.1109/18.651037}{doi:10.1109/18.651037}. \href{https://arxiv.org/abs/quant-ph/9611023}{arXiv:quant-ph/9611023}.

\bibitem{SW97}
B. Schumacher and M.~D. Westmoreland, ``Sending classical information via noisy quantum channels,'' \emph{Physical Review A}, vol.~56, no.~1, pp.~131--138, 1997. \href{https://doi.org/10.1103/PhysRevA.56.131}{doi:10.1103/PhysRevA.56.131}.

\bibitem{TT13Third}
M. Tomamichel and V.~Y.~F. Tan, ``A tight upper bound for the third-order asymptotics for most discrete memoryless channels,'' \emph{IEEE Transactions on Information Theory}, vol.~59, no.~11, pp.~7041--7051, 2013. \href{https://doi.org/10.1109/TIT.2013.2276077}{doi:10.1109/TIT.2013.2276077}. \href{https://arxiv.org/abs/1212.3689}{arXiv:1212.3689}.

\bibitem{ChenShao01}
L.~H.~Y. Chen and Q.-M. Shao, ``A non-uniform Berry--Esseen bound via Stein's method,'' \emph{Probability Theory and Related Fields}, vol.~120, pp.~236--254, 2001. \href{https://doi.org/10.1007/PL00008782}{doi:10.1007/PL00008782}.

\bibitem{LVK26}
J. Lizarribar-Carrillo, G. Vazquez-Vilar, and T. Koch, ``A converse bound via the Nussbaum--Szko\l a mapping for quantum hypothesis testing,'' in \emph{Proceedings of the 2026 IEEE International Symposium on Information Theory (ISIT)}, 2026. \href{https://arxiv.org/abs/2601.13970v2}{arXiv:2601.13970v2}.

\bibitem{HN03}
M. Hayashi and H. Nagaoka, ``General formulas for capacity of classical-quantum channels,'' \emph{IEEE Transactions on Information Theory}, vol.~49, no.~7, pp.~1753--1768, 2003. \href{https://doi.org/10.1109/TIT.2003.813556}{doi:10.1109/TIT.2003.813556}.

\bibitem{JOPS12}
V. Jak\v{s}i\'c, Y. Ogata, C.-A. Pillet, and R. Seiringer, ``Quantum hypothesis testing and non-equilibrium statistical mechanics,'' \emph{Reviews in Mathematical Physics}, vol.~24, no.~6, article~1230002, 2012. \href{https://doi.org/10.1142/S0129055X12300026}{doi:10.1142/S0129055X12300026}. \href{https://arxiv.org/abs/1109.3804}{arXiv:1109.3804}.

\bibitem{DPR16}
N. Datta, Y. Pautrat, and C. Rouz\'e, ``Second-order asymptotics for quantum hypothesis testing in settings beyond i.i.d.---quantum lattice systems and more,'' \emph{Journal of Mathematical Physics}, vol.~57, no.~6, article~062207, 2016. \href{https://doi.org/10.1063/1.4953582}{doi:10.1063/1.4953582}. \href{https://arxiv.org/abs/1510.04682}{arXiv:1510.04682}.

\bibitem{CL26}
H.-C. Cheng and P.-C. Liu, ``Multiple quantum hypothesis testing: One-shot pairwise bounds and sharp asymptotics,'' 2026. \href{https://arxiv.org/abs/2606.06246v1}{arXiv:2606.06246v1}.

\bibitem{CoverThomas06}
T.~M. Cover and J.~A. Thomas, \emph{Elements of Information Theory}, 2nd ed., Wiley, 2006. \href{https://doi.org/10.1002/047174882X}{doi:10.1002/047174882X}.

\bibitem{Rockafellar70}
R.~T. Rockafellar, \emph{Convex Analysis}, Princeton University Press, 1970. \href{https://doi.org/10.1515/9781400873173}{doi:10.1515/9781400873173}.

\bibitem{Bolthausen80}
E. Bolthausen, ``The Berry--Esseen theorem for functionals of discrete Markov chains,'' \emph{Zeitschrift f\"ur Wahrscheinlichkeitstheorie und Verwandte Gebiete}, vol.~54, no.~1, pp.~59--73, 1980. \href{https://doi.org/10.1007/BF00535354}{doi:10.1007/BF00535354}.

\bibitem{CL25}
H.-C. Cheng and P.-C. Liu, ``Error exponents for quantum packing problems via an operator layer cake theorem,'' 2025. \href{https://arxiv.org/abs/2507.06232v4}{arXiv:2507.06232v4}.

\bibitem{Molev06}
A.~I. Molev, ``Gelfand--Tsetlin bases for classical Lie algebras,'' in \emph{Handbook of Algebra}, vol.~4, M. Hazewinkel, Ed., Elsevier, pp.~109--170, 2006. \href{https://arxiv.org/abs/math/0211289}{arXiv:math/0211289}.

\end{thebibliography}
\end{document}